\documentclass[%
 reprint,
 amsmath,amssymb,
 aps,
 showkeys,
 eqsecnum,
]{revtex4-2}

\usepackage{graphicx}
\usepackage{dcolumn}
\usepackage{bm}
\usepackage{bbm}
\usepackage{xcolor}
\usepackage[T1]{fontenc}
\usepackage[normalem]{ulem}
\usepackage{amsmath, amssymb}
\usepackage{mathrsfs}
\usepackage{tikz}
\usepackage{dsfont}
\usepackage{cellspace}
\usepackage{makecell}

\usetikzlibrary{positioning, shapes.geometric}
\usepackage{scalerel,stackengine}

\newcommand{\dtot}{d_\mathrm{t}}
  
\newcommand{\vol}{\mathbb{V}}

\newcommand{\Z}{\mathscr{Z}}

\newcommand{\sod}{\mathrm{SO}(d)}

\newcommand{\x}{\bm{x}}
\newcommand{\p}{\bm{p}}
\newcommand{\q}{\bm{q}}
\newcommand{\rot}{\bm{\psi}}
\newcommand{\prot}{\bm{\pi}}
\newcommand{\dso}{d\bm{\Psi}}
\newcommand{\dstd}{d\x^{dN}\dso^{N}}

\newcommand{\qs}{\bm{q}}
\newcommand{\dq}{d\qs}
\newcommand{\qt}{\tilde{\q}}

\newcommand{\cref}{\rho_0}

\begin{document}

\preprint{APS/123-QED}

\title{Statistical mechanics of structure formation from anisotropic components}

\author{Maximilian C. H\"ubl}
\email{maximilian.huebl@ista.ac.at}
\author{Carl P. Goodrich}%
\email{carl.goodrich@ista.ac.at}
\affiliation{%
 Institute of Science and Technology Austria (ISTA), Am Campus 1, 3400 Klosterneuburg, Austria
}%

\date{\today}

\begin{abstract}
We present a first-principles treatment of equilibrium structure formation from anisotropic particles with short-ranged, specific interactions, with a focus on the entropic partition function of structures at the colloidal scale.
We rigorously derive the equilibrium statistics of self-assembled structures, show how the law of mass action and its non-ideal corrections emerge, and develop methods to compute the entropic partition function at different levels of approximation.
These methods range from a closed-form harmonic approximation that 
removes the need for the numerical treatment previously required for anisotropic particles, to a mean field theory that does not require a microscopic model of the interactions, only a structure's symmetry, its number of particles and bonds, and a single concentration scale.
Throughout, we combine our results with a pedagogical account of the underlying theory and provide numerous examples illustrating applications to practical problems.
\end{abstract}

\maketitle

\section{Introduction}
Aggregation and self-assembly processes are ubiquitous in nature.
In thermal equilibrium, the outcome of these processes is often described using the law of mass action~\cite{guldberg1879, hill1986}, which relates the amount of assembly products to the amount of constituent particles.
For a simple, reversible dimerization process, $A + B \leftrightarrow AB$, the equilibrium number densities of free particles $\rho_A$ and $\rho_B$, and the number density of the product dimer $\rho_{AB}$ are related by
\begin{equation} \label{eq:mass_action}
    \rho_{AB} = K \, \rho_A \rho_B \,.
\end{equation}
The relationship is governed by the equilibrium constant $K$, which depends on the properties and interactions of the assembling particles.
Calculating and controlling equilibrium constants is a major goal across systems of vastly different scales~\cite{Whitesides.2002}, from chemistry~\cite{Mobley.2016, Gilson.2007} to colloidal aggregation~\cite{israelachvili2010intermolecular, Hagan.2021}.

The equilibrium constant can be decomposed, albeit non-uniquely~\cite{Mark.1994, Zhou.2009}, into an entropic contribution $\Omega$ and an energetic (or enthalpic) contribution $E$,
\begin{equation}\label{eq:mass_action_equ_constant}
    K = \Omega \, e^{-\beta E} \,,
\end{equation}
where $\beta = (k_{B}T)^{-1}$ is the inverse temperature.
Accurate predictions of $K$ require both contributions, but one of them is usually much harder to compute than the other.

In biomolecular settings such as protein association, the bottleneck is typically $E$:
binding energies are sensitive to the details of surface chemistry and solvation~\cite{Mobley.2016, Gilson.2007}, and predicting them accurately for complex biomolecules remains a hard problem, increasingly tackled with data-driven approaches~\cite{Keith.2021, vamathevan.2019, butler.2018}.
In these cases, entropic contributions are usually not resolved separately and are absorbed into effective binding free energies~\cite{Zhou.2009}.

On larger scales, the bottleneck shifts to $\Omega$.
Colloidal interactions are usually well captured by simple effective potentials~\cite{Frenkel.2002, Likos.2001}, and for the short-ranged interactions common in colloidal self-assembly, $E$ often reduces to a simple contact count~\cite{Holmes-Cerfon.2016, manoharan.2015, Huebl.2026}.
Energies are the primary design lever and set assembly outcomes qualitatively~\cite{Huebl.2026, Koehler.2024}, but quantitative predictions of number densities and yields require an accurate $\Omega$, which is determined by the rotational and vibrational degrees of freedom of the assembled structure~\cite{Meng.2010, Klein.2018, Holmes-Cerfon.2013, curatolo.2023}.

For spherical colloids, Meng et al.~\cite{Meng.2010} showed that $\Omega$ can be computed by essentially reusing the framework of molecular partition functions, which has its origins in the physical chemistry literature of the first half of the twentieth century~\cite{mayer.1940, hill1986, Herschbach.1959}.
Modern self-assembly building blocks, however, are rarely spherical: DNA origami~\cite{Hayakawa.2022pqs, Sigl.2021, liu2016, Rothemund.2006}, magnetic~\cite{liang2026}, and lock-and-key colloids~\cite{Sacanna.2010, Sacanna.2013} all rely on anisotropic shape as a key design feature.
Extending the calculation of $\Omega$ to such particles is currently only possible through numerical approaches~\cite{curatolo.2023}, whose computational cost can be a prohibitive factor for predicting and designing self-assembly yields on a large scale.

Furthermore, the system-specific microscopic details that enter $\Omega$ make it difficult to disentangle which parts of a calculation are generally applicable, and which depend on the precise form of the binding interactions.
Different applications therefore call for methods at different levels of approximation.
When the binding interactions are known in detail, we need a fast method that fully accounts for them.
When they are not, we need a controlled approximation that still allows us to quantitatively predict, understand, and design for equilibrium outcomes.

Here, we derive, develop, and discuss the statistical mechanics of structure formation from anisotropic particles.
We start with a first-principles derivation of the number densities of self-assembled structures made from particles with orientational degrees of freedom and specific interactions.
Giving a pedagogical account of the underlying theory, we compare multiple rigorous mathematical definitions of a self-assembled structure, explicitly show how the mass action law emerges in the limit of ideal aggregation, and demonstrate how non-ideal corrections can be taken into account perturbatively.
We then develop a range of approximation schemes for calculating the entropic partition function.
We improve a previous computational approach~\cite{curatolo.2023} and introduce a mean field theory as a powerful alternative way to approximate the entropic contributions for complex structures, which does not require complete knowledge of the underlying particle interactions.

\subsection*{Overview of results}
Because much of what follows is technical, we first summarize our main results in the form in which we expect them to be used. In the dilute limit (ideal aggregation), and for structures that are rigid (i.e. have a unique, narrow energy minimum), the equilibrium number density of a structure $s$ is
\begin{equation}
  \rho_s = \Omega_s e^{\beta\left(\sum_{\alpha=1}^m n_s^\alpha \mu_\alpha - E_s\right)} ,
  \label{eq:intro_rho}
\end{equation}
where $n_s^\alpha$ is the number of particles of species $\alpha$ in $s$, $\mu_\alpha$ is the chemical potential of species $\alpha$, $E_s$ is the energy of $s$ at its minimum, $m$ is the number of particle species, and $\Omega_s$ is the entropic partition function, which accounts for the rotational and vibrational degrees of freedom of the structure. While the basic form of this expression is well known~\cite{hill1986,israelachvili2010intermolecular,Hill.1955,Hagan.2021,Meng.2010}, we rigorously derive it in Sec.~\ref{sec:derive} for anisotropic particles with specific interactions, from first principles and under explicit approximations.

For structures held together by identical bonds that are stiff enough to be treated harmonically, we show in Sec.~\ref{sec:entropy2} that temperature and bond stiffness enter $\Omega_s$ only through a single concentration scale $\rho_\mathrm{b} = \omega^{-1}$, where $\omega$ is the bond volume of a single bond, defined in Eq.~\eqref{eq:omega}, so that
\begin{equation}
  \Omega_s = \frac{\rho_0|\mathrm{SO}(d)|}{\sigma_s}\left[\frac{\rho_0}{\rho_\mathrm{b}}\right]^{n_s-1} G_s .
  \label{eq:intro_Omega}
\end{equation}
Here, $n_s$ is the number of particles in $s$, $\sigma_s$ is its symmetry number, $|\mathrm{SO}(d)|$ is the volume of the rotation group ($2\pi$ in two and $8\pi^2$ in three dimensions), and $\rho_0$ is an arbitrary reference concentration that is tied to the definition of the $\mu_\alpha$ and drops out of all physical results~\cite{Cates.2015, Gilson.2007}. We give closed-form expressions for $\omega$ for common patchy interactions in Sec.~\ref{sec:entropy1}; when the interactions are not known, $\rho_\mathrm{b}$ can instead be fit to a small number of measured yields. 

Everything else about the structure is contained in the dimensionless geometry factor $G_s$, which compares $\Omega_s$ to that of a treelike structure of the same size and depends only on how the particles are connected and on the shape (but not the scale) of the bond Hessian. Computing $\Omega_s$ therefore comes down to choosing an approximation for $G_s$. The approximations we derive are collected in Table~\ref{tab:Gs}. They range from Laplace's method, which is exact in the high-stiffness limit but requires the full structure Hessian, to mean field approximations that require only 
particle-level neighbor counts or the number of bonds in the structure,
and which in our tests come close to the Laplace result. The often implicit assumption that all structures are treelike ($G_s = 1$) is exact for trees but overestimates $\Omega_s$ for structures with loops, and we find that the choice of approximation can shift the binding energy at which a structure assembles by several $k_\mathrm{B}T$ (Sec.~\ref{sec:entropy_compare}).

Finally, the chemical potentials $\mu_\alpha$ are determined by the total particle number densities $\phi_\alpha$ through the conservation law given by Eq.~\eqref{eq:conservation}. 
This allows one to convert between the canonical and grand canonical ensembles by solving a set of polynomial equations (Sec.~\ref{sec:bottomline}). 
Expressing the chemical potentials in terms of the equilibrium densities $\rho_\alpha$ of free particles instead leads to the law of mass action, Eq.~\eqref{eq:massact}, which relates the density of any structure $s$ to the product of the free-particle densities of its constituents and the equilibrium constant $K_s$. Equation~\eqref{eq:Ks_2_46} expresses $K_s$ in terms of $\Omega_s$ and $E_s$, and thus makes the entropic contribution $\Omega$ in Eq.~\eqref{eq:mass_action_equ_constant} explicit.

The rest of the paper is organized as follows.
Section~\ref{sec:derive} contains a detailed first-principles derivation of the mass action law and non-ideal corrections for structures assembled from anisotropic particles, the main results of which are summarized in Section~\ref{sec:bottomline}.
Section~\ref{sec:entropy1} then focuses on the general properties of the entropic partition function $\Omega$, its calculation for treelike structures, and introduces the rigid spring potential as a simple and efficient way to model anisotropic bonding.
Finally, Sec.~\ref{sec:entropy2} derives and compares a number of methods for approximating $\Omega$ for non-treelike structures, including an anisotropic version of Laplace's method and a variety of approximations based on mean field theory.
The approximations are concisely summarized in Sec.~\ref{sec:cref}.
The paper contains extensive appendices that walk through many calculations in detail.

\section{Equilibrium number densities and yields of self-assembled structures}\label{sec:derive}
\subsection{The configurational partition function}
We start from the grand canonical partition function of a system of interacting rigid bodies, each of which is one of $m$ distinct particle species:
\begin{widetext}
\begin{equation}\label{eq:start}
    \Z = \sum_{\{N^\alpha\}} \frac{e^{\beta \sum_{\alpha=1}^m N^\alpha \mu_\alpha}}{\prod_{\alpha=1}^{m} [N^\alpha]! \, h^{\dtot N}} \int e^{-\beta H(\{\x_i, \p_i, \rot_i, \prot_i\})} \, d\x^{dN} d\p^{dN} d\rot^{(\dtot - d)N} d\prot^{(\dtot - d)N} \,.
\end{equation}
Here, $d$ is the dimension of space, $\dtot = d(d+1) / 2$ is the combined number of translational and rotational degrees of freedom, $N^\alpha$ is the number of particles of species $\alpha \in (1, ..., m)$, $N = \sum_{\alpha=1}^m N^\alpha$ is the total number of particles, $\beta = (k_\mathrm{B}T)^{-1}$ is inverse temperature ($k_\mathrm{B}$ is Boltzmann's constant), and $h$ is a reference phase space volume, which can be chosen arbitrarily since we do not consider any quantum effects~\cite{Cates.2015, Klein.2018}.
The integral runs over the $N$ particle positions $\x_i$ and orientations $\rot_i$ together with their conjugate translational and orientational momenta, $\p_i$ and $\prot_i$.
Note that Eq.~\eqref{eq:start} does not contain any Jacobian factors, regardless of how the particle orientations are parameterized, since the phase space integral is formulated in canonical coordinates.

The Hamiltonian is given by
\begin{equation}
    H(\{\x_i, \p_i, \rot_i, \prot_i\}) = \sum_{i=1}^N \left[\frac{\p_i^{\mathsf{T}} \p_i}{2m_{\alpha(i)}} + \frac{1}{2} \prot_i^{\mathsf{T}} [W^{\mathsf{T}}(\rot_i) \, \mathcal{I}_{\alpha(i)} W(\rot_i)]^{-1} \prot_i \right] + V(\{\x_i, \rot_i\}) \,,
\end{equation}
where $V(\{\x_i, \rot_i\})$ is the (effective~\cite{Frenkel.2002}) interaction energy between the particles,  $m_\alpha$ is the mass of particle species $\alpha$, $\alpha(i)$ is the particle species of particle $i$, $\mathcal{I}_\alpha$ is the inertia tensor of particle species $\alpha$, and $W(\rot_i)$ is the matrix relating the rate of change of the coordinates to the body-frame angular velocity, which is independent of the parametrization.
\end{widetext}

We will treat both SO(2) and SO(3) rotations, for which we have
\begin{equation}
     W_{\mathrm{SO}(2)}(\phi) = 1 \,,
 \end{equation}
in two dimensions and
\begin{equation}\label{eq:Wrot}
     W_{\mathrm{SO}(3)}(\phi, \theta, \chi) = \left[\begin{array}{ccc}
        \cos(\theta)\cos(\chi) & \sin(\chi) & 0 \\
        -\cos(\theta)\sin(\chi) & \cos(\chi) & 0 \\
        \sin(\theta) & 0 & 1
        \end{array}\right]\,,
\end{equation}
in three dimensions.
Here and throughout the paper, we parameterize three-dimensional rotations with improper Euler (Tait-Bryan) angles in XYZ convention, $\rot = (\phi, \theta, \chi)$, meaning that any rotation is decomposed as 
\begin{equation}
    R(\phi, \theta, \chi) = R_X(\phi)R_Y(\theta)R_Z(\chi) \,,
\end{equation}
where $R_i$ is a rotation around the $i$-axis.
The angles run over $\phi \in [0, 2\pi), \theta \in [-\pi/2, \pi/2], \chi \in [0, 2\pi)$.
See Appendix~\ref{app:so3} for a derivation of $W$ and more details on calculation and integration on $\mathrm{SO}(3)$.

Following Gray and Gubbins~\cite{gray1984}, we now integrate out the momenta of each particle separately. We define
\begin{equation}
      \Lambda^\mathrm{t}_\alpha = \frac{1}{h^d} \int e^{-\beta / (2m_{\alpha}) \, \p^{\mathsf{T}} \p} d\p^d = \left[\frac{2\pi m_\alpha}{\beta h^2}\right]^{d/2} \,
\end{equation}
for the linear momenta and
\begin{align}
     \Lambda^\mathrm{r}_\alpha &= \frac{\varrho^{-1}_{\sod}(\rot)}{h^{\dtot - d}} \int e^{-\beta/2 \, \prot^{\mathsf{T}} (W(\rot)^{\mathsf{T}} \mathcal{I}_\alpha W(\rot))^{-1} \prot } d\prot^{\dtot - d} \nonumber \\
    &= \left[\frac{2\pi}{\beta h^2}\right]^{(\dtot - d)/2} \sqrt{\det \mathcal{I}_\alpha} \,
\end{align}
for the orientational momenta.
In the last expression, we have explicitly separated out the orientational volume density
\begin{equation}
    \varrho_{\sod}(\rot) = \begin{cases}
        1 \quad &\text{if } d=2 \,, \\
        \cos(\theta) \quad &\text{if } d=3\,,
    \end{cases}
\end{equation}
which emerges from the integration over $\prot$.
Note that any additional internal degrees of freedom of a particle that do not couple to the degrees of freedom of any other particle can similarly be integrated off to yield a constant factor per particle, which can be absorbed in these lambda factors as well.

Defining $\lambda_\alpha = [\Lambda_\alpha^\mathrm{t} \Lambda_{\alpha}^\mathrm{r}]^{-1/d}$, we can now write the grand canonical partition function as
\begin{equation}\label{eq:Zconf}
    \Z = \sum_{\{N^\alpha\}} \frac{e^{\beta \sum_{\alpha=1}^m N^\alpha \mu_\alpha}}{\prod_{\alpha=1}^m [N^\alpha]! \, \lambda_\alpha^{d N^\alpha}} \, Q_{\{N^\alpha\}} \,,
\end{equation}
where we defined the configurational integral
\begin{equation}\label{eq:Q}
    Q_{\{N^\alpha\}} = \int e^{-\beta V(\{\x_i,\rot_i\})}\,\dstd \,.
\end{equation}
Here, we have absorbed the emerging $\varrho_{\sod}$ into the definition of the orientational volume form
\begin{equation}\label{eq:orient_measure}
    d\bm{\Psi} = \varrho_{\sod} \, d\bm{\psi}^{\dtot - d} = \begin{cases}
        d\phi \quad &\text{if } d=2 \,, \\
        \cos(\theta) \, d\phi \, d\theta \, d\chi \quad &\text{if } d=3\,.
    \end{cases}
\end{equation}
This is the natural volume form (the so-called \emph{Haar measure}~\cite{Bump.2013}) on SO($d$), which allows us to interpret Eq.~\eqref{eq:Q} geometrically as an integral over the configuration space of the particles~\cite{gray1984}.
$d\bm{\Psi}$ is invariant under a change of reference orientation and defines a total volume on the rotation groups,
\begin{equation}
    |\sod| = \int_{\sod} d\bm{\Psi} =  \begin{cases}
        2\pi \quad &\text{if } d=2 \,, \\
        8\pi^2 \quad &\text{if } d=3\,.
    \end{cases}
\end{equation}

\subsection{The ``structure expansion''}
\subsubsection{Expanding the partition function}
We are predominantly interested in the assembly and aggregation of anisotropic and undeformable particles with pairwise interactions. 
We imagine that particles carry a number of binding sites on their surface that interact with the binding sites on other particles.
Here and throughout, we define the \emph{pose} $\q = (\x,\rot)$ (and its differential $\dq = d\bm{x}^d \, \dso$), which corresponds to the translational and orientational degrees of freedom of a particle.

We describe the interaction between site $a$ on particle species $\alpha$ and site $b$ on particle species $\beta$ by a short-ranged potential well $A^{ab}_{\alpha\beta}(\q,\q') \le 0$.
We will call $A^{ab}_{\alpha\beta}(\q,\q')$ the attractive contribution to the total potential, where here and throughout, ``attractive'' and ``repulsive'' refer to the sign of the energy, not to the direction of the interaction force: an attractive contribution lowers the interaction energy below zero.
In addition to the binding site interactions, particles interact through a potential $R_{\alpha\beta}(\q,\q') \ge 0$, which typically describes excluded volume and will be referred to as the repulsive contribution.

\begin{figure*}
    \centering
    \includegraphics[width=\linewidth]{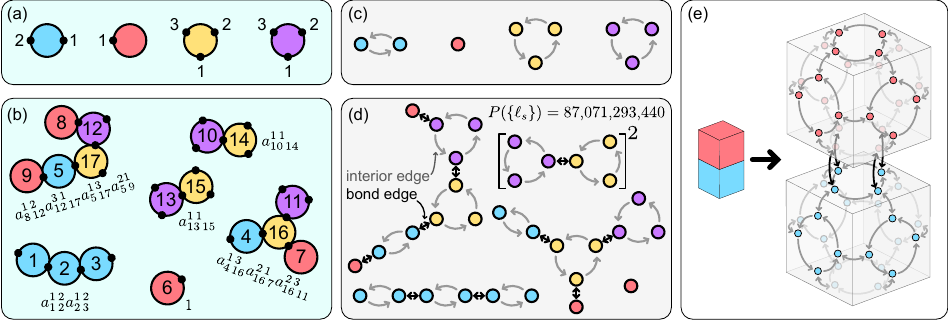}
    \caption{Structures and their graph encoding. (a) Example cartoon of four distinct particle types, which differ in the placement of their binding sites (labeled black dots). (b) Example cartoon of a system configuration in which 17 particles have arranged into 6 distinct structures. Shown below each structure are the corresponding factors of $a^{ab}_{ij}$. The product over the factors of all structures corresponds to one term in Eq.~\eqref{eq:q_def}. (c) The graph representations of the particle types in (a). In two dimensions, each particle's symmetry group is a cyclic group $C(n)$, which we encode as a directed cycle of $n$ graph vertices. If the binding sites are all equivalent and arranged symmetrically, as is the case here, the graph vertices all carry the same color, which encodes the $n$-fold symmetry of the particles. For asymmetric particles, different colors can be introduced to break the symmetry of the graph encoding~\cite{Huebl.2025}. (d) Decomposition of the system configuration in (b) into the graph representations of the structures. At the level of the graph representation, we lose the labeling of particles that was present in (b). Correct bookkeeping of all terms in Eq.~\eqref{eq:q_def} requires the introduction of the combinatorial factor $P(\{\ell_s\})$ (Eq.~\eqref{eq:W}), which counts the number of labeled configurations that correspond to the same (unlabeled) graph representation. (e) The graph representation of a dimer of particles with cubic (octahedral) symmetry. In three dimensions it can be necessary to represent one binding site with multiple graph vertices (as seen on the faces of the cubes), which are required to encode the rotational symmetry along the binding axis. The outlines of the cubes are shown as a visual aid.}
    \label{fig:graphs}
\end{figure*}

Under these assumptions, the total interaction energy decomposes as
\begin{align}\label{eq:V_decomp}
    V(\{\q_i\})
    &= \sum_{i<j} V_{ij}(\q_i,\q_j) \nonumber \\
    &= \sum_{i<j}\Bigg[\, R_{ij}(\q_i,\q_j)
        + \sum_{a,b} A^{ab}_{ij}(\q_i,\q_j)\Bigg]\,,
\end{align}
where $V_{ij}$ is the interaction between particles $i$ and $j$, the sum over $a$ runs over the binding sites of particle $i$ and the sum over $b$ over those of particle $j$.
From here on we suppress the arguments, writing e.g. $V_{ij}=V_{ij}(\q_i,\q_j)$.
We assume that the repulsive and attractive contributions do not overlap in range: $R_{ij}=V_{ij}$ wherever $V_{ij}\ge 0$, and $\sum_{a,b}A^{ab}_{ij}=V_{ij}$ wherever $V_{ij}<0$ (this could also be taken as the definition of the repulsive and attractive parts of the potential).
This decomposition is similar in spirit to the approaches of Wertheim~\cite{wertheim1, wertheim2} and Lockett~\cite{lockett}, but our ultimate goals are different: whereas these authors focus on bulk thermodynamics, we want to describe the statistics of the emerging self-assembled structures.

We now perform a cluster expansion~\cite{mayer.1940,Kardar.2007} in the attractive interaction terms only. 
We introduce the Mayer functions of the attractive bonds, $a^{ab}_{ij} = e^{-\beta A^{ab}_{ij}} - 1$, while keeping the repulsive terms intact through $r_{ij} = e^{-\beta R_{ij}}$.
The configurational integral Eq.~\eqref{eq:Q} then becomes
\begin{widetext}
\begin{align}\label{eq:q_def}
    Q_{\{N^\alpha\}}
    &= \int \prod_{i<j}\Bigg(r_{ij}\prod_{a,b}\bigl(1+a^{ab}_{ij}\bigr)\Bigg)\,\dq^N \nonumber \\
    &= \int \Bigg(\prod_{i<j} r_{ij}\Bigg)
       \Bigg[\,1 + \sum_{i<j}\sum_{a,b} a^{ab}_{ij}
       + \sum_{i<j}\sum_{i'<j'}\sum_{a,b}\sum_{a',b'} a^{ab}_{ij}\,a^{a'b'}_{i'j'}
       + \dotsb \Bigg]\,\dq^N\,.
\end{align}
\end{widetext}
The integral depends implicitly on the particle numbers $N^\alpha$, since these determine which particles and interactions are present.

Intuitively, each term in these sums represents a specific configuration of the system, in which each particle is bound to a specific set of other particles, as determined by the matched indices of the $a^{ab}_{ij}$ factors~\cite{Kardar.2007}, as sketched in Fig.~\ref{fig:graphs}(a-b).
Each configuration therefore decomposes into a product of what we call \emph{structures}, i.e., groups of particles that are connected to each other through bonds.
Since many configurations differ only in how the same structures are distributed among the particles, $Q_{\{N^\alpha\}}$ can be reorganized as a sum over the numbers of each type of structure, which is the form that will eventually lead us to the equilibrium number densities of the structures.

Formally, we represent each structure $s$ by a graph whose vertices $\mathcal V(s)$ correspond to binding sites, as shown in Fig.~\ref{fig:graphs}(c-d).
The graph representations carry two types of edges.
Undirected \emph{bond edges} connect sites on different particles and correspond to factors $a^{ab}_{ij}$, as in the standard cluster expansion~\cite{Kardar.2007}.
We denote the set of bond edges by $\mathcal E(s)$, and write a bond edge as $e=\{(i,a),(j,b)\}$ joining site $a$ of particle $i$ to site $b$ of particle $j$.
Directed \emph{interior edges} connect sites belonging to the same particle and encode which sites belong to which particle.
We denote the particles of a structure by $\mathcal P(s)$.
Frucht's theorem~\cite{handbook_comb} guarantees that the interior edges can be chosen so that the automorphism group of the graph of an isolated particle equals the particle's symmetry group, which enables computational enumeration of structures and automatic calculations of their symmetries~\cite{Huebl.2025}.
In three dimensions, however, it can become necessary to encode one binding site through multiple vertices in the graph representation, as shown in Fig.~\ref{fig:graphs}(e).

Let $\mathcal S$ denote the (potentially unbounded) set of all structures that may form, which is determined by the specificity of the attractive interactions, often called the \emph{binding rules} of the system~\cite{Huebl.2025, Hayakawa.2024}.
Distributing the $r_{ij}$ over the sum, each structure $s \in \mathcal{S}$ contributes a factor
\begin{equation}\label{eq:gbar}
    \bar g_s = \Bigg(\prod_{\{i,j\}\subseteq\mathcal P(s)} r_{ij}\Bigg)
               \prod_{\{(i,a),(j,b)\}\in\mathcal E(s)} a^{ab}_{ij}\,,
\end{equation}
where the repulsive product runs over all particle pairs within the structure.
A generic term in Eq.~\eqref{eq:q_def} can be written as a product over structures,
\begin{equation}
    r^\mathrm{ex}_{\{\ell_s\}}\prod_{s\in\mathcal S}\bar g_s^{\,\ell_s}\,,
\end{equation}
where $\ell_s$ is the number of copies of structure $s$ and $r^\mathrm{ex}_{\{\ell_s\}}$ is the product of all repulsive factors $r_{ij}$ acting between particles of different structures.
This factor depends on how the particles are grouped into structures, as indicated by the subscript ${\{\ell_s\}}$, and differs from term to term.
The configurational partition function is the sum over all assignments compatible with the particle numbers,
\begin{equation}\label{eq:Q_clusters}
    Q_{\{N^\alpha\}}
    = \sum_{\{\ell_s\}}^{\sum_{s \in \mathcal{S}}\ell_s\,n^\alpha_s = N^\alpha} P(\{\ell_s\})
      \int r^\mathrm{ex}_{\{\ell_s\}}\prod_{s\in\mathcal S}\bar g_s^{\,\ell_s}\,\dq^N\,,
\end{equation}
where $n^\alpha_s$ is the number of particles of species $\alpha$ in structure $s$.
In Eq.~\eqref{eq:Q_clusters} we have rewritten $Q_{\{N^\alpha\}}$ from the original sum over system configurations to a sum over structure counts $\ell_s$, which will play an important role going forward.

The combinatorial factor $P(\{\ell_s\})$ counts the number of ways $\{N^\alpha\}$ labeled particles can be grouped into $\{\ell_s\}$ copies of each structure $s$~\cite{Kardar.2007} (see Fig.~\ref{fig:graphs}(d)).
It receives contributions from particle exchanges within a structure and from exchanges of identical structures.
The number of within-structure particle permutations that leave a structure invariant is its \emph{symmetry number} $\sigma_s$.
Moreover, if some particles are already symmetric, then for each symmetric particle in a structure, there will be $\sigma_\alpha$ equivalent ones, where $\sigma_\alpha$ is the symmetry number of the particle species.
With the graph representation described above, both $\sigma_s$ and $\sigma_\alpha$ equal the size of the structure (respective particle) graph's automorphism group~\cite{Huebl.2025}, and they, of course, coincide if a structure is a free monomer.

Since the number of ways of permuting the $\ell_s$ copies of structure $s$ is simply $\ell_s!$, we have
\begin{equation}\label{eq:W}
    P(\{\ell_s\}) = \frac{\prod_{\alpha=1}^m N^\alpha! \, \sigma_\alpha^{N^\alpha}}
                         {\prod_{s \in \mathcal{S}} \sigma_s^{\,\ell_s}\,\ell_s!}\,.
\end{equation}
As a side note, we compare this with the conventional cluster expansion, where all structures of the same size are grouped into one ``cluster''~\cite{Kardar.2007}.
The symmetry number of the sum over all labeled graphs on $k$ vertices is $k!$, so, assuming all particle symmetry numbers are $\sigma_\alpha = 1$ for simplicity, the conventional cluster integrals $\bar b_k$ are related to our more fine-grained factors by $\bar b_k = \sum_{\{s\in\mathcal S | \,n_s=k\}}(k!/\sigma_s)\,\bar g_s$, where $n_s$ is the number of particles in structure $s$.

\subsubsection{Rigid-structure approximation}
We now make a critical approximation: we assume that all structures are sufficiently rigid, such that the steric interactions between structures depend only on their center-of-mass coordinates, and not on the coordinates of their individual particles.
Concretely, we replace the product of inter-structure repulsions between two structures $s$ and $s'$ by a single factor that depends only on their center-of-mass coordinates,
\begin{equation}\label{eq:rss}
     \prod_{i\in\mathcal P(s)}\prod_{j\in\mathcal P(s')}
        r_{ij}(\q_i,\q_j) \approx \tilde{r}_{ss'}(\bm Q_s, \bm Q_{s'})\,
\end{equation}
where $\bm Q_s$ is the center-of-mass pose of structure $s$ and $\tilde{r}_{ss'}$ approximates the repulsive interactions between two rigid structures $s$ and $s'$.
This approximation neglects the ``floppiness'' of the inter-structure repulsions and is valid when the binding interactions are strongly locking, i.e. when  each structure has a unique, narrow energy minimum.

$\bar g_s$ depends only on the internal coordinates of structure $s$ and not on its center of mass, whereas, after appealing to the rigid-structure approximation, the inter-structure interactions only depend on the center of mass coordinates of a structure.
This separation allows us to integrate off the internal coordinates of each structure separately.
We define the \emph{structure integral}
\begin{equation}\label{eq:gs}
    g_s = \lim_{\vol\to\infty}\frac{1}{|\sod|\,\vol}
          \int \bar g_s\,\dq^{n_s}\,,
\end{equation}
where $n_s = \sum_{\alpha=1}^m n^\alpha_s$ is the number of particles in structure $s$ and $\vol$ is the volume of the system.

Substituting Eqs.~\eqref{eq:rss} and \eqref{eq:gs} into Eq.~\eqref{eq:Q_clusters} factorizes the internal integrals from the
center-of-mass integrals,
\begin{align}\label{eq:Q_factored}
    Q_{\{N^\alpha\}}
    &=  \bigg(\prod_{\alpha=1}^m N^\alpha! \, \sigma_\alpha^{N_\alpha}\bigg) \nonumber \\
      &\times \sum_{\{\ell_s\}}^{\sum_{s \in \mathcal{S}}\ell_s\,n^\alpha_s = N^\alpha}
      \Bigg[\int \tilde{r}^\mathrm{ex}_{\{\ell_s\}}\,d\bm{Q}^{\ell}\Bigg]
      \prod_{s \in \mathcal{S}} \frac{(g_s/\sigma_s)^{\ell_s}}{\ell_s!}\,,
\end{align}
where $\ell=\sum_{s \in \mathcal{S}}\ell_s$ is the total number of structures and the remaining integral runs over their center-of-mass coordinates only.
Here we write $\tilde{r}^\mathrm{ex}_{\{\ell_s\}}$ for the repulsive interactions between structures in the rigid-structure approximation, which only depend on the center-of-mass coordinates of the structures.
Inserting Eq.~\eqref{eq:Q_factored} into the grand canonical partition function of the previous section and rearranging the sums, we obtain
\begin{equation}\label{eq:Z_clusters}
    \Z = \sum_{\{\ell_s\}} \prod_{s \in \mathcal{S}} \frac{z_s^{\,\ell_s}}{|\sod|^{\ell_s} \, \ell_s!}
         \int e^{-\beta\sum_{m<n}\tilde R_{mn}(\bm Q_m,\bm Q_n)}\,
         d\bm{Q}^{\ell}\,,
\end{equation}
where $m,n$ label individual copies of structures, in the same way $i,j$ label individual particles in the expressions above, and where we have inserted factors of $|\sod|$ for later convenience.
$\tilde R_{mn} = -\beta^{-1}\log \tilde{r}_{mn}$ is the effective inter-structure potential in our rigid-structure approximation.
As on the particle level, $\tilde R_{mn}$ depends on $m$ and $n$ only through their structure ``species'', $\tilde R_{mn} = \tilde R_{s(m)\,s(n)}$, where $s(m)$ is the structure of which $m$ is a copy, analogous to the species $\alpha(i)$ of particle $i$ before.
The \emph{structure fugacities} are
\begin{equation}\label{eq:zs}
    z_s = |\sod|\, \frac{e^{\beta\sum_{\alpha=1}^m n^\alpha_s\mu_\alpha}}
               {\prod_{\alpha=1}^m (\lambda_\alpha^d / \sigma_\alpha)^ {n^\alpha_s}}\,
          \frac{g_s}{\sigma_s}\,.
\end{equation}

Equation~\eqref{eq:Z_clusters} has a clear interpretation: $\Z$ is the grand canonical partition function of a system whose particles are the rigid structures $s$, with fugacities $z_s$ and pairwise interactions $\tilde R_{mn}$.
However, unlike the original single-particle fugacities, the $z_s$ cannot be tuned independently; they are fixed by the chemical potentials and binding interactions of the constituent particles.

\subsubsection{Interactions between structures}
Because Eq.~\eqref{eq:Z_clusters} can be interpreted as the partition function of a system containing interacting structures, we may treat the resulting partition function using any method we desire, including a second, standard cluster expansion~\cite{Kardar.2007}.
Let $b^{(k)}_{s_1\cdots s_k}$ denote the connected ``meta-cluster'' integrals, defined as
\begin{align}\label{eq:bk}
    &b^{(k)}_{s_1\cdots s_k} = \nonumber \\
    &\lim_{\vol\to\infty}\frac{1}{|\sod|^k\,\vol} \int \sum_{c \in \mathcal{C}^k_{\{s_i\}}} \, \prod_{(m, n) \in \mathcal{E}(c)} \left(\tilde{r}_{mn} - 1\right)\,d\bm{Q}^{k}\,.
\end{align}
Since these interactions do not involve binding sites, but are directly between structures, we do not need interior edges to encode a cluster.
We can instead represent each cluster as a ``normal'' graph, with each vertex corresponding to one structure, as in the standard cluster expansion~\cite{Kardar.2007}.
In the expression above,  $\mathcal{C}^k_{\{s_i\}}$ is the set of all connected labeled graphs on $k$ vertices, where vertex $1$ carries species $s_1$, vertex $2$ carries $s_2$, and so on.
$\mathcal{E}(c)$ denotes the edges of $c$.
Because of the sum over all labeled graphs of the given vertex colors, $b^{(k)}_{s_1\cdots s_k}$ is fully symmetric in all indices, no graph symmetry numbers enter.
Note that $b^{(1)}_s = 1$ for all $s$.

The standard linked-cluster theorem~\cite{Kardar.2007} then lets us express the logarithm of the grand canonical partition function as a sum over the connected meta-cluster integrals,
\begin{align}\label{eq:logZ}
    \frac{\log\Z}{\vol}
    &= \sum_{k=1}^\infty \frac{1}{k!}
       \sum_{s_1\in\mathcal S}\cdots\sum_{s_k\in\mathcal S}
       b^{(k)}_{s_1\cdots s_k}\,z_{s_1}\cdots z_{s_k} \nonumber \\
    &= \sum_{s\in\mathcal S} z_s
       + \frac{1}{2}\sum_{s\in\mathcal S}\sum_{s'\in\mathcal S}
         b^{(2)}_{ss'}\,z_s z_{s'} + \dotsb\,.
\end{align}
In the dilute limit ($z_s\to 0$), only the $k=1$ term survives, and the grand canonical partition function reduces to that of an ideal gas of non-interacting structures,
\begin{equation}\label{eq:ideal}
    \log\Z \approx \vol \sum_{s\in\mathcal S} z_s\,.
\end{equation}
This limit corresponds to \emph{ideal aggregation} and is the main focus of the remainder of the paper.

\subsection{Structure number densities and yields}
\subsubsection{Structure densities in Mayer convention}
We can use the expression for the grand canonical partition function to compute the number densities and yields of the various emerging structures.
In Eq.~\eqref{eq:Z_clusters} we have effectively divided phase space into all the possible groups of $\{\ell_s\}$ copies of the various structures.
If we interpret $\ell_s$ as the number of structures present in the system, we can compute the structure number densities from thermal averages of $\ell_s$.
Our choice of expanding in only the negative (``attractive'') part of the interactions ensures that the probability weights of all $\ell_s$ are always positive.

We can compute the equilibrium average structure count $\langle \ell_s \rangle$ of a structure $s$ by multiplying each term in Eq.~\eqref{eq:Z_clusters} by its respective structure count and dividing by $\Z$.
A more convenient way to perform the same computation is to view $\log\Z$ as a function of the $z_s$ and differentiate:
\begin{equation}
    \langle \ell_s \rangle = z_s\frac{\partial}{\partial z_s} \log\Z \,.
\end{equation}
This gives the well-known~\cite{guldberg1879, hill1986, israelachvili2010intermolecular, Kampen1992} and important result
\begin{equation}\label{eq:ell}
    \langle \ell_s \rangle = \vol \, \frac{z_s}{\gamma_s} \,,
\end{equation}
where $\gamma_s$ is the activity coefficient~\cite{hill1986} of structure $s$.
It carries all interactions between structures (non-ideal effects) and by Eq.~\eqref{eq:logZ} is given by $\gamma_s^{-1} = 1+\sum_{s'}b^{(2)}_{ss'}z_{s'}+\dotsb$.

In ideal aggregation ($\gamma_s = 1$), to which we will restrict ourselves from now on, Eq.~\eqref{eq:ell} shows that the equilibrium count of a structure in the dilute limit is proportional to its fugacity.
It is straightforward to show that the moments
\begin{equation}
    \langle \ell_s^n \rangle = e^{-\vol z_s} \sum_{k=0}^\infty k^n \frac{(\vol z_s)^k}{k!} \,,
\end{equation}
coincide with the moments of a Poisson distribution, meaning that the structure numbers are Poisson-distributed~\cite{Kampen1992} with a mean of $\vol z_s$.
In the thermodynamic limit, the distribution is therefore strongly peaked at the mean value $\langle \ell_s \rangle$.

We define the equilibrium structure number densities $\rho_s = \langle \ell_s \rangle / \vol$, which, using Eq.~\eqref{eq:zs}, can be expressed as
\begin{equation}
    \rho_s = |\sod| \frac{e^{\beta \sum_{\alpha=1}^m n^\alpha_s \mu_\alpha}}{\prod_{\alpha=1}^m (\lambda_\alpha^d / \sigma_\alpha)^{n^\alpha_s}} \frac{g_s}{\sigma_s}  \,.
\end{equation}
We can transform this into a tidier form by redefining the chemical potentials.
Introducing the shift $\mu_\alpha \to \mu_\alpha + \beta^{-1}\log (\cref\lambda_\alpha^{d} / \sigma_\alpha )$ absorbs all $\lambda$ and $\sigma_\alpha$ factors into an arbitrary reference density $\cref$ whose choice does not influence any observable quantities~\cite{Cates.2015, Klein.2018}.
This explicitly shows that individual particle attributes (such as particle mass or moment of inertia) or any internal degrees of freedom that do not couple to interactions cannot affect the outcome of the assembly.
All of these attributes can be integrated out and only contribute to the $\lambda_\alpha$, which are absorbable into the chemical potentials.
Note, however, that $|\sod|$, the volume of the orientation group, cannot be scaled away.
While we are free to redefine the orientational volume element (Eq.~\eqref{eq:orient_measure}), which rescales $\Omega_s$ by a factor that scales identically to $\cref$, the integral over the center of mass orientation of the structure survives, no matter which normalization we choose.
Similarly, the symmetry numbers of the particles $\sigma_\alpha$ remain important for the number densities of free monomers.

Using the redefined chemical potentials, we can write the structure number densities in compact form:
\begin{equation}\label{eq:rho_omega}
    \rho_s = \Omega_s e^{\beta\left(\sum_{\alpha=1}^mn^\alpha_s \mu_\alpha - E_s\right)}  \,,
\end{equation}
where $E_s$ is the potential energy of the structure at its energy minimum, and we defined the \emph{configurational (or entropic) partition function} $\Omega_s$.

To calculate $\Omega_s$, we now make a final simplification: we assume that the repulsive part of the potential is only relevant for interactions between structures and can be neglected in Eq.~\eqref{eq:gs}.
Within a structure, the pair potential then reduces to $V_{ij} \approx A^{ab}_{ij}$, where $a$ and $b$ are the binding sites through which $i$ and $j$ are bound.
This requires that the structure has no large fluctuations or zero modes that bring non-bonded particles into contact, so this approximation is closely related to the rigid-structure approximation we made earlier.
For structures where this assumption is violated, more elaborate approaches are required to evaluate the entropic partition function~\cite{Holmes-Cerfon.2013, Kallus.2017}.
Using this assumption and the definition of $g_s$, we can write 
\begin{equation}\label{eq:Omega_s}
\Omega_s = \frac{\cref^{n_s}}{\sigma_s} e^{\beta E_s} \lim_{\vol\to\infty}\frac{1}{\vol}
      \int \prod_{(i,j) \in \mathcal{E}(s)} \left[e^{-\beta V_{ij}(\q_i,\q_j)} -1\right] \,\dq^{n_s} \,,
\end{equation}
where $\mathcal{E}(s)$ is the list of bonds between the particles in the structure $s$. Each bond here corresponds to one specific pair of binding sites, so that each factor in Eq.~\eqref{eq:Omega_s} only receives contributions from a single energy minimum of the pair potential.
Bonds that are equivalent under particle symmetries are accounted for by the symmetry numbers $\sigma_s$.
Methods for evaluating this expression will be discussed in Sections~\ref{sec:entropy1}-\ref{sec:entropy2}.

By defining structure counts in terms of the $\ell_s$, we have implicitly chosen a convention for what we mean by a physical structure:
this choice corresponds to defining the phase space volume corresponding to a structure $s$ as the weighted integral in Eq.~\eqref{eq:Omega_s}.
The structure limits are implicitly defined through the Mayer functions $e^{-\beta V_{ij}(\bm{q_i}, \bm{q_j})} - 1$.
Every configuration in which all bonds have some attractive energy contributes to the structure weight.

This convention for defining a structure is sometimes called the \emph{Mayer} convention~\cite{mayer.1940, Hill.1955}.
The Mayer convention has the advantage that it reduces the system to an ideal gas if the interactions between the particles are turned off (all number densities except for those of the individual monomers go to zero).
Furthermore, we do not need to manually define a cutoff range that separates particles in a structure from particles outside of the structure, since the Mayer functions automatically weigh configurations by their bond energy.
Unless otherwise stated, we will employ the Mayer convention in this paper.

\subsubsection{Structure densities in positional convention}\label{sec:positional_main}
While the Mayer convention has practical and aesthetic advantages, it is usually not the definition of number density that is measured in experiments or simulations.
Many experiments and almost all simulations use a positional measurement to define structures.
We describe such a measurement through an indicator function $\chi_s(\bm{q}_1, \ldots, \bm{q}_{n_s})$ that returns $1$ if the measured particles are arranged in the shape of structure $s$ (now defined using positional and orientational criteria that $\chi_s$ computes) and returns $0$ otherwise.

We show in Appendix~\ref{app:positional} that the positional number densities $\rho_s^\chi$ defined through $\chi_s$ and the Mayer definition coincide in most settings.
Specifically, the number densities in the different conventions are related via
\begin{equation}\label{eq:pos_main}
    \frac{\rho^{\chi}_s}{\rho_s} = \frac{\Omega^\chi_s}{\Omega_s}\Big[1+O\big(\rho_{\mathrm{tot}}\,v^\theta_s\big)\Big]\,,
\end{equation}
where
\begin{equation}\label{eq:gchi}
    \Omega^\chi_s = \frac{\cref^{n_s}}{\sigma_s} e^{\beta E_s} \lim_{\vol\to\infty}\frac{1}{\vol}\int_{\chi_s} \prod_{(i,j) \in \mathcal{E}(s)} \,e^{-\beta V_{ij}(\q_i, \q_j)}\,\dq^{n_s}
\end{equation}
is the entropic partition function in the positional convention.
It is the equivalent of Eq.~\eqref{eq:Omega_s} with $e^{-\beta V}$ in place of the Mayer functions and the region of integration restricted by the indicator function $\chi_s$.
$\rho_{\mathrm{tot}}$ is the total structure density and $v^\theta_s$ the volume of the shell around $s$ within which another particle is registered as a contact but does not yet overlap.
For short ranged bonds and assuming ideal aggregation, $\rho_{\mathrm{tot}}v^\theta_s$ is a small quantity that can be neglected.
If the entropic partition function is dominated by its value at a deep and unique energy minimum, and $\chi_s$ is properly defined to include that minimum, we also have $\Omega^\chi_s \approx \Omega_s$ and both definitions of a structure coincide.
However, for structures with shallow energy minima, the two definitions diverge, as shown explicitly in Section~\ref{sec:KF}.

\subsection{Converting between thermodynamic ensembles}\label{sec:ensembles}
Thus far, we have carried out all calculations in the grand canonical ensemble.
For many practical applications the canonical ensemble is more convenient, since it takes particle number densities $\phi_\alpha$ as inputs, which have a direct experimental significance.
The two ensembles are related by the Legendre transform of $\log\Z$.
Specifically, the free energy density is given by
\begin{equation}\label{eq:legendre}
    f(\{\phi_\alpha\}) = \max_{\{\mu_\alpha\}}\left[\sum_{\alpha=1}^m \phi_\alpha\,\mu_\alpha - \frac{\log\Z}{\beta \vol}\right]\,.
\end{equation}
Equation~\eqref{eq:rho_omega} together with the particle conservation laws
\begin{equation}\label{eq:conservation}
    \phi_\alpha = \sum_{s \in \mathcal{S}} n^\alpha_s \rho_s(\mu_\beta) \,,
\end{equation}
determine the relationship between particle densities $\phi_\alpha$ and chemical potentials $\mu_\alpha$ in the equilibrium state.
We can use this relationship to rewrite the free energy, resulting in
\begin{equation}\label{eq:f}
    f = \beta^{-1}\sum_{s\in\mathcal S}\rho_s\Big[\log\frac{\rho_s}{\Omega_s e^{-\beta E_s}} - 1 \Big]
        + f^{\mathrm{ex}}\,.
\end{equation}
Here, we defined the excess free energy containing all non-ideal effects,
\begin{equation}\label{eq:fex_exact}
    f^{\mathrm{ex}} = \beta^{-1}\sum_{s\in\mathcal S}\rho_s\big(\log\gamma_s+1-\gamma_s\big) - \frac{1}{\beta \vol}\log\frac{\Z}{\Z_{\mathrm{id}}}\,,
\end{equation}
where $\log\Z_\mathrm{id} = \vol \sum_{s\in\mathcal{S}} z_s$ is the ideal grand canonical partition function.
The excess free energy vanishes for ideal aggregation.

The free energy of Eq.~\eqref{eq:f} is often taken as the starting point for a variational treatment in terms of the structure densities $\rho_s$~\cite{israelachvili2010intermolecular, Hagan.2021, hill1986}.
The equilibrium structure densities correspond to those $\rho_s$ that minimize Eq.~\eqref{eq:f} subject to the particle conservation laws Eq.~\eqref{eq:conservation}.

In ideal aggregation, the conversion between the ensembles boils down to inverting Eq.~\eqref{eq:conservation} to solve for chemical potentials in terms of particle densities.
The convexity of the right-hand side of Eq.~\eqref{eq:conservation} guarantees that there is always a unique solution.

\subsection{Example: Yield of a dimerizing system}\label{sec:yield-example}
To make these calculations clearer, we now explicitly derive the number densities and yields in a simple dimerizing system.
We consider the simple case of a single particle species, supplied at chemical potential $\mu$, that binds to itself with binding energy $\varepsilon$, resulting in only two possible structures: monomers and dimers.
Using Eq.~\eqref{eq:rho_omega}, the number density $\rho_1$ of monomers and $\rho_2$ of dimers under ideal aggregation are given by
\begin{equation}\label{eq:dimer-densities}
    \frac{\rho_1}{\cref} = |\sod| \, e^{\beta \mu} \,, \quad\quad \frac{\rho_2}{\cref} = |\sod| \, \cref \omega \, \frac{e^{\beta (2\mu + \varepsilon)}}{2} \,,
\end{equation}
where $\omega$ denotes the bond volume of the dimer, which will be discussed more below.
Note the factor of $1/2$ in the number density of the dimer, which comes from the symmetry number $\sigma_2 = 2$. 
We assume that the particles themselves are asymmetric.
The yield $Y_2 = \rho_2 / (\rho_1 + \rho_2)$ of the dimer is given by
\begin{equation}
    Y_2 = \left[1 + \frac{2}{\cref \omega} e^{-\beta (\mu + \varepsilon)} \right]^{-1} \,.
\end{equation}

\begin{figure}
    \centering
    \includegraphics[width=\linewidth]{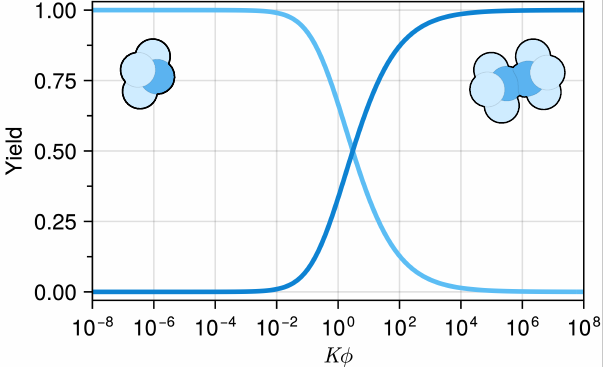}
    \caption{Yield of monomer (light blue) and dimer (dark blue) in a simple dimerizing system. The yield is a function of the product of the total particle number density $\phi$ and the equilibrium constant $K$.}
    \label{fig:dimeryield}
\end{figure}

In most cases, it is desirable to obtain number densities and yields not as a function of chemical potentials, but as a function of the particle number densities instead.
In this simple dimerizing system, we can perform the switch to the canonical ensemble analytically by inverting the conservation law of the particles (the single-species version of Eq.~\eqref{eq:conservation}) to solve for $\mu$:
\begin{equation}
    \phi(\mu) = \rho_1(\mu) + 2\rho_2(\mu) \,,
\end{equation}
where $\phi$ is the total number density of particles.
Substituting the resulting $\mu(\phi)$ into Eqs.~\eqref{eq:dimer-densities}, we find
\begin{align}
    \rho_1(\phi, \varepsilon) &= \frac{1}{4K}\left[\sqrt{1 + 8 K \phi} - 1 \right] \,, \nonumber \\
    \rho_2(\phi, \varepsilon) &= \frac{\phi}{2} - \frac{1}{8K}\left[\sqrt{1 + 8 K \phi} - 1 \right] \,,
\end{align}
where $K = \rho_2 / \rho_1^2 = \omega \, e^{\beta \varepsilon} / (2 |\sod|)$ is the equilibrium constant of the dimerization process.
The yield of the dimer as a function of $\phi$ is thus given by
\begin{equation}\label{eq:dimeryield}
    Y_2(\phi, \varepsilon) = \frac{\sqrt{1 + 8 K\phi} - 1}{\sqrt{1 + 8 K \phi} + 3} \,,
\end{equation}
which has the sigmoidal shape typical of yield curves in ideal aggregation (see Fig.~\ref{fig:dimeryield}).
Note that the arbitrary reference density $\cref$ drops out in the canonical formulation.

The binding energy, entropic partition function, and total particle density only enter this expression as a product, making $Y_2$ only a function of the single variable $K\phi$.
This holds generally whenever all possible structures in the system are treelike (and all bonds yield the same $K$), but fails to hold once some structures contain cycles.

\subsection{Bottom line}\label{sec:bottomline}
The main result of this section is a rigorous derivation of the expression for the equilibrium number densities of multi-component structures made from anisotropic particles, Eq.~\eqref{eq:rho_omega}, which was obtained using the ``rigid-structure'' approximation.
Assuming ideal aggregation and expressing the chemical potential $\mu_\alpha$ of particle species $\alpha$ in Eq.~\eqref{eq:rho_omega} in terms of the number density $\rho_\alpha$ of the free particles of that species results in the law of mass action~\cite{guldberg1879, hill1986, israelachvili2010intermolecular},
\begin{equation}\label{eq:massact}
    \rho_s = K_s \prod_{\alpha=1}^m \rho_\alpha^{n^\alpha_s} \,,
\end{equation}
where $\rho_s$ is the number density of a structure $s$ and $K_s$ is the \emph{equilibrium constant} of $s$. 

Equation~\eqref{eq:massact} is written in terms of the number densities of the free particles in equilibrium, $\rho_\alpha$.
These are a priori unknown in most settings, which makes this expression difficult to apply directly.
To compute structure number densities in terms of the total particle concentrations $\phi_\alpha$, we need to convert ensembles from the grand canonical ensemble to the canonical ensemble (see Section~\ref{sec:ensembles}).
In ideal aggregation, this conversion comes down to solving a system of polynomial equations,
\begin{equation}
    \phi_\alpha = \sum_{s \in \mathcal{S}} n^\alpha_s K_s \prod_{\alpha'=1}^m \rho_{\alpha'}^{n^{\alpha'}_s} \,,
\end{equation}
to obtain $\rho_\alpha$ in terms of $\phi_\alpha$.
Each possible structure $s \in \mathcal{S}$ contributes a term to this sum, meaning that the main difficulty in performing the ensemble conversion is enumerating the structures~\cite{Huebl.2025, Holmes-Cerfon.2016, arkus.2009}.
In simple cases, it is sometimes possible to perform sums over structures using transfer-matrix approaches~\cite{Murugan.2015, Huebl.2026prr}.

The equilibrium constants can be decomposed into energetic and entropic parts,
\begin{equation} \label{eq:Ks_2_46}
    K_s = \frac{\Omega_s}{\prod_{\alpha=1}^{n_\alpha} \Omega_\alpha} \, e^{-\beta E_s} \,.
\end{equation}
Here, $E_s$ is the ground state energy of structure $s$, $\Omega_s$ its entropic partition function, and $\Omega_\alpha$ are the entropic partition functions of the free monomers.
In our convention, $\Omega_\alpha = |\sod| \,\cref / \sigma_\alpha$, where $\cref$ is an arbitrary reference concentration that cancels out of the expression for $K_s$ with similar factors contained in $\Omega_s$.

Equilibrium constants are often converted into \emph{free energies of binding},
\begin{equation}
    \Delta G_s = - \frac{1}{\beta} \, \log\left(\cref^{n_s - 1} K_s\right) \,.
\end{equation}
In contrast to $K_s$, the value of $\Delta G_s$ does depend on the arbitrary reference concentration $\cref$~\cite{Gilson.2007}.
The reference is usually taken to be the \emph{standard concentration} $\cref = 1\,\mathrm{M} \approx 0.602 \, \mathrm{nm}^{-3}$.

$\Omega_s$ is a configuration space integral over the internal degrees of freedom of a structure.
Its precise expression depends on the convention we use to define a structure.
In the Mayer convention (Eq.~\eqref{eq:Omega_s}), we define a structure as a weighted integral over the entire configuration space.
In the positional convention (Eq.~\eqref{eq:gchi}), we define a cutoff region in configuration space that sharply separates the configurations that correspond to a structure from those that do not.
We have shown that this distinction usually does not matter in ideal aggregation, as long as $\Omega_s$ is dominated by the region around the structure's energy minimum (see Appendix~\ref{app:positional}).

However, no matter which convention is chosen, evaluating the integral expression for $\Omega_s$ is still a significant obstacle.
The remainder of the paper is devoted to approximation schemes that allow us to compute $\Omega_s$ in practice.

\section{The entropic partition function of treelike structures}\label{sec:entropy1}
In this section, we investigate the properties of the entropic partition function $\Omega_s$ and show how to evaluate it for treelike structures. Non-treelike structures will be discussed in Section~\ref{sec:entropy2}.
We also discuss a general class of interaction potentials that lead to a particularly straightforward evaluation of $\Omega_s$.

\subsection{General properties of the entropic partition function}\label{sec:entropy_general}
Because of translational and rotational invariance, any 4-argument rigid body potential can always be written in two-argument form:
\begin{equation}
    V(\x_i, \rot_i, \x_j, \rot_j) = V(R(\rot_j^{-1})(\x_i - \x_j), \rot_j^{-1} \rot_i) \,.
\end{equation}
where $\rot^{-1}$ is the inverse rotation of $\rot$, $\rot_j \rot_i$ denotes the composition of rotations, and we are committing a mild abuse of notation by assigning the same name to both the four-argument function on the left-hand side and the two-argument function on the right-hand side.
The change to relative coordinates,
\begin{align}\label{eq:svar}
    &\bm{x}_0 = \bm{x}_j \,, \quad &&\rot_0 = \rot_j \,, \nonumber \\
    &\bm{x} = R(\rot_j^{-1}) \,(\x_i - \x_j) \,, \quad &&\rot = \rot_j^{-1} \rot_i  \,, 
\end{align}
does not incur a Jacobian factor (see Appendix~\ref{app:so3}), since it merely amounts to a change of reference frame.
After this change of coordinates, the potential does not depend on $\bm{x}_0$ and $\rot_0$ anymore, and we can immediately integrate these off from the entropic partition function, Eq.~\eqref{eq:Omega_s}, to yield a factor $|\sod| \, \vol$.

This means that the entropic partition function of a dimer is always of the form
\begin{equation}
    \frac{\Omega_\mathrm{dimer}}{\cref} = \frac{|\sod|}{\sigma_s} \, \cref \omega \,,
\end{equation}
with the \emph{(effective) bond volume}
\begin{equation}\label{eq:omega}
    \omega = e^{\beta E}\, \int \left[e^{-\beta V(\bm{x}, \rot)} - 1\right] d\bm{x} \, \dso \,.
\end{equation}
Note that computing the bond volume is closely related to computing the second virial coefficient~\cite{Kardar.2007}.

If a structure is treelike (meaning it contains no loops, or in other words has exactly $n_s - 1$ bonds), we can perform the change of variables Eq.~\eqref{eq:svar} iteratively to integrate off particles one-by-one, yielding
\begin{equation}
    \frac{\Omega_\mathrm{tree}}{\cref} = \frac{|\sod|}{\sigma_s} \prod_{i=1}^{n-1} (\cref \omega_i) \,,
\end{equation}
where $n$ is the number of particles in the structure, and $\omega_i$ is the bond volume of the $i$th bond of the structure.
In particular, if all bonds have the same bond volume, $\omega_i \equiv \omega$, we have
\begin{equation}\label{eq:tree}
    \frac{\Omega_\mathrm{tree}}{\cref} = \frac{|\sod|}{\sigma_s} \, (\cref \omega)^{n-1} \,.
\end{equation}

If the integral in Eq.~\eqref{eq:omega} is dominated by its value at the energy minimum and $-\beta E \gg 1$, we can approximate the potential that one particle sees if the other one is fixed as $V \approx E + [\x, \rot]^\mathsf{T} H_\mathrm{b}\, [\x, \rot] / 2$, with $H_\mathrm{b}$ the Hessian matrix of the bond.
Dropping the constant term and evaluating the resulting Gaussian integral gives
\begin{equation}\label{eq:omega_harm}
    \omega \approx \left[\frac{2\pi}{\beta}\right]^\frac{\dtot}{2} \, \frac{1}{\sqrt{\det H_\mathrm{b}}} \,.
\end{equation}

\subsection{Example: Bond volume and dimerization yield of particles interacting with Kern-Frenkel potential}\label{sec:KF}
\begin{figure}
    \centering
    \includegraphics[width=\linewidth]{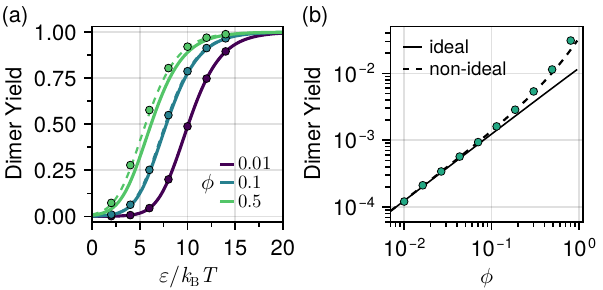}
    \caption{Dimer yield for particles interacting with Kern-Frenkel potential. (a) Dimer yield as a function of the binding energy $\varepsilon$, for different particle volume fractions $\phi$. Solid lines show the predictions of ideal aggregation using the positional definition of the number densities. Dashed lines show the lowest order non-ideal correction as discussed in the main text. Points show yield measured in Monte Carlo simulations of $N=4000$ particles. (b) Positional dimer yield in the absence of attractive interactions ($\varepsilon = 0$), showing the effect of accidental proximity. Solid line shows the ideal (positional) yield prediction. The dashed line shows the lowest order non-ideal correction. The points show yield measured in Monte Carlo simulations of $N=8000$ particles. Error bars were computed using Flyvbjerg–Petersen blocking~\cite{Flyvbjerg.1989} and are smaller than the marker size.}
    \label{fig:kern-frenkel}
\end{figure}
The Kern-Frenkel potential~\cite{Kern.2003} models the interaction between patchy particles via a combination of hard-sphere exclusion and a conic interaction well.
The relevant parameters are the sphere diameter $a$, the range of the interaction $\lambda$, and the (half-)opening angle of the patch $\delta$.
The bond volumes for both two-dimensional and three-dimensional Kern-Frenkel particles are given by
\begin{align}
    \omega^\mathrm{KF}_{2d} &= 2\delta^2 a^2(\lambda^2 - 1) \, \\
    \omega^\mathrm{KF}_{3d} &= \frac{32\pi^3}{3} \sin^4(\delta / 2) a^3 (\lambda^3 - 1)\,.
\end{align}
Here, we have adopted the positional definition of number densities (Section~\ref{sec:positional_main}), which in practice means that we drop the $-1$ term when computing the bond volume from Eq.~\eqref{eq:omega}, while restricting the integration domain to include only the interaction well.

Combining this with the yield calculations for a dimerizing system in Section~\ref{sec:yield-example}, we can quantitatively predict the dimerization yield of Kern-Frenkel particles.
For all predictions here, we treat only two-dimensional systems, and we choose $\lambda = 1.2$ and $\delta = 0.98 \times \mathrm{arcsin}(1/(2\lambda)) \approx 0.4212$, ensuring that the interaction patches are narrow enough to prevent any structures larger than dimers.
We then perform Monte Carlo simulations~\cite{ANDERSON2020109363, freud2020} on systems of $N$ particles for various values of the particle volume fraction $\phi$ and binding energy $\varepsilon$, and measure the resulting dimerization yields.

Figure~\ref{fig:kern-frenkel}(a) shows the dimerization yield for different binding energies and volume fractions.
The solid curves are predictions assuming ideal aggregation (Eq.~\eqref{eq:dimeryield} combined with  $\omega_{2d}^\mathrm{KF}$), which give decently accurate predictions even for high volume fraction, where non-ideal effects start to affect the results.
At $\phi=0.01$, ideal aggregation is expected to be almost exact, and indeed the average relative error at this low volume fraction is $1.1\%$, comparable to the simulation error of around $0.6\%$.
At an intermediate volume fraction of $\phi=0.1$, the error is around $4.5\%$, while at a high volume fraction of $\phi=0.5$, the error of the ideal theory reaches $15.5\%$.

We can improve our predictions by taking non-ideal effects into account.
While, in principle, we could use either the grand-canonical or the canonical theory to compute non-ideal yields, we find that the canonical theory behaves much more nicely when truncating at second order~\footnote{In the grand canonical case, the second order approximation leads to a quadratic equation for the number densities, which does not have a solution for all values of $\phi$ and $\varepsilon$. In the canonical case, the quadratic term is contained in the exponential, making the self-consistent equation solvable over a larger range of parameter values.}.
Minimizing the canonical free energy, Eq.~\eqref{eq:f}, using the second order expression for the excess free energy,
\begin{equation}
    f^\mathrm{ex} = - \frac{1}{2\beta} \sum_{s \in \mathcal{S}} \sum_{s' \in \mathcal{S}} b^{(2)}_{ss'} \rho_s \rho_{s'} \,,
\end{equation}
we obtain
\begin{equation}\label{eq:rho-nonideal}
    \rho_s = z_s \, e^{\sum_{s'} b^{(2)}_{ss'} \rho_{s'}} \,.
\end{equation}

The $b^{(2)}_{ss'}$ are excluded volume integrals between monomers and dimers, which we compute numerically using Monte Carlo integration.
We approximate the dimer as a rigid body consisting of two disks at a distance $(1 + \lambda)\,  a / 2$ (this can be seen as a practical implementation of the rigid structure approximation).
This results in the numerical values
\begin{align*}
    b^{(2)}_\mathrm{mm} &= -\left(\pi + \frac{\omega_{2d}^\mathrm{KF}}{2\pi}\right)  \, a^2 \,, \\
    b^{(2)}_\mathrm{md} &= -5.226(2) \, a^2 \,, \\
    b^{(2)}_\mathrm{dd} &= -8.079(3) \, a^2 \,,
\end{align*}
where the indices $\mathrm{m}$ and $\mathrm{d}$ stand for the monomer and dimer, respectively.
Note that in the positional convention for number densities, two free monomers cannot be located within each other's interaction well, as this configuration would already be counted as a dimer.
To account for this, we have added the term $-\omega_{2d}^\mathrm{KF} / 2\pi \approx -0.025\, a^2$ to $b^{(2)}_\mathrm{mm}$, although this matters little in practice since the interaction well is much smaller than  the excluded particle volume.

Self-consistently solving Eq.~\eqref{eq:rho-nonideal} together with the particle conservation law Eq.~\eqref{eq:conservation} results in the second order, non-ideal predictions shown as dashed lines in Fig.~\ref{fig:kern-frenkel}.
Errors from the non-ideal theory are significantly lower: on average, we obtain an error of $0.8\%$ at $\phi=0.01$, $0.2\%$ at $\phi=0.1$, and $3.1\%$ at $\phi=0.5$.

Figure~\ref{fig:kern-frenkel}(b) highlights the consequences of the positional definition of yield.
The simulation defines the yield via a positional and orientational measurement: every pair of particles whose interaction wells overlap is counted as a dimer.
This definition will always measure a finite ``yield'', even when the attractions between particles are turned off ($\varepsilon = 0$).
As shown in Fig.~\ref{fig:kern-frenkel}(b), we can predict this residual yield due to accidental proximity by using the positional definition of structure densities, as discussed in Sec.~\ref{sec:positional_main}.

We finally note that extracting structure yields from finite-size simulations generally requires additional care~\cite{Ouldridge.2010}.
Here, this is not necessary, since our simulations contain $N = 4000$ to $8000$ particles, which is large enough for the yields to be self-averaging.

\subsection{Rigid spring potentials}
\begin{figure}
    \centering
    \includegraphics[width=\linewidth]{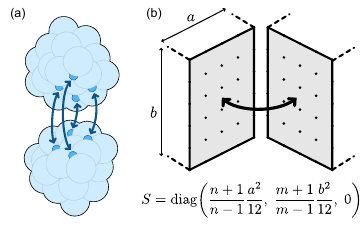}
    \caption{The rigid spring potential. (a) Sketch of two particles with their interaction patches highlighted in dark blue. The energy is minimized if all patches overlap completely. (b) Patch correlation matrix of a flat interface with side lengths $a$ and $b$, with $n, m > 1$ uniformly spaced patches along either direction.}
    \label{fig:rsp}
\end{figure}
In many systems, particles are strongly bound at ``interaction patches'' rigidly attached to the particle surfaces, so that the interactions take the approximate form
\begin{equation}
    V(\q_1, \q_2) = \sum_\eta V_\eta(\bm{p}^\eta_1(\q_1), \bm{p}^\eta_2(\q_2)) \,,
\end{equation}
where we write $\q_i = (\x_i, \rot_i)$ for the pose of particle $i$, $\eta$ indexes interacting patch-patch pairs, and $\bm{p}^\eta_i(\q_i)$ are the global frame ``patch coordinates'' of particle $i$, which are given by
\begin{equation}
    \bm{p}^\eta_i(\q_i) = \bm{x}_i + R(\rot_i) \bm{a}^\eta_i \,.
\end{equation}
The (constant) $\bm{a}^\eta_i$ are patch coordinates in the reference frame of particle $i$.
We assume that there exists a relative position and orientation of the two particles such that all pairs of interacting patches overlap completely, with all $V_\eta$ minimized.
We also assume that $ V(\q_1, \q_2)$ has no other local minima.
If the patches all remain close at the total energy minimum, we can expand the potential:
\begin{equation}\label{eq:RSPdef}
    V(\q_1, \q_2) \approx -\varepsilon_{ij} + \sum_\eta \frac{k_\eta}{2}\|\bm{p}^\eta_1(\q_1) - \bm{p}^\eta_2(\q_2)\|^2 \,,
\end{equation}
where $\varepsilon_{ij} = \sum_\eta \varepsilon_{ij}^\eta$ is the binding energy if all springs were completely relaxed and $k_\eta > 0$ are spring constants.
We call this interaction potential the \emph{rigid spring potential}.
This type of potential is often used in simulation work~\cite{curatolo.2023, wang2025, Huebl.2025}, but to our knowledge has not been investigated analytically.

Thanks to the fact that Eq.~\eqref{eq:RSPdef} is a sum over springs with zero rest length, we can compute the resulting bond volume analytically.
In the simplest cases, where all pairs of interacting springs can be relaxed at the same time and bond stiffness is high, the bond volume is given by
\begin{equation}\label{eq:omega_rsp_main}
    \omega(S, k) = \frac{\left[2\pi/\beta k\right]^{\dtot / 2}}{\prod_{\mu < \nu} \sqrt{\lambda_\mu(S) + \lambda_\nu(S)}} \,,
\end{equation}
where $\dtot = d(d+1)/2$ is the total number of degrees of freedom of a rigid body in $d$ dimensions, as before.
Here, $k = \sum_\eta k_\eta$ is the total spring constant, $S$ is the covariance matrix of the patches on either particle 1 or 2 (the choice does not matter if all springs can be relaxed simultaneously), and $\lambda_\mu(S)$ are the eigenvalues of $S$.
The covariance matrix of the patches of particle $i$ is given by
\begin{equation}
    S_i = \frac{1}{k} \sum_\eta k_\eta (\bm{a}^\eta_i - \bar{\bm{a}}_i)(\bm{a}^\eta_i - \bar{\bm{a}}_i)^{\mathsf{T}} \,,
\end{equation}
where $\bar{\bm{a}}_i = k^{-1} \sum_\eta k_\eta \bm{a}_i^\eta$ is the mean patch location on particle $i$.
Equation~\eqref{eq:omega_rsp_main} assumes the high-stiffness limit; see Appendix~\ref{app:rsp} for further details and exact expressions for the bond volume at any stiffness.

The rigid spring potential in the high-stiffness limit can be interpreted as a special case of a harmonic interaction.
The general harmonic case is governed by the $\dtot \times \dtot$ bond Hessian $H_\mathrm{b}$, leading to Eq.~\eqref{eq:omega_harm}.
Expanding Eq.~\eqref{eq:RSPdef} to second order, and assuming springs can all be relaxed simultaneously, we find that, in three dimensions,
\begin{equation}\label{eq:H_rsp}
    H^\mathrm{RSP}_\mathrm{b} = k \left[\begin{array}{cc}
    \mathbb{I} & \epsilon \bar{\bm{a}}_2 \\[0.5ex]
    (\epsilon \bar{\bm{a}}_2)^{\mathsf{T}} & \left[\operatorname{tr} S_{22} + |\bar{\bm{a}}_2|^2\right] \mathbb{I} - S_{22} - \bar{\bm{a}}_2 \bar{\bm{a}}_2^{\mathsf{T}}
\end{array}\right] \,,
\end{equation}
where we operate in the frame in which particle $1$ is held fixed, so that $H^\mathrm{RSP}_\mathrm{b}$ acts on the pose of particle $2$ alone, and $\epsilon \x = \epsilon_{\mu\nu\sigma} x_\sigma$ denotes the contraction of the epsilon symbol with vector $\x$.

A general Hessian contains 21 independent entries in three dimensions, whereas Eq.~\eqref{eq:H_rsp} contains only 10.
The difference is due to two restrictions, an isotropic translational block and coupling between the orientation-orientation and orientation-translation blocks.
The isotropic translational block can be relaxed by promoting all spring stiffnesses to matrices, $k^\eta \to k^\eta \hat{K}$, although the simple functional form of Eq.~\eqref{eq:omega_rsp_main} is only preserved if the matrix $\hat{K}$ is the same for every patch.
On the other hand, the coupling between the other blocks is a fundamental physical limitation that arises from considering interactions between rigidly fixed patches.

\subsection{Example: Modeling the bond volume of protein dimers}\label{sec:proteins}
\begin{figure*}
    \centering
    \includegraphics[width=1\linewidth]{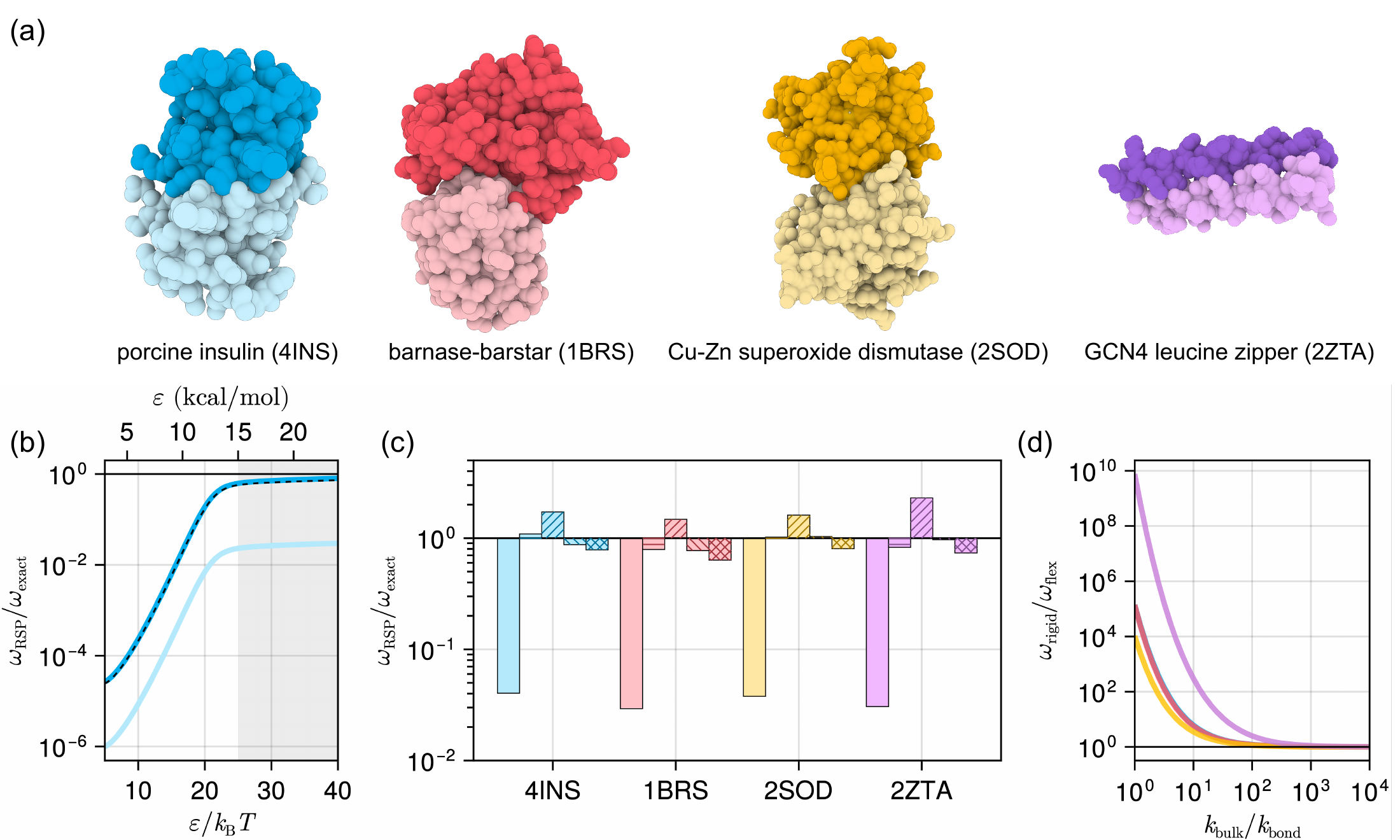}
    \caption{Bond volume of idealized protein dimers. (a) Atomistic visualization~\cite{molstar} of the protein dimers, showing porcine insulin~\cite{insulin} (PDB id 4INS, blue), a barnase-barstar dimer~\cite{barnase} (PDB id 1BRS, red), Cu-Zn superoxide dismutase~\cite{dismutase} (PDB id 2SOD, yellow), and GCN4 leucine zipper~\cite{zipper} (PDB id 2ZTA, purple). (b) Comparison of the ``exact'' bond volume, computed using Monte-Carlo integration, to the unscaled rigid spring potential (RSP) bond volume (light blue) and the scaled RSP bond volume (dark blue). A rough range of physically plausible binding energies is shaded in gray. The upper x-axis shows binding energy in units of $\mathrm{kcal} / \mathrm{mol}$ at room temperature. The dashed black curve shows the bond volume computed via Laplace approximation (see Section~\ref{sec:entropy2}) of the ``exact'' potential. (c) Comparison of the RSP bond volume and the ``exact'' bond volume (here computed using Laplace approximation) for four different protein dimers. Bars correspond to (from left to right): unscaled RSP (flat shaded), scaled RSP (horizontal hatch), scaled RSP using only bond area ($/$ hatch), scaled RSP using a rectangle bond area ($\backslash$ hatch), scaled RSP using a three-dimensional box bond area (cross hatch). (d) Comparison of the bond volume computed for fully flexible proteins (see main text) to our rigid body approximation as a function of the ratio of bulk spring stiffnesses $k_\mathrm{bulk}$ to contact spring interface stiffnesses $k_\mathrm{bond}$.}
    \label{fig:proteins}
\end{figure*}

To test the rigid spring potential on realistic contact geometries, we use the interfaces of the protein dimers shown in Fig.~\ref{fig:proteins}(a) as a testbed.
We stress that our aim is not to predict the binding affinities of these proteins: real protein association is dominated by solvation and conformational effects that our coarse-grained model deliberately omits, as discussed in the introduction.
Instead, we ask a narrower question that applies equally to colloidal building blocks with extended binding interfaces, such as DNA origami: given a rigid interface with a known contact geometry, how accurately can the rigid spring potential capture its bond volume?

We first set up a simple reference model of the bond volume to use as ground truth.
We model the protein monomers as rigid bodies, in which each amino acid is represented by a $3\,\mathrm{\mathring{A}}$ sphere interacting through a WCA potential.
From experimentally determined structures of the dimers, we extract all contacting amino acids, defined as pairs whose minimal heavy-atom distance is less than $5\,\mathrm{\mathring{A}}$.
Each contact is then represented by a Morse potential with energy $\varepsilon_0$ and stiffness parameter $\alpha$, corresponding to a spring constant $k_0 = 2\varepsilon_0\alpha^2$.
From this model, we compute the bond volume as defined in Section~\ref{sec:entropy_general}, by integrating Eq.~\eqref{eq:omega} using Monte Carlo integration for different values of $\varepsilon_0$.

We compare these baseline results to the predictions of the rigid spring potential.
We define the rigid spring potential by placing one patch at the midpoint of each contact, similar to the approach in Ref.~\cite{curatolo.2023}.
When choosing the appropriate spring constants, there is one important thing to keep in mind.
In $d$ dimensions, a spring with finite rest length (which emerges from expanding the ground-truth potential to second order) exhibits $d-1$ zero modes along the normal plane of the spring, while the zero rest length springs of the rigid spring potential do not exhibit any zero modes.
To compensate for this, we need to rescale the spring constants in the rigid spring model by a factor of $d^{-1}$.

Figure~\ref{fig:proteins}(b) shows the bond volumes for insulin as a function of the total binding energy $\varepsilon = n_\mathrm{contacts} \, \varepsilon_0$.
As expected, the unscaled rigid spring potential (light blue line) drastically underestimates the bond volume across all binding energy values.
After rescaling $k \to k/d$ (dark blue line), the rigid spring potential performs much better and comes within $20\%$ of the reference at the upper end of the physically plausible binding energies.
The figure also shows the bond volume computed from the harmonic approximation (Eq.~\eqref{eq:omega_harm}) of the potential (dashed line), which agrees very well with the rescaled rigid spring potential (it is within $10\%$).
However, note that in the low-$\varepsilon$ regime, the accuracy of both the rigid spring potential and the harmonic approximation deteriorates significantly.
In this regime, partially bound configurations, in which only a subset of the contacts is formed, contribute substantially to the bond volume, which is then no longer dominated by the harmonic region around the energy minimum.

Figure~\ref{fig:proteins}(c) compares the rigid spring bond volume of the four protein dimers shown in Fig.~\ref{fig:proteins}(a) to the exact bond volume in the high $\varepsilon$ limit, as computed via Eq.~\eqref{eq:omega_harm}.
The figure demonstrates that the bond volume obtained from the rescaled rigid spring potential is an excellent approximation to the true bond volume across different contact geometries, whereas the unscaled rigid spring potential is consistently off by about a factor of $27$.

We now go a step further and explore methods of approximating the bond volume if the placement of the contacts is not known precisely.
Figure~\ref{fig:proteins}(c) shows approximations to the bond volume that come from approximating the contact region as a square, rectangle, or rectangular box, of constant continuous ``patch density'' equal to the sum over all patch spring constants.
The bond volume resulting from these approximations can be computed from 
\begin{equation}
    \omega \approx \left[\frac{2\pi}{\beta k}\right]^3 \frac{3^3 \times 12^{3/2}}{\sqrt{(a^2+b^2)(b^2+c^2)(a^2+c^2)}} \,,
\end{equation}
where $a,b,c$ are the dimensions of the contact region, with $a=b, c=0$ for the square and $c=0$ for the rectangle fit.
In Fig.~\ref{fig:proteins}(c), the box and rectangle dimensions are those of the minimal bounding box and rectangle of the contact points, respectively (for the rectangle, the points are projected onto the plane normal to the bond axis).
The side length of the square is the square root of the area of the convex hull of the projected contact points.
The square approximation can thus also be interpreted as an approximation that only takes into account the area of the contact surface.
The factor of $3^3 = d^{\dtot/2}$ comes from the rescaling of the spring constants.
Figure~\ref{fig:proteins}(c) shows that the rectangular approximation (where $c=0$) works particularly well and reproduces the bond volumes of all four dimers investigated here to within $25\%$.

Finally, Fig.~\ref{fig:proteins}(d) tests the assumption that the monomers are rigid by comparing our rigid body calculations to a model in which the amino acids within each monomer are connected by springs of stiffness $k_\mathrm{bulk}$ and are free to vibrate.
The rigid-body result is recovered once the interior of the monomers is about 10--100 times stiffer than the interface, while the rigid approximation for softer monomers significantly overestimates the bond volume.

\section{The entropic partition function of non-treelike rigid structures}\label{sec:entropy2}
For a structure that is not treelike, the entropic partition function does not factor into contributions from individual bonds, which severely complicates its evaluation.
Here we introduce and compare multiple approaches for approximating the entropic partition function of non-treelike structures.

\subsection{Evaluation via Laplace's method}
The entropic partition function is often dominated by the region around the minimum of the bond potential.
In these cases, a popular method for evaluating the entropic partition function is via Laplace's method.
Here we treat two implementations of Laplace's method, one in center of mass coordinates and one with a tethered particle.
The two approximations differ in their ease of applicability but are numerically identical.

\subsubsection{Laplace's method in center of mass coordinates}\label{sec:LPcom}
The most common version of Laplace's method is based on a coordinate transformation to the center of mass coordinates of a structure.
This version is a popular tool for calculating entropic partition functions, and has a long history in physical chemistry~\cite{Klein.2018, curatolo.2023, Kallus.2017, Herschbach.1959, Boresch.1996, mayer.1940, hill1986}.
This method has recently been extended for structures made from rigid bodies~\cite{curatolo.2023}, where the Jacobian of the transformation to center of mass coordinates was treated numerically.
In our treatment here, we derive the analytical form of the rigid body Jacobian, which makes this method much easier to apply and significantly speeds up its numerical implementation.

We start by introducing the coordinate transform
\begin{align}
    \x_i &= \bm{X} + R(\rot) \, \bm{y}_i(\eta) \,, \nonumber \\
    \rot_i &= \rot \,\phi_i(\eta) \,, \nonumber
\end{align}
where $\bm{X}$ and $\rot$ are the center of mass coordinates, $\eta$ are $\dtot (n_s-1)$ shape coordinates, and $\bm{y}_i(\eta)$ and $\phi_i(\eta)$ are a priori unspecified functions that map the shape coordinates onto particle coordinates, obeying $\sum_{i=1}^{n_s}\bm{y}_i = 0$.
The Jacobian $J$ of this coordinate transformation can be decomposed into the center of mass part $C = \partial (\x_i, \rot_i) / \partial (\bm{X}, \rot)$ and a shape part $S = \partial (\x_i, \rot_i) / \partial \eta$, so that $J = [\,C \, | \, S\,]$.

Since positions and orientations carry different units, we make the metric of each particle's configuration space explicit, replacing the orientational volume factors $\varrho_{\sod}(\rot_i)$ with metric determinants $\sqrt{\det M_i} = a^{-d}\varrho_{\sod}(\rot_i)$, where
\begin{equation}
    M_i = \left[\begin{array}{cc}
         a^{-2}\,\mathbb{I}_d & 0 \\
         0 & W(\rot_i)^{\mathsf{T}} W(\rot_i)
    \end{array}\right] \,.
\end{equation}
Here, $W$ is given by Eq.~\eqref{eq:Wrot} and $a$ is an arbitrary reference length.
The exponent of the resulting extra factor $a^{-d n_s}$ is proportional to $n_s$ and could therefore be absorbed by redefining the arbitrary reference concentration, $\cref \to \cref a^d$, showing that the introduction of this extra factor cannot affect any physical results.
The metric of the combined configuration space is then $M = \mathrm{diag}(M_1, \ldots, M_{n_s})$.
See Appendix~\ref{app:so3} for details.

The metric factor resulting from the coordinate change to center of mass coordinates is then most conveniently expressed as $\sqrt{\det M}\,|\det J| = \sqrt{\mathrm{det} \, J^{\mathsf{T}} M J}$, with
\begin{equation}
    J^{\mathsf{T}} M J = \left[\begin{array}{cc}
         C^{\mathsf{T}} M C & C^{\mathsf{T}} M S \\
          S^{\mathsf{T}} M C & S^{\mathsf{T}} M S
     \end{array}\right] \,. \nonumber
\end{equation}
We make use of the fact that the energy of the structure is independent of the center of mass coordinates, meaning that the columns of $C$ correspond to the zero-modes of the energy function and are therefore in the kernel of the energy Hessian $H = \partial^2 V / \partial \bm{q}_i \partial \bm{q}_j$.
This leads us to parameterize the shape coordinates via the remaining (finite stiffness) normal modes $\bm{s}_k$, which form the columns of $S$ and solve the generalized eigenvalue problem $H\bm{s}_k = \lambda_k M \bm{s}_k$ with $\lambda_k > 0$, normalized such that $S^{\mathsf{T}} M S = \mathbb{I}$.
This is possible as long as the structure is rigid, meaning that it has no zero-modes besides global translation and rotation.
Since $H$ is symmetric, the normal modes are $M$-orthogonal to its kernel, $C^{\mathsf{T}} M S = 0$, meaning that this parameterization of $\eta$ reduces the metric factor to just $\sqrt{\det C^{\mathsf{T}} M C}$.

Specializing to $d=3$ for the moment and making use of the derivative identities of Appendix~\ref{app:so3}, the block of $C$ corresponding to particle $i$ is given by
\begin{equation}
    C_i = \left[\begin{array}{cc}
         \mathbb{I}_d & R(\rot)\, (\epsilon \bm{y}_i)\, W(\rot) \\
         0 & W^{-1}(\rot_i)\, R^\mathsf{T}(\bm{\phi}_i)\, W(\rot)
    \end{array}\right] \,, \nonumber
\end{equation}
where $\epsilon \bm{y}_i = \epsilon_{\mu\nu\sigma} y_i^\sigma$ is the contraction of $\bm{y}_i$ with the epsilon symbol.
Inserting this into the expression above, we find
\begin{equation}
    C^\mathsf{T} M C = \left[\begin{array}{cc}
         n_s a^{-2}\, \mathbb{I}_d & 0 \\
         0 & W^\mathsf{T}(\rot)\bigl[a^{-2}\,\mathcal{I}_s(\eta) + n_s\,\mathbb{I}\bigr]W(\rot)
    \end{array}\right] \,, \nonumber
\end{equation}
where
\begin{equation}
    \mathcal{I}_s(\eta) = \sum_{i=1}^{n_s} \left[\|\bm{y}_i\|^2 \, \mathbb{I}_d - \bm{y}_i \,\bm{y}_i^\mathsf{T}\right]
\end{equation}
is the inertia tensor of structure $s$.
With $|\det W| = \varrho_{\sod}(\rot)$, the Jacobian determinant is thus given by
\begin{equation}
    |\mathrm{det}\, J| = \frac{n_s^{d/2}}{a^{d}} \, \sqrt{\mathrm{det}\bigl(a^{-2}\,\mathcal{I}_s(\eta) + n_s\,\mathbb{I}\bigr)} \, \frac{\varrho_{\sod}(\rot)}{\sqrt{\det M}}. \nonumber
\end{equation}
This shows that only the orientational volume of the center of mass orientation survives in the final integral, since $\sqrt{\det M} = a^{-dn_s} \prod_{i=1}^{n_s} \varrho_{\sod}(\rot_i)$ cancels all other orientational volume forms.

Expanding the structure energy into the normal modes, the entropic partition function then takes the form
\begin{align}
\Omega_s^\mathrm{LP} = \frac{\cref^{n_s}}{\sigma_s}\, a^{d(n_s-1)}\, n_s^{d/2} &\int_{\sod} \int_\eta \sqrt{\mathrm{det}\bigl(a^{-2}\,\mathcal{I}_s(\eta) + n_s\,\mathbb{I}\bigr)} \nonumber \\
&\times e^{-(\beta / 2)\, \eta^{\mathsf{T}} S^\mathsf{T}HS \eta} \, d\eta^{\dtot (n_s-1)} \, \dso \,. \nonumber
\end{align}
All that is left is performing the Gaussian integral over $\eta$, which we assume is localized enough to approximate the inertia tensor by its value at the energy minimum, $\mathcal{I}_s(\eta) \approx\mathcal{I}_s(0) =: \mathcal{I}_s$.
Since the inner integral cannot depend on the overall orientation, we are free to evaluate it at $\rot = 0$.

Putting everything together, we have
\begin{widetext}
\begin{equation}\label{eq:omega_LP}
    \Omega_s^\mathrm{LP} = \frac{|\sod| \, \cref^{n_s}}{\sigma_s} \, a^{d(n_s-1)}\, n_s^{d/2} \left[\frac{2\pi}{\beta}\right]^{\frac{\dtot (n_s-1)}{2}} \sqrt{\frac{\mathrm{det}\bigl(a^{-2}\,\mathcal{I}^d_s + n_s \mathbb{I}_{d_\mathrm{r}}\bigr)}{\mathrm{pdet}_M H_s}} \,,
\end{equation}
\end{widetext}
where $\mathrm{pdet}_M H_s = \det (S^\mathsf{T} H S)$ is the product of the non-zero generalized eigenvalues of the structure Hessian $H_s$ with respect to $M$. 
Since the generalized eigenvalues cannot depend on how the particle orientations are parameterized, we can measure each particle orientation from its equilibrium orientation, where $W = \mathbb{I}$ and hence $M_i = \mathrm{diag}(a^{-2}\,\mathbb{I}_d, \mathbb{I}_{d_\mathrm{r}})$.
We have also defined
\begin{equation}
    \mathcal{I}^d_s = \begin{cases}
        \mathrm{tr}\, \mathcal{I}_s \quad &\text{if $d=2$,} \\
        \mathcal{I}_s \quad &\text{if $d=3$,} 
    \end{cases}
\end{equation}
which makes Eq.~\eqref{eq:omega_LP} valid in both two and three dimensions, as follows from the analogous computation with $W = 1$ and the cross product replaced by a 90 degree rotation.

The arbitrary length scale $a$ enters because $H_s$ does not have full rank, which means that a metric on configuration space is required to define the orthogonal complement of its null space.
Nevertheless, $\Omega_s^\mathrm{LP}$ is independent of $a$, since the explicit powers of $a$ in Eq.~\eqref{eq:omega_LP} are exactly compensated by the $a$-dependence of $\mathcal{I}^d_s/a^2$ and $\mathrm{pdet}_M H_s$, as can be verified by computing $d\Omega_s^\mathrm{LP}/da \equiv 0$ directly.
In practical calculations, it is therefore convenient to set $a=1$ and $M = \mathbb{I}$.

The same effect underlies the apparent dependence of entropic partition functions on the masses and moments of inertia of the particles~\cite{Klein.2018}, which likewise only amounts to a choice of metric.
Replacing $M_i$ with the kinetic-energy metric of the particles, $\mathrm{diag}(m_i\,\mathbb{I}_d,\, W^{\mathsf{T}}(\rot_i)\mathcal{I}_i W(\rot_i))$, reintroduces particle masses $m_i$ and moments of inertia $\mathcal{I}_i$ to the entropic partition function, resulting in an expression that apparently depends on these dynamical quantities, but they cancel by the same argument.

It is important to note that Eq.~\eqref{eq:omega_LP} is only valid for particles that are not free to rotate around their equilibrium position.
For structures made of isotropic spheres, for example, the rotation of individual particles around their centers costs no energy, and these rotational degrees of freedom must be integrated out before we can perform Laplace's approximation.
In this case, the Jacobian does not include the orientational term, and the expression for the entropic partition function reduces to the well-known expression for (non-collinear) structures of isotropic particles~\cite{Klein.2018},
\begin{equation}
    \Omega^\mathrm{LP, iso}_s = \frac{|\sod|^{n_s+1} \, \cref^{n_s}}{\sigma_s} \, n_s^{d/2} \, \,\left[\frac{2\pi}{\beta}\right]^{\frac{d n_s - \dtot}{2}} \,  \sqrt{\frac{\mathrm{det} \, \mathcal{I}^d_s}{\mathrm{pdet}\, H_s}} \,,
\end{equation}
where $\mathrm{pdet} H_s$ simply indicates the product of all positive eigenvalues.
Here we can explicitly cancel all factors of $a$, which allows us to write the equation with respect to the standard metric.

\subsubsection{Laplace's method with a tethered particle}\label{sec:tether}
The Laplace approximation described in the last section works very generally for any rigid structure with a deep and narrow energy minimum.
However, for particles with \emph{orientationally locking} interactions there is a different, but equivalent, formulation of the Laplace approximation that is sometimes easier to implement.
Orientationally locking interactions mean that if one particle is held at fixed position and orientation, any other particle bound to it feels a unique energy minimum at a specific position and orientation, i.e. particles cannot ``slide against'' each other.
The patchy interactions discussed before (with no rotational zero mode) fall into this category, but isotropic particles do not: two contacting spheres can still rotate without incurring any energy penalty.

Assuming now that all particle interactions are orientationally locking, holding one particle of the structure fixed removes all translational and rotational zero-modes of the structure.
The degrees of freedom of the remaining particles can then be treated directly via Laplace's approximation.
More specifically, label an arbitrary particle (say particle 1) as the reference particle and transform all particle coordinates into relative coordinates,
\begin{align}
    &\Delta\bm{x}_i = R(\rot_1^{-1}) \,(\x_i - \x_1) \,, \quad &&\Delta\rot_i = \rot_1^{-1} \rot_i  \,. \nonumber
\end{align}
The entropic partition function is then proportional to
\begin{equation}
    \int \,d\bm{x}_1^d\,\dso_1 \, \int e^{-\beta V(\Delta\bm{x}_i, \Delta\rot_i)} \, \,d\bm{x}_i^{d(n_s-1)}\,\dso_i^{n_s-1} \,,
\end{equation}
where the potential energy no longer depends on the coordinates of the reference particle, which is now ``tethered'' at a fixed position from the perspective of the other particles.
The integral over the reference particle can be carried out immediately, yielding $|\sod| \vol$, and the integral over the other particles can be treated directly using Laplace's approximation, removing the orientational volume factors with the same argument as before.
No Jacobian factors appear.

The end result is a different but numerically equivalent expression for the entropic partition function,
\begin{equation}\label{eq:tethered}
    \Omega_s^\mathrm{LP, T} = \frac{|\sod| \, \cref^{n_s}}{\sigma_s}  \,\left[\frac{2\pi}{\beta}\right]^{\frac{\dtot (n_s-1)}{2}} \, \frac{1}{\sqrt{\det \, \lfloor H_s \rfloor}} \,,
\end{equation}
where $\lfloor H_s \rfloor$ is the ``tethered Hessian'', corresponding to the Hessian of the energy function with the position and orientation of the reference particle fixed. Equivalently, the tethered Hessian can be obtained from the regular Hessian $H_s = \partial^2 V / \partial\bm{q}_i \partial\bm{q}_j$ by deleting the $\dtot$ rows and columns corresponding to the reference particle.
For example, if we order the coordinates such that the position and orientation of the reference particle appear first, we have
\begin{equation}
    H_s = \left(\begin{array}{c|ccc}
         \ddots &  & \cdots &  \\
         \hline & & & \\
         \vdots  & & \lfloor H_s \rfloor & \\
          & & & \\
\end{array}\right) \,.
\end{equation}
By construction, $\lfloor H_s \rfloor$ has full rank.
The choice of tethered particle is irrelevant.
The main advantage of the tethered approach is its simplicity, since it does not require the calculation of the inertia tensor, and $\det \lfloor H_s \rfloor$ can be evaluated immediately.
Both the center of mass Laplace approximation and the tethered Laplace approximation are based on a second order expansion of the interaction potential and only differ in the way the zero modes are integrated out.
The two approximations are numerically identical.

The reason this tethered approach works for orientationally locking interactions and not for isotropic particles is that isotropic particles can ``slide'' against each other, and this sliding can be indistinguishable from overall rotations of the entire structure.
For sphere clusters, holding the orientation of one sphere fixed still allows the rest of the cluster to perform a rigid rotation.
In the orientationally locking case, the coupling of particle orientation to structure orientation makes this impossible.

Eq.~\eqref{eq:tethered} also highlights that the dependence on the number of particles or the moment of inertia of a structure is an artifact of the transformation to center of mass coordinates, as has been discussed previously~\cite{Klein.2018, Cates.2015}.

\subsection{Example: Entropic cost of ring closure}\label{sec:ring}
To illustrate the general approach for computing the entropic partition function, we now apply this machinery to the simplest type of non-tree structure: a ring.
We are interested in the entropic cost of closing the ring compared to a linear aggregate with two open ends -- this cost must be overcome by the binding energy of the additional bond if assembling the ring is to be thermodynamically favorable.
Since an open chain is a treelike structure, its entropy is proportional to $\Omega_T \propto \omega^{n-1}$.
We define the entropic cost of ring closure as $\Omega_R/ \Omega_T$.

\begin{figure}
    \centering
    \includegraphics[width=\linewidth]{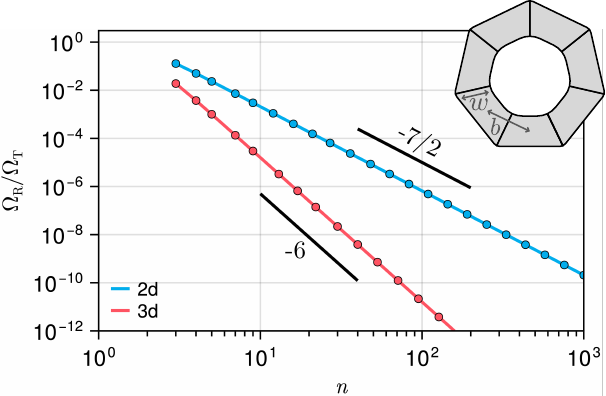}
    \caption{Entropic cost of ring closure $\Omega_\mathrm{R} / \Omega_\mathrm{T}$ as a function of the number of ring segments $n$. Circles correspond to numerical calculations using the tethered Laplace's method, lines correspond to the analytical expressions in Eq.~\eqref{eq:ring2d} and Eq.~\eqref{eq:ring3d}, all with $b=w=h$. Black lines indicate the scaling behavior in the large-$n$ limit. A sketch of an $n=7$ segment ring, with segment length $b$ and width $w$ is shown in the top-right.}
    \label{fig:ringclosure}
\end{figure}

The details are shown in Fig.~\ref{fig:ringclosure}. 
We consider a ring of $n$ particles that bind along their faces (width $w$), whereas the overall scale of the ring is determined by the radial side lengths of the particles, $b$.
We assume that the particle faces interact with the rigid spring potential defined in the previous section, and that each face has a uniform ``spring density,'' with a total spring constant $k$.
Using this model, we compute the entropy of the $n$-particle ring by applying the tethered Laplace's method from before: we expand the patch potential around the equilibrium state and compute the determinant of the tethered structure Hessian.

This results in the data points shown in Fig.~\ref{fig:ringclosure}, showing that the ring closure penalty scales as a power law in $n$.
The entropic cost of ring closure is independent of the spring constant $k$, but only depends on the aspect ratio $w / b$ of the particles (which controls the orientational stiffness of the binding potential).

Thanks to the cyclic symmetry of this example, it is also possible to compute the closure cost analytically using the center-of-mass Laplace's method and a Fourier transformation.
See Appendix~\ref{app:ring} for details and more general results.
In two dimensions, we find
\begin{align}\label{eq:ring2d}
     \frac{\Omega_\mathrm{R}}{\Omega_\mathrm{T}}\bigg\rvert_{2d} &= \frac{2 \frac{w^2}{b^2} \sin^2 \frac{\pi}{n}}{n^{3/2} \left[3 \cos^2 \frac{\pi}{n} + 2 \frac{w^2}{b^2} \sin^2 \frac{\pi}{n}\right]} \nonumber \\
     &\approx \frac{2 \pi^2 w^2}{3b^2} \, n^{-7/2} \,,
 \end{align}
 and in three-dimensions (where sites also have a height $h$),
 \begin{align}\label{eq:ring3d}
     \frac{\Omega_\mathrm{R}}{\Omega_\mathrm{T}}\bigg\rvert_{3d} &= \frac{4 \frac{hw^2}{b^3} \left(\frac{h^2}{b^2} + \frac{w^2}{b^2}\right) \, \sin^3 \frac{\pi}{n}}{n^3 \left(2\frac{h^2}{b^2} + \frac{w^2}{b^2}\right) \left(3\cos^2\frac{\pi}{n} + 2\frac{w^2}{b^2}\sin^2\frac{\pi}{n}\right)} \nonumber \\
     &\quad\quad\times \frac{1}{\left[3\cos^2\frac{\pi}{n} + \left(\frac{h^2}{b^2} + \frac{w^2}{b^2}\right) \, \sin^2\frac{\pi}{n}\right]^{1/2}}  \nonumber \\
     &\approx \frac{4\pi^3 hw^2 (h^2 + w^2)}{\sqrt{27} \, b^3 (2 h^2 + w^2)} \, n^{-6} \,.
\end{align}
Both of these expressions are obtained without further approximations and are thus numerically identical to the result of the tethered Laplace calculation, as shown in Fig.~\ref{fig:ringclosure}.

In the large-$n$ limit, the closure costs scale as power laws in $n$, with exponents $-7/2$ in two dimensions and $-6$ in three dimensions.
Note that this derivation assumes that the particles making up the ring are distinguishable, so the symmetry number of the ring is $\sigma_\mathrm{R} = 1$.
If some or all particles were indistinguishable, a symmetry factor proportional to $n^{-1}$ could enter the closure cost, depending on the exact arrangement and ``coloring'' of particles.

\subsection{Evaluation via mean field theory}
The general method discussed above works well for stiff interactions, and should be the preferred method when the microscopic interactions between the particles are known or assumed in explicit form.
However, one often finds oneself in a situation where one is trying to establish general principles that do not depend on the precise form of the underlying microscopic interactions.
Moreover, while numerically easy and accurate, the expression Eq.~\eqref{eq:omega_LP} is not very interpretable, since the determinant of the structure Hessian mixes contributions from structure topology and interaction details.
In this section, we construct an expression for the structure entropy that is exact at the mean field level and makes this separation explicit.

\subsubsection{Variational mean field theory}
We consider structures held together by rigid Gaussian bonds, meaning that each bond contributes a quadratic form in the poses $\q_i = (\bm{x}_i, \rot_i)$ of the two bonded particles, with a Hessian that is fixed in their body frames.
In Appendix~\ref{app:MF}, we show that a variational mean field theory approach~\cite{Chaikin.1995} results in the mean field entropic partition function
\begin{equation}\label{eq:MF}
    \Omega_s^\mathrm{MF} = \frac{|\sod| \, \cref^{n_s}}{\sigma_s} \prod_{i=1}^{n_s} \omega_i^{1 - \frac{1}{n_s}} \,.
\end{equation}
$\omega_i$ is the bond volume of particle $i$ with its neighbors held fixed at their equilibrium positions.
In harmonic approximation, we have
\begin{equation}
    \omega_i = \left[\frac{2\pi}{\beta}\right]^{\dtot/2} \, \frac{1}{\sqrt{\det H_i}} \,,
\end{equation}
where $H_i = \partial^2 V / \partial \q_i \partial \q_i$ is the diagonal block of the structure Hessian belonging to particle $i$.
For structures made from identical bonds, $H_i$ is a sum of copies of a single bond Hessian, one for each bond incident on particle $i$, transformed into the frame of the corresponding binding site.
The structure geometry therefore enters $\omega_i$ only through the number and arrangement of bonds at each particle.
At the mean field level, each particle then sees an effective potential given by the interactions with its neighbors frozen at their equilibrium positions.

\subsubsection{Topological and compositional mean field approximations}
The main advantage of the mean field expression is that it can serve as a starting point for further simplifications.
Evaluating $\omega_i$ still requires the full bond geometry of every particle, which, in harmonic approximation, enters through $\det H_i$, as shown above.
We now make an additional approximation that allows us to separate the topology of the structure from the microscopic details of the interactions.

For structures made from identical bonds, the particle Hessian $H_i$ is a sum of transformed copies of the single-bond Hessian $H$,
\begin{equation*}\label{eq:Hi_sum}
    H_i = \sum_{\langle ij \rangle} \mathcal{R}_{ij} H \mathcal{R}_{ij}^{\mathsf{T}} \,,
\end{equation*}
where $\mathcal{R}_{ij}$ maps the frame of the contact $i \leftrightarrow j$ into the body frame of particle $i$.

We now perform an isotropic approximation, where we assume that $H_i \approx z_i H$ for all particles, where $z_i$ is the coordination number of particle $i$.
This approximation is exact if $H$ itself is isotropic.
Because $\log \det$ is concave and $\det \mathcal{R}_{ij} = 1$, we always have $\det H_i \geq z_i^{\dtot} \, \det H$, so replacing all $H_i$ with $z_i H$ overestimates all $\omega_i$ by an amount that grows with the anisotropy of the binding interactions.
Physically, we are neglecting the fact that a particle whose bonds point in different directions is more strongly constrained than one whose bonds are aligned.

Through this approximation, the dependence of the entropic partition function on the specific structure has now been reduced to only its degree sequence $\{z_{s, i}\}$, resulting in 
\begin{equation}\label{eq:TMF}
    \Omega_s^\mathrm{TMF} = \frac{|\sod| \, \cref^{n_s}}{\sigma_s} \, \omega^{\,n_s-1} \left[\prod_{i=1}^{n_s} z_{s, i}^{-\frac{1}{n_s}}\right]^{\frac{\dtot (n_s-1)}{2}} \,,
\end{equation}
where $\omega$ is the bond volume of a particle with bond Hessian $H$.
We refer to this as the \emph{topological mean field approximation}, since the structure enters only through its size $n_s$, the geometrical mean of its degree sequence $\{z_{s, i}\}$, and its symmetry number $\sigma_s$.
The first two factors of Eq.~\eqref{eq:TMF} are the entropic partition function of a treelike structure, Eq.~\eqref{eq:tree}.
The topological approximation is therefore the treelike result reduced by a penalty that depends on the degree sequence of the structure.
Since this penalty never exceeds $1$, the topological mean field result is bounded above by the entropy of a tree, while it is bounded below by the exact mean field result, Eq.~\eqref{eq:MF}.
We find empirically that the errors that go into the topological mean field approximation cancel to a significant degree, as shown in Sec.~\ref{sec:entropy_compare}.

We can further simplify the topological mean field theory result by replacing all $z_{s, i}$ with the mean coordination of the structure, $\bar{z}_s = \sum_i z_{s, i} / n_s = 2b_s / n_s$, where $b_s$ is the number of bonds in $s$.
This underestimates $\Omega_s^\mathrm{TMF}$, where the error grows with the variance of the $z_{s, i}$.
We call the result
\begin{equation}\label{eq:CMF}
    \Omega_s^\mathrm{CMF} = \frac{|\sod| \, \cref^{n_s}}{\sigma_s} \, \omega^{\,n_s-1} \left[\frac{n_s}{2 b_s}\right]^{\frac{\dtot (n_s-1)}{2}} \,,
\end{equation}
the \emph{compositional} mean field approximation, since the final expression depends only on the structure size $n_s$, its number of bonds $b_s$, and symmetry number $\sigma_s$.

\subsection{Example: Comparison of approximation methods}\label{sec:entropy_compare}
\begin{figure*}
    \centering
    \includegraphics[width=\linewidth]{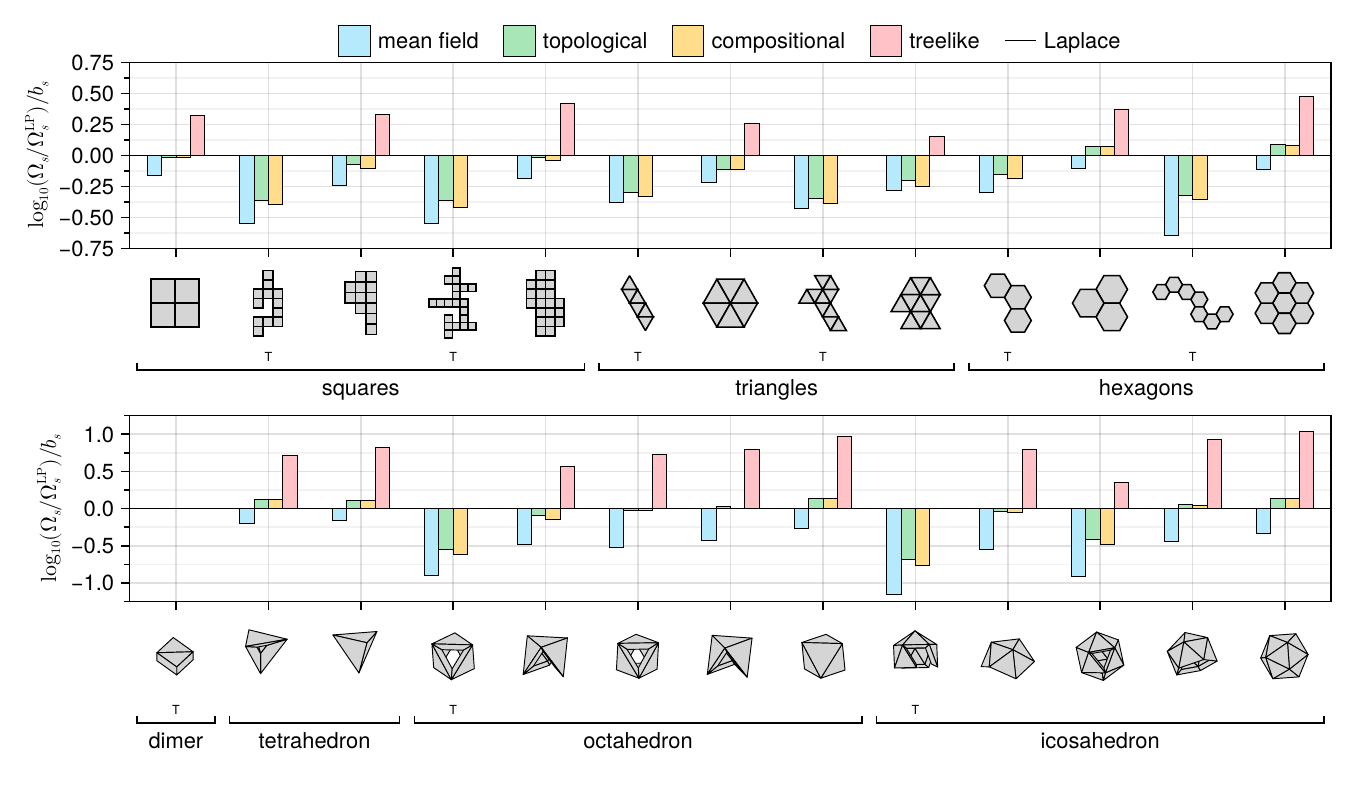}
    \caption{Entropic partition functions from different approximation methods. Shown is the log ratio of the entropic partition functions from mean field (Eq.~\eqref{eq:MF}, blue), topological mean field (Eq.~\eqref{eq:TMF}, green), compositional mean field (Eq.~\eqref{eq:CMF}, yellow), and treelike (Eq.~\eqref{eq:tree}, red) approximations to the ``exact'' entropic partition function computed via Laplace approximation (Eq.~\eqref{eq:omega_LP}, black line), divided by the number of bonds in the structure. Top panel shows two-dimensional structures, bottom panel shows three-dimensional structures. Two-dimensional structures are sampled randomly and grouped by particle type.
    Three-dimensional structures are selected from substructures of the indicated self-assembled polyhedra, which are the right-most structures in each group. Structures marked with a ``T'' are trees, for which the treelike form is exact.}
    \label{fig:entropy-compare}
\end{figure*}
\begin{figure*}
    \centering
    \includegraphics[width=\linewidth]{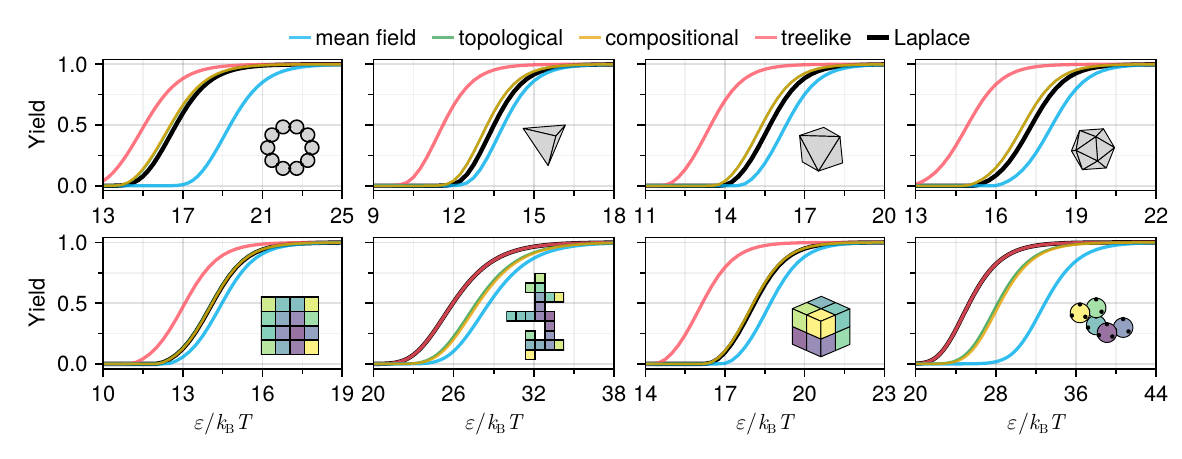}
    \caption{Yield curves from different entropy approximation methods. All subplots show the yield of the target structures as a function of the particle binding energy $\varepsilon$. The entropic partition functions of the target structure and all sub- and competing structures (not shown) are computed via mean field (Eq.~\eqref{eq:MF}, blue), topological mean field (Eq.~\eqref{eq:TMF}, green), compositional mean field (Eq.~\eqref{eq:CMF}, yellow), and treelike (Eq.~\eqref{eq:tree}, red). Laplace's approximation (Eq.~\eqref{eq:omega_LP}, black) serves as the exact baseline in the high $k$ limit. All subplots use a bond stiffness of $k=1000 \, k_\mathrm{B}T / a^2$ and total particle density $\phi = 10^{-3} / a^d$, where $a$ is the particle size. 
    }
    \label{fig:yield-compare}
\end{figure*}

We now numerically compare the different approximations for the entropic partition function.
As a testbed, we employ randomly generated structures made from particles in the shape of polygons, polyhedra, and patchy spheres.
The interactions between these particles are rigid spring potentials where springs are distributed evenly across the contacting side or face, with total spring constant $k$, which we take to be large.
In this stiff limit, Laplace approximation of the potential becomes exact (compare to Sec~\ref{sec:proteins}), and we take the entropies computed through Laplace approximation as the exact baseline to compare to.

We compare this baseline to the different versions of mean field theory, and the even simpler ``treelike'' approximation, where we assume the entropies of all structures follow the expression for trees, Eq.~\eqref{eq:tree}.
This treelike approximation is often made implicitly (especially when dealing with reaction network formulations of self-assembly~\cite{Huebl.2026kin, Jhaveri.2024, McAsey.2026}), and is equivalent to the assumption that all $\Omega_s$ are equal up to symmetry numbers $\sigma_s$ (see also Sec.~\ref{sec:cref}).

Figure~\ref{fig:entropy-compare} shows the error in $\Omega_s$ per bond in the structure, for the different methods.
The data confirm that the treelike expression (Eq.~\eqref{eq:tree}) is exact on trees but strongly overestimates the entropic partition functions on non-treelike structures.
This is expected, since higher coordination restricts vibrations and thus lowers $\Omega_s$.
Mean field theory (Eq.~\eqref{eq:MF}), in turn, underestimates $\Omega_s$, consistent with the fact that it is a variational approximation.

Topological mean field theory (Eq.~\eqref{eq:TMF}) lies between the treelike and the exact mean field approximations, and Fig.~\ref{fig:entropy-compare} shows that it is much closer to the exact result than the other approximations across the board.
For the structures we investigate here, which tend to have somewhat regular degree sequences, we also find that compositional mean field theory is very close to the topological result.
Compositional mean field theory is thus an effective and convenient alternative to treelike approximation, which captures loop penalties for non-tree structures reasonably well using only the number of particles and bonds.

Note that in absolute terms, $\Omega_s$ as approximated here can deviate from the exact result by many orders of magnitude.
However, the relevant measure is the per-bond deviation (as shown in Fig.~\ref{fig:entropy-compare}), since this can be interpreted as a shift in binding energy induced by the vibrational and rotational entropy.
This can be seen most clearly in Fig.~\ref{fig:yield-compare}, which compares yield curves computed under different approximations for $\Omega_s$ and demonstrates the practical differences of the approximations.
The figure shows that yield curves remain qualitatively similar, but that different entropic approximations shift the energy scale at which assembly takes place by multiple units of $k_\mathrm{B}T$.
The treelike approximation consistently underestimates the ``assembly energy'', whereas mean field theory overestimates it.
Strikingly, due to a fortuitous cancellation of errors, we find that both topological and compositional mean field theory often come quite close to the Laplace result.

\subsection{Summary of approximation methods and natural concentration units}\label{sec:cref}
\begin{table*}
    \centering
    \setlength{\tabcolsep}{0.6em}
    \small
    \begin{tabular}{|Sl|Sl|Sc|Sc|}
        \hline
        \multicolumn{1}{|Sc|}{Approximation} & \multicolumn{1}{Sc|}{Comments} & \multicolumn{1}{Sc|}{$G_s$} & \multicolumn{1}{Sc|}{$\Omega_s$} \\
        \Xhline{2\arrayrulewidth}
        Treelike & \makecell[l]{Exact for treelike structures.\\Upper bound for non-trees.} & $1$ & Eq.~\eqref{eq:tree}\\
        \hline
        \makecell[l]{Laplace,\\ center of mass} & \makecell[l]{Exact for unique ground states in the\\high-stiffness limit.} & $n_s^{d/2} \left[\dfrac{(2\pi/\beta)^{\dtot(n_s-1)}\,\mathrm{det}(\hat{\mathcal{I}}^d_s + n_s \mathbb{I})}{\mathrm{pdet}\,\hat{H}_s}\right]^{1/2}$ & Eq.~\eqref{eq:omega_LP} \\
        \hline
        \makecell[l]{Laplace,\\ tethered} & \makecell[l]{Exact for unique ground states in the\\high-stiffness limit. Requires orientationally\\locking interactions.} & $\left[\dfrac{(2\pi/\beta)^{\dtot(n_s-1)}}{\mathrm{det}\, \lfloor \hat{H}_s \rfloor}\right]^{1/2}$ & Eq.~\eqref{eq:tethered}\\
        \hline
        \makecell[l]{Mean field} & Lower bound. & $\displaystyle\prod_{i=1}^{n_s} \hat{\omega}_i^{\,1 - \frac{1}{n_s}}$ & Eq.~\eqref{eq:MF}\\
        \hline
        \makecell[l]{Mean field,\\ topological} & \makecell[l]{Only requires neighbor counts of the structure's\\ particles.} & $\displaystyle\prod_{i=1}^{n_s} z_{s, i}^{-\frac{\dtot}{2}\left(1 - \frac{1}{n_s}\right)}$ & Eq.~\eqref{eq:TMF} \\
        \hline
        \makecell[l]{Mean field,\\ compositional} & Only requires bond count of the structure. & $\left[\dfrac{n_s}{2 b_s}\right]^{\frac{\dtot (n_s-1)}{2}}$ & Eq.~\eqref{eq:CMF} \\
        \hline
    \end{tabular}
    \caption{Geometry factors $G_s$ from different approximations. Hats denote quantities with lengths measured in units of $\rho_\mathrm{b}^{-1/d} = \omega^{1/d}$, where $\omega$ is the bond volume of Eq.~\eqref{eq:omega}. $\hat{\omega}_i$ is the bond volume of particle $i$ bound to its frozen environment, $\hat{H}_s$ the structure Hessian with respect to positions and rotation angles about the equilibrium orientation of each particle, $\lfloor \hat{H}_s \rfloor$ its tethered form, and $\hat{\mathcal{I}}^d_s$ the rotational inertia of the structure. $n_s$ and $b_s$ denote the number of particles and bonds, respectively, in the structure, and $z_{s, i}$ is the number of bonds of particle $i$.}
    \label{tab:Gs}
\end{table*}

For structures made of identical harmonic bonds, all expressions derived above share the same dependence on temperature and bond stiffness, which enters only through the bond volume $\omega$ of Eq.~\eqref{eq:omega}.
This defines a natural concentration scale $\rho_\mathrm{b} = \omega^{-1}$, so that
\begin{equation}
    \frac{\Omega_s}{\cref} = \frac{|\sod|}{\sigma_s} \left[\frac{\cref}{\rho_\mathrm{b}}\right]^{n_s-1} G_s \,,
\end{equation}
where the dimensionless geometry factor $G_s$ measures the entropic partition function relative to that of a treelike structure of the same size.
It depends only on the connectivity of the structure and on the shape of the bond Hessian, but not on its overall scale, i.e.\ not on temperature or bond stiffness.
For non-uniform bonds, $G_s$ additionally depends on the ratios of the individual bond Hessians.
The approximations derived in this section differ only in their expression for $G_s$, collected in Table~\ref{tab:Gs}.

The calculation of structure yields requires the evaluation of $\Omega_s$ not only for the target structure but all competing structures.
In principle, it would be possible to use different approximations depending on the topologies of the structures, for example using the exact treelike expression for all treelike competing structures.
However, we find that matching approximation to structure types generally leads to worse predictions of the final yield curve, even if some individual $\Omega_s$ are more accurate.

Since $\cref$ is an arbitrary unit of concentration, it is natural to measure concentrations in units of $\rho_\mathrm{b}$ itself, in which the entropic partition function takes the form
\begin{equation}
    \frac{\Omega_s}{\rho_\mathrm{b}} = \frac{|\sod|}{\sigma_s} \, G_s \,.
\end{equation}
Bond stiffness therefore cannot qualitatively affect the assembly outcome, but only set an overall concentration scale.
Alternatively, we could measure number densities in units of the particle volume $a^d$ or of the standard state $\rho_\mathrm{std} = 1\,\mathrm{M} \approx 0.602\,\mathrm{nm}^{-3}$ conventionally used in chemistry.

As an example, measured in the natural units, the entropic partition function in compositional mean field approximation is
\begin{equation}
    \frac{\Omega_s^\mathrm{CMF}}{\rho_\mathrm{b}} = \frac{|\sod|}{\sigma_s} \left[\frac{n_s}{2 b_s}\right]^\frac{\dtot (n_s - 1)}{2} \,.
\end{equation}
This expression has a useful property.
Even without knowing the microscopic details of the particle interactions (i.e. the bond Hessian $H_\mathrm{b}$), we can still make qualitative statements about the assembly outcome, since the details are absorbed into $\rho_\mathrm{b}$ and only set the overall density scale.
The same holds for trees and the topological mean field approximation.
However, the Laplace and full mean field expressions require the shape of the bond Hessian, but not its overall scale (rescaling $H_\mathrm{b} \to cH_\mathrm{b}$ only affects $\rho_\mathrm{b}$ and leaves $G_s$ unchanged).
Many general questions about the assembly outcome can therefore be answered without -- or with only partial -- knowledge of the underlying interactions between the particles.

\section{Conclusion}
We have discussed the origin and properties of the entropic partition function $\Omega_s$ in the self-assembly of anisotropic building blocks.
Starting from first principles, we derived the number densities of structures and showed how equilibrium constants (binding free energies) can be decomposed into an entropic and energetic contribution (Sec.~\ref{sec:bottomline}).
Focusing on the entropic contribution $\Omega_s$, we discussed subtleties related to the definition of a structure and introduced a variety of approximation methods to compute $\Omega_s$ in practice.
These approximation methods are summarized in Sec.~\ref{sec:cref}.

We have focused here on methods for computing $\Omega_s$ that work well for rigid structures dominated by a single energy minimum.
More accurate results could be obtained by retaining higher-order terms in Laplace's approximation or by applying iterative methods, such as message passing~\cite{Yedidia}, which generalize the mean field results.
For structures with internal floppy modes, other approaches are required.
Recent work by Holmes-Cerfon and coworkers~\cite{Holmes-Cerfon.2013, Kallus.2017} addressed this problem for isotropic particles in the sticky limit, where the free energy of singular and floppy clusters is obtained by integrating over the manifold of zero-energy configurations.

The approximations devised in this paper turn the computation of $\Omega_s$ from a costly numerical integration into the evaluation of closed-form expressions.
The level of approximation can be matched to the knowledge about the interactions in any particular system.
When the interaction potential is known or assumed, Laplace's approximation yields accurate entropic partition functions at the cost of a single eigenvalue problem per structure.
When the interactions are only partially known, as is typical in experiments, the mean field results still provide controlled estimates, bounded by the treelike result, that depend only on the topology or composition of a structure and a single concentration scale $\rho_b$, which can be fit from a small number of measured yields.
Using these approximations, the bottleneck for predicting yields thus shifts from computing $\Omega_s$ to enumerating all possible structures~\cite{arkus.2009, Arkus.2011, Murugan.2015, Huebl.2025}, bringing prediction and optimization of large self-assembling systems, with many particle species and combinatorially many structures, within reach.

\begin{acknowledgements}
We thank Tomas Cerda for supporting work on the simulations in Fig.~\ref{fig:kern-frenkel}. The research was supported by the Gesellschaft f\"ur Forschungsf\"orderung Nieder\"osterreich under project FTI23-G-011. 
\end{acknowledgements}

\begin{appendix}
\section{Integration over SO(3)}\label{app:so3}
Here we provide a quick, self-contained derivation of the volume form on the Lie group SO(3), together with a summary of its relevant properties. 
All of the results here are well known in the literature and are provided here only for convenience.

\subsection{The volume form on SO(3)}
On any Lie group $G$, we can define a unique (up to scaling) volume form that is compatible with the action of the Lie group on itself, called the \emph{Haar measure}~\cite{Bump.2013}.
This volume form can be obtained from the left-invariant one-forms on $G$.
In our case, we can obtain the global volume form directly by left-translating the kinetic energy metric across the entire group. 
Denoting the metric at the identity as $\langle v, u \rangle$, we thus define the metric at a group element $R$ as
\begin{equation}
    \langle v, u \rangle_R = \langle w(v), w(u) \rangle \,,
\end{equation}
where $w$ is the so-called \emph{Maurer-Cartan form}, which is the differential of the left-action of $R^{-1}$:
\begin{equation}\label{eq:maurercartan}
    w(v) = dL_{R^{-1}}(v) = R^{-1}\,dR(v) \,.
\end{equation}

Throughout this paper, we parameterize SO(3) with improper Euler/Tait–Bryan angles in XYZ convention, $\bm{\psi} = (\phi, \theta, \chi)$, in which an arbitrary rotation takes the form
\begin{widetext}
\begin{equation}\label{eq:XYZ}
    R(\phi, \theta, \chi) = \left[\begin{array}{ccc}
        1 & 0 & 0 \\
        0 & \cos(\phi) & -\sin(\phi) \\
        0 & \sin(\phi) & \cos(\phi)
        \end{array}\right]
        \left[\begin{array}{ccc}
        \cos(\theta) & 0 & \sin(\theta)\\
        0 & 1 & 0 \\
        -\sin(\theta) & 0 & \cos(\theta)
        \end{array}\right]
        \left[\begin{array}{ccc}
        \cos(\chi) & -\sin(\chi) & 0 \\
        \sin(\chi) & \cos(\chi) & 0 \\
        0 & 0 & 1
        \end{array}\right] \,,
\end{equation}
and the Lie algebra is spanned by three linearly independent matrices $X_i = (X, Y, Z)$:
\begin{equation}\label{eq:XYZalgebra}
    X = \left[\begin{array}{ccc}
        0 & 0 & 0 \\
        0 & 0 & -1 \\
        0 & 1 & 0
        \end{array}\right] \,, \quad 
    Y = \left[\begin{array}{ccc}
        0 & 0 & 1 \\
        0 & 0 & 0 \\
        -1 & 0 & 0
        \end{array}\right] \,, \quad 
    Z = \left[\begin{array}{ccc}
        0 & -1 & 0 \\
        1 & 0 & 0 \\
        0 & 0 & 0
        \end{array}\right] \,.
\end{equation}
\end{widetext}
The Maurer-Cartan form can be thought of as a collection of three one-forms $w_1, w_2, w_3$, which can be obtained by projecting $w$ onto the Lie algebra basis.
Using Eq.~\eqref{eq:maurercartan} and the dual basis corresponding to the $X_i$, these one-forms can be computed via (summation convention implied)
\begin{equation}
    w_i = \frac{1}{2} X_i^{lm} R_{kl} \frac{\partial R_{km}}{\partial \psi^n} d\psi^n \,.
\end{equation}
Plugging the XYZ Euler angle parametrization (Eq.~\eqref{eq:XYZ}) into this, we find
\begin{align}
    w_1 &= \cos(\theta)\cos(\chi) \, d\phi + \sin(\chi) \, d\theta  \,, \nonumber\\
    w_2 &= -\cos(\theta)\sin(\chi) \, d\phi + \cos(\chi) \, d\theta \,, \nonumber \\
    w_3 &= \sin(\theta) \, d\phi + d\chi \,.
\end{align}
In other words, given a tangent vector $\dot{\psi}$ at orientation $R$, the Maurer-Cartan form maps $\dot{\psi}$ onto a Lie algebra element $w(\dot{\psi}) = W(\phi, \theta, \chi) \, \dot{\psi}$, and their coordinates transform via the kinematic matrix
\begin{equation}
    W(\phi, \theta, \chi) = \left[\begin{array}{ccc}
        \cos(\theta)\cos(\chi) & \sin(\chi) & 0 \\
        -\cos(\theta)\sin(\chi) & \cos(\chi) & 0 \\
        \sin(\theta) & 0 & 1
        \end{array}\right]\,.
\end{equation}

Left-translating the kinetic energy metric $\langle v, w \rangle = w^{\mathsf{T}} \mathcal{I} v$, with $\mathcal{I}$ being the inertia tensor of the rigid body, then yields the  metric tensor at $R$:
\begin{equation}
    M(\phi, \theta, \chi) = W^{\mathsf{T}}(\phi, \theta, \chi) \, \mathcal{I} \, W(\phi, \theta, \chi) \,.
\end{equation}
From this, we can build the required volume form 
\begin{align}
   \sqrt{\det{M(\phi, \theta, \chi)}}  \, d\phi \, d\theta \, d\chi = \sqrt{\det \mathcal{I}} \, \cos(\theta)  \, d\phi \, d\theta \, d\chi \,.
\end{align}
Note that in the main text, we absorb the $\sqrt{\det \mathcal{I}}$ factor into other quantities, and we thus consider
\begin{equation}
     d\bm{\Psi} = \cos(\theta)  \, d\phi \, d\theta \, d\chi \,,
\end{equation}
to be the natural volume form on $\mathrm{SO}(3)$.

Because this volume form is inherently left-invariant, it takes the same functional form no matter what reference orientation was chosen in the definition of the coordinate chart.
In other words, if we choose different coordinates $\bm{\psi}' = (\phi', \theta', \chi')$ that are related to the old coordinates by a fixed rotation, we have
\begin{equation}
    \cos(\theta) \, d\phi \, d\theta \, d\chi = \cos(\theta') \, d\phi' \, d\theta' \, d\chi' \,.
\end{equation}

\subsection{Canonical momenta on SO(3)}
The grand canonical partition function, Eq.~\eqref{eq:start}, is formulated as a phase-space integral.
To formulate this integral over the orientational degrees of freedom, we need to identify the canonical momentum conjugate to the Euler XYZ parameterization of SO(3).
This is easily accomplished by the Legendre transform of the Lagrangian,
\begin{equation}
    \mathcal{L}(\bm{\psi}, \dot{\bm{\psi}}) =  \frac{1}{2}\langle w(\dot{\bm{\psi}}), w(\dot{\bm{\psi}}) \rangle = \frac{1}{2} \dot{\bm{\psi}}^{\mathsf{T}} W^{\mathsf{T}}(\bm{\psi}) \, \mathcal{I} \,  W(\bm{\psi}) \dot{\bm{\psi}} \,,
\end{equation}
where $\mathcal{I}$ is the inertia tensor, as before.
Therefore, the momentum conjugate to $\bm{\psi}$ is
\begin{equation}
    \prot = \frac{\partial \mathcal{L}}{\partial \dot{\rot}} = W^{\mathsf{T}}(\rot) \, \mathcal{I} \, W(\rot) \, \dot{\rot} \,,
\end{equation}
and the kinetic term in the Hamiltonian is thus given by
\begin{equation}
    H(\rot, \prot) = \frac{1}{2} \prot^{\mathsf{T}} (W^{\mathsf{T}}(\rot) \, \mathcal{I} \, W(\rot))^{-1} \prot \,.
\end{equation}
Integration over $\prot$ then leads to the emergence of the $\det W(\rot) =  \cos(\theta)$ factor of the volume form, as shown in the main text.

\subsection{Derivatives of rotations}
We can use the kinematic matrix $W$ to simplify a number of derivative identities involving rotations.
Representing the rotation generators using the epsilon symbol, $X^{jk}_i = - \epsilon_{ijk}$, we have for the derivative of a rotation matrix
\begin{equation}\label{eq:dr}
    \frac{\partial R_{ij}(\rot)}{\partial \psi_n} = \begin{cases}
        \epsilon_{jk} R_{ik}(\rot) \quad &\text{if $d=2$, }\\
        \epsilon_{jkl} R_{ik}(\rot) \, W_n^l(\rot)\quad &\text{if $d=3$}\,.
    \end{cases}
\end{equation}

Similarly, we can use $W$ to write the derivative of a composition of rotations.
Specializing to $d=3$, we consider the composite rotation
\begin{equation}
    \rot = \rot_1 \circ \rot_0 \,.
\end{equation}
We want to compute $\partial \rot / \partial \rot_1$.
In two dimensions, $\psi = \psi_1 + \psi_0$, so the derivative is trivially equal to one.
In three dimensions, we can evaluate the derivative via Eq.~\eqref{eq:dr}.
We first consider the expression
\begin{equation}
    R_{ki}(\rot) \frac{\partial R_{kj}(\rot)}{\partial [\psi_1]_n} \,. \nonumber
\end{equation}
By the chain rule, this is equal to
\begin{equation}
    -\epsilon_{ijk} W_m^k(\rot) \frac{\partial \rot_m}{\partial[\psi_1]_n} \,. \nonumber
\end{equation}
On the other hand, differentiating $R(\rot) = R(\rot_1) R(\rot_0)$, we see that the same expression is also equal to
\begin{equation}
    -\epsilon_{klh} R_{ki}(\psi_0) W_n^h(\psi_1) R_{lj}(\psi_0) \,. \nonumber
\end{equation}
Equating the last two expressions and using the identity $\epsilon_{ijk} R_{ai} R_{bj} R_{ck} = \epsilon_{abc}$, we can finally infer that
\begin{equation}
    \frac{\partial \rot}{\partial \rot_1} = \begin{cases}
    1 \quad &\text{if $d=2$, }\\
    W^{-1}(\rot)R^\mathsf{T}(\rot_0)W(\rot_1) \quad &\text{if $d=3$} \,.
    \end{cases}
\end{equation}

\section{Derivation of positional structure densities}\label{app:positional}
Here we derive the relationship between the Mayer definition of structure densities and the positional definition.
We define the positional definition in terms of two functions, $\chi_s(\{\q_i\})$ and $\theta(\{\q_i\};\{\q_j\})$.
The indicator function $\chi_s$ defines structure $s$ via a positional and orientational measurement of the particle poses $\{\q_i\}$ and returns 1 if the particles are arranged in the geometry of the structure and 0 otherwise.
The contact function $\theta$ returns 0 if any particle in the first group $\{\q_i\}$ is in contact with any particle in the second group $\{\q_j\}$, and 1 otherwise.
It is required to exclude arrangements of particles that form structure $s$ but are actually a substructure of a larger structure.

Using these two functions, the positional structure count of a structure $s$ is
\begin{widetext}
\begin{equation}\label{eq:count}
    \ell^{\chi}_s(\{\q_i\}) = \frac{1}{n_s!}\sum_{i_1\ne\cdots\ne i_{n_s}}\chi_s(\q_{i_1},\dots,\q_{i_{n_s}})\,\theta\left(\q_{i_1},\dots,\q_{i_{n_s}}; \{\q_j\}_{j\notin\{i_1,\dots,i_{n_s}\}}\right)\,,
\end{equation}
where the sum runs over ordered $n_s$-tuples of distinct particles, and the pre-factor removes the $n_s!$ orderings of the particles being checked ($\chi_s$ is defined to be symmetric in all its arguments).
The second argument group of $\theta$ runs over all particles not selected by the respective term in the sum.

We now compute the thermal average of this expression.
The integral over any term in Eq.~\eqref{eq:count} gives the same answer as long as the species counts of the selected particles match those of the structure $s$, and zero otherwise.
Fixing an ordering of particles with the first $n_s$ particles containing $n^\alpha_s$ particles of each species $\alpha$, we thus have
\begin{equation}
    \sum_{i_1\ne\cdots\ne i_{n_s}}\big\langle\chi_s(\q_{i_1},\dots,\q_{i_{n_s}})\,\theta\left(\q_{i_1},\dots,\q_{i_{n_s}}; \{\q_j\}_{j\notin\{i_1,\dots,i_{n_s}\}}\right)\big\rangle
    = n_s! \left[\prod_{\alpha=1}^m \binom{N^\alpha}{n^\alpha_s}\right] \big\langle\chi_s(\q) \, \theta(\q; \qt)\big\rangle\,,
\end{equation}
where, for brevity, we write $\q = (\q_1, \ldots, \q_{n_s})$ for the first $n_s$ poses and $\qt = \{\q_{i > n_s}\}$ for all remaining ones.
We decompose the interaction potential as $V = V(\q) + \tilde{V}(\qt) + V_{\q}(\qt)$ into the part $V(\q)$ between the first $n_s$ particles only, the part $\tilde{V}(\qt)$ between all other particles only, and the part $V_{\q}(\qt)$ between the two groups.
This allows us to write the integral over the $\qt$ as a separate thermal average, and we obtain
\begin{equation}\label{eq:lchi_avg}
    \langle \ell^\chi_s \rangle = \prod_{\alpha=1}^m \frac{e^{\beta n^\alpha_s \mu_\alpha}}{n^\alpha_s! \, \lambda_\alpha^{d n^\alpha_s}} \int e^{-\beta V(\q)}\, \chi_s(\q) \, \big\langle \theta(\q;\qt) \, e^{-\beta V_{\q}(\qt)} \big\rangle \, \dq^{n_s} \,.
\end{equation}
\end{widetext}

Since $\chi_s(\q)$ ensures that the $\q$ are arranged in the geometry of the structure, we can invoke the rigid-structure approximation to move the average out of the integral.
The average is taken over the rigid structure fluid of Eq.~\eqref{eq:Z_clusters}, so we perform the rigid structure approximation on both the $\q$ and $\qt$ arguments.
Denoting the center of mass poses of all structures in the system by $\tilde{\bm{Q}} = \{\bm{Q}_k\}$, we replace $\theta(\q;\qt)\,e^{-\beta V_{\q}(\qt)}$ with $\theta_s(\tilde{\bm{Q}})\,e^{-\beta V_s(\tilde{\bm{Q}})}$, the contact indicator and interaction energy between the structure fluid and a rigid copy of $s$ fixed at the origin.
These are defined as products over all structures in the system,
\begin{align}\label{eq:theta_ss}
    e^{-\beta V_s(\tilde{\bm Q})} &= \prod_k r_{s s_k}(\bm 0,\tilde{\bm Q}_k)\,,\\
    \theta_s(\tilde{\bm Q}) &= \prod_k \theta_{s s_k}(\bm 0,\tilde{\bm Q}_k)\,,
\end{align}
where $\theta_{ss'}(\bm Q,\bm Q')$ equals one if no particle of a rigid copy of $s'$ at $\bm Q'$ is in contact with any particle of a rigid copy of $s$ at $\bm Q$.
Note that fixing the copy of $s$ at the origin does not introduce any error, since the average cannot depend on the absolute pose of the inserted structure.

Finally, we simplify the remaining integral over $\chi_s$.
In our current definition, $\chi_s$ returns 1 whenever the particles are arranged in the geometry of structure $s$.
This means that all permutations of particles of the same species are counted as valid configurations, so the integral counts not a single reference configuration but $\prod_{\alpha=1}^m n^\alpha_s! \sigma_\alpha^{n^\alpha_s}/\sigma_s$ equivalent ones (permutations that are symmetries of $s$ give the same configuration).
We define $\int_{\chi_s}\dq$ as the integral over a single reference configuration only.

Putting everything together, we find the positional number density 
\begin{align}\label{eq:rho_chi}
    \rho^\chi_s =& \frac{e^{\beta\sum_{\alpha=1}^m n^\alpha_s \mu_\alpha}}{\sigma_s\prod_{\alpha=1}^m\left(\lambda_\alpha^d / \sigma_\alpha\right)^{n^\alpha_s}}\nonumber \\
    &\times \big\langle \theta_s \, e^{-\beta V_s} \big\rangle \,\lim_{\vol \to \infty} \frac{1}{\vol}\int_{\chi_s} e^{-\beta V(\q)}\, \dq^{n_s} \,.
\end{align}

We can compare this with the Mayer definition of number densities.
A convenient way to write the Mayer definition can be obtained by differentiating Eq.~\eqref{eq:Z_clusters}, which results in $\partial_{z_s} \log\Z = \vol \langle e^{-\beta V_s} \rangle$, so that the Mayer densities can be written as
\begin{equation}\label{eq:rho_mayer}
   \rho_s = z_s\, \langle e^{-\beta V_s} \rangle\,,
\end{equation}
showing that the activity coefficient is related to the energetic cost of inserting a structure $s$ into the system, $\gamma_s^{-1} = \langle e^{-\beta V_s} \rangle$~\cite{Widom.1963}.
The ratio of the positional and Mayer definitions is therefore
\begin{equation}\label{eq:ratio}
    \frac{\rho^\chi_s}{\rho_s} = \frac{\Omega^\chi_s}{\Omega_s}\, \frac{\langle \theta_s \, e^{-\beta V_s} \rangle}{\langle e^{-\beta V_s} \rangle} \,,
\end{equation}
with $\Omega^\chi_s$ and $\Omega_s$ as defined in the main text.

Both averages are insertion factors of a rigid structure into the structure fluid.
To first order in the structure fugacities, we have
\begin{align}
    \langle e^{-\beta V_s} \rangle &= 1 + \sum_{s'} z_{s'}\int\big(r_{ss'}-1\big)\,d\bm Q + O(z^2)\,, \\
    \langle \theta_s \, e^{-\beta V_s} \rangle &= 1 + \sum_{s'} z_{s'}\int\big(\theta_{ss'}\,r_{ss'}-1\big)\,d\bm Q + O(z^2)\,,
\end{align}
where the first integral is $|\sod| b^{(2)}_{ss'}$ of Eq.~\eqref{eq:bk}, and the second one is the same cluster integral with an effective potential that forbids particle contacts as defined by $\theta$.

Using these expansions, we see that
\begin{equation}\label{eq:ratio_first}
    \frac{\rho^\chi_s}{\rho_s} = \frac{\Omega^\chi_s}{\Omega_s}\Big[1 - \sum_{s'} z_{s'}\int\big(1-\theta_{ss'}\big)\,r_{ss'}\,d\bm Q + O(z^2)\Big]\,.
\end{equation}
The remaining integral is closely related to $b^{(2)}_{ss'}$, the only difference being that the integration domain is restricted to the phase space volume where $\theta$ indicates that the structures are in contact.
Assuming the structure-structure interactions $r_{ss'}$ are essentially hard-core-like, and that contacts are only registered if structures are close to overlapping, this integration domain will be a thin shell around structure $s$, and (since $r_{ss'}$ is repulsive) the integral is then upper bounded by the volume of this shell, which we denote $v^\theta_s$.
The sum over $z_s$ is of the order of the total (ideal) structure density $\rho_\mathrm{tot}$, so that
\begin{equation}
    \frac{\rho^\chi_s}{\rho_s} = \frac{\Omega^\chi_s}{\Omega_s}\Big[1 + O(\rho_\mathrm{tot} v^\theta_s)\Big]\,,
\end{equation}
which is the equation shown in the main text.

\section{Details of the rigid spring potential}\label{app:rsp}
\subsection{Derivation of the bond volume}
To compute the bond volume of the rigid spring potential, we start by expressing the potential in a more convenient form for calculations,
\begin{align}\label{eq:rigidspring}
    V(\q_1, \q_2) &\approx -\varepsilon + \frac{k}{2} \,\mathrm{tr}(S_{11} + S_{22}) \\
    &+\frac{k}{2} \, \|\Delta\bm{x}_{12} - (\bar{\bm{a}}_1 - \Delta R_{12}\bar{\bm{a}}_2)\|^2 \nonumber \\
    &- k \,\mathrm{tr}(S_{12}\Delta R_{12}) \,,
\end{align}
where $R_i = R(\psi_i)$, $\Delta\bm{x}_{12} = R_1^{\mathsf{T}}(\bm{x}_2 - \bm{x}_1)$ is the relative position of particle $2$ as seen from particle $1$, and $\Delta R_{12} = R_1^{\mathsf{T}} R_2$ is the rotation matrix corresponding to the particles' relative orientation.
The properties of the patches are contained in the total spring constant $k = \sum_\eta k_\eta$, the mean patch location $\bar{\bm{a}}_i = k^{-1} \sum_\eta k_\eta \bm{a}_i^\eta$, and the (cross-)covariance matrix of the patches
\begin{equation}
    \mathbb{S} = \left[\begin{array}{cc}
        S_{11} & S_{12}^{\mathsf{T}}  \\
        S_{12} & S_{22}
    \end{array}\right] \,,
\end{equation}
with
\begin{equation}
    S_{ij} = \frac{1}{k} \sum_\eta k_\eta (\bm{a}^\eta_j - \bar{\bm{a}}_j)(\bm{a}^\eta_i - \bar{\bm{a}}_i)^{\mathsf{T}} \,.
\end{equation}

Assuming large enough $\varepsilon$ such that we can neglect the constant term in Eq.~\eqref{eq:omega}, the entropic partition function of a dimer depends on $k$ and $\mathbb{S}$ and is given by
\begin{equation}\label{eq:omega_exact}
    \omega(\mathbb{S}, k) = \sqrt{\frac{2\pi}{\beta k}}^d e^{-\frac{\beta k}{2} \mathrm{tr}(S_{11} + S_{22})}  \Phi_d(\beta k \, S_{12}) \,.
\end{equation}
Here, we have defined the orientational integral
\begin{equation}
    \Phi_d(A)  = \int_{\sod} e^{\mathrm{tr}(A R(\psi))} \, \dso \,.
\end{equation}
$\Phi_d$ can be interpreted as the normalization constant of the ``orientational probability distribution'' $p_A(\psi) = \Phi_d^{-1}(A) \, e^{\mathrm{tr}(A R(\psi))}$.
This distribution has been investigated before and is called the ``matrix von Mises-Fisher distribution on $\sod$``~\cite{Lee.2017b3}.

In two dimensions, $\Phi_d$ is given in closed form:
\begin{align}\label{eq:phi2}
    \Phi_2(A) &= 2\pi I_0(\mathrm{sgn}(\det A)\, \sigma_1(A) + \sigma_2(A)) \\
    &= 2\pi I_0(\sqrt{\mathrm{tr}(A)^2 + \Delta(A)^2})\,,
\end{align}
where $I_\nu(x)$ is the $\nu$th-order modified Bessel function of the first kind, $\Delta(A) = A_{21} - A_{12}$ is the anti-symmetric part of $A$, and $\sigma_\mu(A)$ are the singular values of $A$, with the convention that $\sigma_1(A) \leq \sigma_2(A) \leq ... \leq \sigma_n$.
In three dimensions, a closed form expression is not available, but the integral over $\mathrm{SO}(3)$ can be reduced to a one-dimensional integral over Bessel functions~\cite{Lee.2017b3}:
\begin{align}\label{eq:phi3}
    \Phi_3(A) = 4\pi^2 &\int_{-1}^{1} e^{\mathrm{sgn}(\det A) \sigma_1(A) u} \nonumber\\
    &\times \, I_0\Bigl(\frac{\sigma_3(A) + \sigma_2(A)}{2} (u+1)\Bigr) \nonumber\\
    &\times \, I_0\Bigl(\frac{\sigma_3(A) - \sigma_2(A)}{2} (u-1)\Bigr) \, du \,.
\end{align}
While not apparent from this expression, $\Phi_3(A)$ is completely symmetric with respect to exchanging any $\sigma_\mu(A)$, as it must be.

Equation~\eqref{eq:phi2} and Eq.~\eqref{eq:phi3} are valid even when there is no unique equilibrium state, i.e. when the potential has zero modes (for example, $\Phi_d = |\sod|$ if $A = 0$, meaning that the particle is free to rotate).
However, in almost all cases where the concept of patchy interactions is meaningful, the fluctuations of the patch displacements will be small compared to the particle size.
Assuming that spring stiffness is large in this way, we can further simplify $\Phi_d$, obtaining
\begin{align}\label{eq:phi_stiff}
    \Phi_d(A) \approx \sqrt{2\pi}^{d(d-1)/2} \frac{\exp({\sum_\mu \tilde{\sigma}_\mu(A)})}{\prod_{\mu < \nu} \sqrt{\tilde{\sigma}_\mu(A) + \tilde{\sigma}_\nu(A)}} \,.
\end{align}
For notational convenience, we introduced the ``oriented singular values''~\cite{Lee.2017b3}, $\tilde{\sigma}_\mu(A)$, which are closely related to the regular singular values of $A$.
Specifically, $\tilde{\sigma}_1(A) = \mathrm{sgn}(\det A) \sigma_1(A)$ and $\tilde{\sigma}_\mu(A) = \sigma_\mu(A)$ for $\mu > 1$.
In other words, if $\det A \geq 0$, all $\tilde{\sigma}_\mu(A) = \sigma_\mu(A)$; otherwise, the tilde indicates that we need to flip the sign of the smallest singular value.
See Appendix \ref{app:SVD} for details.

An important special case is when the patches of the particles are \emph{compatible}, meaning that it is possible to relax all springs at the same time.
In this case, we have the relation
\begin{equation}
    \bm{a}^\eta_1  - R(\Delta\psi_{12}^\star)\bm{a}^\eta_2 = \Delta \bm{x}^\star_{12} \,,
\end{equation}
where $\Delta\psi^\star_{12}$ is the relative orientation of the particles at the energy minimum and $\Delta \bm{x}^\star_{12}$ is the displacement between $1$ and $2$ at the energy minimum as seen from particle $1$, which does not depend on $\eta$.
If the patches are compatible in this way, we have $S_{22} = R^{\mathsf{T}}(\Delta\psi_{12}^\star) \,S_{11} \, R(\Delta\psi_{12}^\star)$ and $ S_{12} = R^\mathsf{T}(\Delta\psi_{12}^\star) \, S_{11}$.
In other words, $S_{12}$ is related to $S_{11}$ and $S_{22}$ by polar decomposition with not just an orthogonal, but a proper rotation matrix.
This immediately implies $\mathrm{tr}(S_{11}) = \mathrm{tr}(S_{22})$ and $\det S_{12} \geq 0$.
Moreover, this also means that $\tilde{\sigma}_\mu(S_{12}) = \sigma_\mu(S_{12}) = \lambda_\mu(S_{11})$, where $\lambda_\mu(S_{11})$ are the eigenvalues of $S_{11}$, so that $\sum_\mu \tilde{\sigma}_\mu(S_{12}) = \mathrm{tr}(S_{11}) = \mathrm{tr}(S_{22})$.

Thus, for compatible patch distributions at high stiffness, the entropic partition function is given by
\begin{equation}\label{eq:omega_rsp}
    \omega(S, k) \approx \frac{\left[2\pi/\beta k\right]^{\dtot/2}}{\prod_{\mu < \nu} \sqrt{\lambda_\mu(S) + \lambda_\nu(S)}} \,,
\end{equation}
which is the equation shown in the main text.
$S$ can be taken to be either $S_{11}$ or $S_{22}$, since both give the same answer if the patches are compatible.

Note that all terms in the exponent in Eq.~\eqref{eq:omega_exact} cancel if the patches are compatible.
We can thus identify 
\begin{equation}
    E_\mathrm{strain} \approx k \left[\frac{\mathrm{tr}(S_{11} + S_{22})}{2} - \sum_\mu \tilde{\sigma}_\mu(S_{12})\right] \,,
\end{equation}
as the high-stiffness limit of the \emph{strain energy} stored in the springs, which is non-zero only for incompatible spring distributions.

\subsection{Thermal averages of position and orientation}
Here, we compute the thermal averages and higher moments of the relative position and orientation of a dimer interacting through the rigid spring potential, Eq.~\eqref{eq:rigidspring}.
To this end, we first compute the moment generating function $\mathcal{M}(\bm{t}, T) = \langle e^{\bm{t}^{\mathsf{T}} \Delta\bm{x}_{12} + \mathrm{tr}(T \Delta R_{12})} \rangle$, which is given by
\begin{equation}
    \mathcal{M}(\bm{t},T) = e^{\|\bm{t}\|^2 / (2\beta k) + \bm{t}^{\mathsf{T}} \bar{\bm{a}}_1} \, \frac{\Phi_d(\beta k S_{12} + T - \bar{\bm{a}}_2 \bm{t}^{\mathsf{T}})}{\Phi_d(\beta k S_{12})} \,,
\end{equation}
from which we obtain the moments by differentiation.

The most important moments for our purposes are the average displacement
\begin{align}\label{eq:mean_x}
    \langle \Delta \bm{x}_{12} \rangle &= \bar{\bm{a}}_1 - \langle \Delta R_{12} \rangle \bar{\bm{a}}_2 \,
\end{align}
the variance of the displacement
\begin{align}\label{eq:var_x}
    \langle \|\Delta \bm{x}_{12}\|^2 \rangle - &\|\langle \Delta \bm{x}_{12} \rangle\|^2 = \nonumber \\
    &\frac{d}{\beta k} + \bar{\bm{a}}_2^\mathsf{T} (\mathbb{I} - \langle \Delta R_{12}^\mathsf{T}\rangle\langle \Delta R_{12}\rangle) \bar{\bm{a}}_2\,
\end{align}
and the lowest cross moment
\begin{equation}\label{eq:cross_x}
    \langle \Delta\bm{x}_{12}^{\mathsf{T}} \Delta R_{12} \rangle = \bar{\bm{a}}_1^{\mathsf{T}} \langle \Delta R_{12} \rangle - \bar{\bm{a}}_2^{\mathsf{T}} \,.
\end{equation}
It is important to note that these quantities are frame-dependent, since we defined $\Delta \bm{x}_{12}$ and $\Delta R_{12}$ to be the relative displacement and orientation as seen from particle 1.
This is the reason these quantities are not symmetric under the exchange of particle labels.

The orientational moment is more involved but can be calculated to arbitrary order in $(\beta k)^{-1}$ by expanding
\begin{align}
    \langle \Delta R_{12} \rangle &= \left[\frac{\partial}{\partial A}  \log \Phi_d(A)\right]^\mathsf{T} \Bigg\rvert_{A = \beta k S_{12}} \,.
\end{align}
Using Eq.~\eqref{eq:diff_svd}, we find 
\begin{equation}
    \frac{\partial}{\partial A} \log \Phi_d(A) = \tilde{U} F \tilde{V}^\mathsf{T} \,,
\end{equation}
where $F(A) = \mathrm{diag}(\partial \log \Phi_d / \partial \tilde{\sigma}_\mu)$ and $\tilde{V}$ and $\tilde{U}$ come from the oriented SVD of A.
In the high stiffness limit, we can go further and obtain
\begin{equation}
    F_{\mu\nu}(A) \approx \delta_{\mu\nu} \left[1 - \frac{1}{2} \sum_{\rho \neq \mu} \frac{1}{\tilde{\sigma}_\mu(A) + \tilde{\sigma}_\rho(A)}\right] \,.
\end{equation}
Inserting this into the equation above, we obtain the average relative orientation in the high-stiffness limit:
\begin{equation}\label{eq:mean_R}
    \langle \Delta R_{12} \rangle \approx \Delta R_{12}^\star - \frac{1}{2\beta k} \sum_\mu \sum_{\rho \neq \mu} \frac{\tilde{\bm{v}}_\mu(S_{12}) \tilde{\bm{u}}_\mu^\mathsf{T}(S_{12})}{\tilde{\sigma}_\mu(S_{12}) + \tilde{\sigma}_\rho(S_{12})} \,,
\end{equation}
where $\Delta R_{12}^\star = \tilde{V}(S_{12})\tilde{U}^\mathsf{T}(S_{12})$.
It is worth noting that in two dimensions, there exists an exact solution for all stiffnesses, given by $\langle \Delta R_{12}^{\mathrm{2d}}\rangle = I_1(r) / I_0(r) \, \Delta R_{12}^\star$, where $r = \beta k (\tilde{\sigma}_1(S_{12}) + \tilde{\sigma}_2(S_{12}))$.

In the high-stiffness limit, the thermal average of the rotation matrix is thus again a rotation matrix, called $\Delta R_{12}^\star$, from which we can define relative orientation angles.
To illustrate this, in two dimensions, we have
\begin{equation}
    \Delta R_{12}^\star = \frac{1}{\sqrt{\mathrm{tr}(S_{12})^2 + \Delta(S_{12})^2}}\left[\begin{array}{cc}
       \mathrm{tr}(S_{12})  & \Delta(S_{12}) \\
        -\Delta(S_{12}) & \mathrm{tr}(S_{12})
    \end{array}\right] \,,
\end{equation}
so that we can define the average orientation angle as
\begin{equation}
    \cos \phi^\star = \frac{\mathrm{tr}(S_{12})}{\sqrt{\mathrm{tr}(S_{12})^2 + \Delta(S_{12})^2}} \,.
\end{equation}

\subsection{Oriented singular value decomposition}\label{app:SVD}
Let $A = U\Sigma V^\top$ be an ordinary singular value decomposition (SVD) of $A \in \mathbb{R}^{d\times d}$, with $U,V \in O(d)$ and $\Sigma = \mathrm{diag}(\sigma_1,\dots,\sigma_d)$, where the singular values are in ascending order $0 \le \sigma_1 \le \dots \le \sigma_d$.
Using the gauge freedom in the columns of $U$ and $V$, we may without loss of generality choose $V \in SO(d)$.
The orientation of $A$ is then carried entirely by $\det U = \mathrm{sgn}\det A$. 

Introducing the signed diagonal
\begin{equation}
    J = \mathrm{diag}(\mathrm{sgn}\det A,\, 1,\dots,1) \,,
\end{equation}
we define the \emph{oriented SVD}~\cite{Lee.2017b3}, with $\tilde U = UJ$, $\tilde\Sigma = J\Sigma$, and $\tilde V = V$, so that $A = \tilde U \tilde\Sigma \tilde V^\top$ with both $\tilde U, \tilde V \in SO(d)$ and $\tilde\Sigma = \mathrm{diag}(\mathrm{sgn}(\det A)\,\sigma_1, \sigma_2,\dots,\sigma_d)$.
This places the sign on the smallest singular value, and the factorization is unique if the $\tilde\sigma_\mu$ are non-degenerate.

In full analogy to the regular SVD, the oriented singular values satisfy the derivative identity
\begin{equation}\label{eq:diff_svd}
    \frac{\partial \tilde\sigma_\mu}{\partial A} = \tilde{\bm u}_\mu \tilde{\bm v}_\mu^\top \,,
\end{equation}
where $\tilde{\bm u}_\mu, \tilde{\bm v}_\mu$ are the columns of $\tilde U, \tilde V$.

\section{Details on ring closure calculations}\label{app:ring}
Here we derive the analytical expressions for the entropic ring closure penalty of Section~\ref{sec:ring}.
The strategy is to employ center of mass Laplace approximation (Section~\ref{sec:LPcom}) and exploit the cyclic symmetry to explicitly diagonalize the Hessian via Fourier transform.
Here we focus on the calculation in three dimensions, the two dimensional calculation proceeds analogously.

We start by expanding the potential energy function of the ring to second order and separating it into pairwise terms,
\begin{equation}
    V(\{\q_i\}) = \frac{1}{2} \sum_{i=1}^{n} \left(\begin{array}{c}
         \q_i  \\
         \q_{i+1} 
    \end{array}\right)^\mathsf{T}
    h_{i}
    \left(\begin{array}{c}
         \q_i  \\
         \q_{i+1} 
    \end{array}\right) \,,
\end{equation}
where $\q_i$ is the linearized pose deviation from the energy minimum of particle $i$.
We express the matrices $h_i$ in terms of the interaction Hessian between a pair of particles.
Given a pair of particles interacting with potential $V_0$, we have the pair Hessian $H_{ij} = \partial^2 V_0/\partial\q_i \partial\q_j$.
Denoting the matrix that transforms into the frame of the bond between particles $i$ and $i+1$ by $\mathcal{R}_i$, we have
\begin{equation}
    h_i = \left[\begin{array}{cc}
        \mathcal{R}_i&  0\\
        0 & \mathcal{R}_i
    \end{array}
    \right]^\mathsf{T} 
    \left[\begin{array}{cc}
        H_{11} &  H_{12}\\
        H_{12}^\mathsf{T} & H_{22}
    \end{array}
    \right]
    \left[\begin{array}{cc}
        \mathcal{R}_i &  0\\
        0 & \mathcal{R}_i
    \end{array}
    \right] \,.
\end{equation}
We can now absorb the rotation matrices by defining the body frame poses $\tilde{\bm{q}}_i = \mathcal{R}_i \q_i$.
Using the matrix $\Delta\mathcal{R}$, which transforms from the frame of $(i, i+1)$ bond to the frame of the $(i+1, i+2)$ bond,
we then have
\begin{equation}
    V(\{\tilde{\bm{q}}_i\}) \approx \frac{1}{2} \sum_{i=1}^{n} \left(\begin{array}{c}
         \tilde{\bm{q}}_i  \\
         \tilde{\bm{q}}_{i+1}
    \end{array}\right)^\mathsf{T}
    \tilde{h}
    \left(\begin{array}{c}
         \tilde{\bm{q}}_i  \\
         \tilde{\bm{q}}_{i+1}
    \end{array}\right) \,,
\end{equation}
with the $i$-independent
\begin{equation}
    \tilde{h} = \left[\begin{array}{cc}
        \mathbb{I} &  0\\
        0 & \Delta\mathcal{R}^\mathsf{T}
    \end{array}
    \right]^\mathsf{T} 
    \left[\begin{array}{cc}
        H_{11} &  H_{12}\\
        H_{12}^\mathsf{T} & H_{22}
    \end{array}
    \right]
    \left[\begin{array}{cc}
        \mathbb{I} &  0\\
        0 & \Delta\mathcal{R}^\mathsf{T}
    \end{array}
    \right] \,.
\end{equation}

To diagonalize this interaction, we now introduce the Fourier decomposition
\begin{equation}
    \tilde{\bm{q}}_i = \frac{1}{\sqrt{n}}\sum_{k=0}^{n-1} \tilde{\bm{q}}_k \, e^{\mathrm{i} 2\pi i k / n} \,.
\end{equation}
Using the Fourier basis, the interaction reduces to block diagonal form,
\begin{equation}
    V(\{\tilde{\bm{q}}_k\}) = \frac{1}{2} \sum_{k=0}^{n-1} \tilde{\bm{q}}_k^\dagger h(k) \tilde{\bm{q}}_k \,,
\end{equation}
where
\begin{align}
    h(k) &= H_{11} + \Delta\mathcal{R}H_{22}\Delta\mathcal{R}^\mathsf{T} \nonumber \\
    &+ e^{\mathrm{i} 2\pi k / n} H_{12}\Delta\mathcal{R}^\mathsf{T} + e^{-\mathrm{i} 2\pi k / n} \Delta\mathcal{R}H_{12}^\mathsf{T} \,.
\end{align}

We now exploit the fact that rigid body motion must be a zero mode of $H_{ij}$.
Applying a rigid body motion $\bm{t}$ (rotation + translation) with particle 1 as the origin, transforms the poses of two particles as
\begin{equation}
    \bm{q}_1 \to \bm{q}_1 + \bm{t} \qquad \bm{q}_2 \to \bm{q}_2 + T_{-\bm{b}} \bm{t} \,, 
\end{equation}
where $\bm{b}$ is the displacement vector from particle 1 to particle 2 and
\begin{equation}
    T_{\bm{b}} = \left[\begin{array}{cc}
        \mathbb{I} & -\epsilon\bm{b} \\
         0 & \mathbb{I}
    \end{array}\right] \,,
\end{equation}
where $\epsilon\bm{b} = \epsilon_{\mu\nu\sigma} b_\mu$ in three dimensions and $\epsilon\bm{b} = \epsilon_{\mu\nu} b_\mu$ in two dimensions.
Imposing invariance under rigid motion then leads to relations between the blocks of $H_{ij}$, allowing us to express the whole matrix via just the $H_{11}$ block,
\begin{align}
    H_{12} &= -H_{11} T_{\bm{b}} \,,\\
    H_{22} &= T_{\bm{b}}^{\mathsf{T}} H_{11} T_{\bm{b}} \,.
\end{align}

Using this, we can rewrite the dynamical matrix in the convenient form
\begin{equation}\label{eq:hk}
    h(k) = (\mathbb{I} - e^{\mathrm{i} 2\pi k / n} T_{\bm{b}} \Delta\mathcal{R}^\mathsf{T})^\dagger H_{11} (\mathbb{I} - e^{\mathrm{i} 2\pi k / n} T_{\bm{b}} \Delta\mathcal{R}^\mathsf{T}) \,.
\end{equation}
Taking the determinant and exploiting the triangular form of $T_{\bm{b}}$, we have
\begin{equation}
    \det h(k) = \det H_{11} |\det(\mathbb{I} - e^{\mathrm{i} 2\pi k / n}  \Delta\mathcal{R}^\mathsf{T})|^2 \,,
\end{equation}
showing that the determinant factorizes into a component that only depends on the interactions, and one that only depends on geometry.

Choosing coordinates such that the ring lies in the $xy$ plane, we have
\begin{equation}
    \Delta\mathcal{R} = \left[\begin{array}{cc}
        R_z(\alpha) & 0 \\
        0 & R_z(\alpha)
    \end{array}\right] \,,
\end{equation}
with $R_z(\alpha)$ a rotation around the $z$-axis by angle $\alpha = 2\pi / n$.
Using this to simplify the determinant expression further, we finally arrive at
\begin{equation}\label{eq:deth}
    \det h(\phi) = 64 \det H_{11} (\cos\phi - \cos\alpha)^4 (1 - \cos\phi)^2\,,
\end{equation}
where $\phi = 2\pi k / n$ is the phase factor corresponding to mode index $k$.

At this point, we need to be mindful of the zero modes of the ring.
Equation~\eqref{eq:deth} shows that $h(k)$ is singular for $k \in (0, 1, n-1)$.
At these singular $k$ values, we need to manually select the nonzero eigenvalues of $h(k)$.

Putting the singular blocks aside for the moment, we can first compute the product of the regular terms,
\begin{align}
    \det h_\mathrm{reg} &= \prod_{k=2}^{n-2} \det h(2\pi k / n) \, \\
    &= \det H_{11}^{\,n-3}\,\begin{cases}
        A \quad &\text{if $d=2$} \,, \\
        A^2 \quad &\text{if $d=3$,}
    \end{cases}
\end{align}
with
\begin{equation}
    A = \frac{n^{6}}{2^{12}\,\sin^{8}(\alpha/2)\,\sin^4\alpha} \,.
\end{equation}
This can be shown through tedious but straightforward manipulations using the exponential representations of the trigonometric functions together with the identity $\prod_{m=1}^{n-1} (1 - e^{\mathrm{i} 2\pi m / n}) = n$~\footnote{This equality can be obtained by factoring the polynomial $z^n - 1$ into its roots $z_m = e^{\mathrm{i} 2\pi m / n}$ and then setting $z=1$, using L'Hopital's rule to evaluate $\lim_{z\to 1} (z^n - 1) / (z - 1) = n$}.

To facilitate the mode surgery on the singular blocks of $h(\phi)$, we now specialize to an explicit interaction potential.
As discussed in Section~\ref{sec:ring}, we choose a rigid spring potential with a rectangular contact interface (with $w$ along the bond normal, height $h$ out of plane) with uniform patch density and total spring constant $k$.
In the frame of the reference particle, where the separation between the centers of the bound particles is $\bm{b} = [b, 0, 0]^\mathsf{T}$, this gives (compare Eq.~\eqref{eq:H_rsp})
\begin{equation}
    H_{11} = k \left[\begin{matrix}1 & 0 & 0 & 0 & 0 & 0\\0 & 1 & 0 & 0 & 0 & \frac{b}{2}\\0 & 0 & 1 & 0 & - \frac{b}{2} & 0\\0 & 0 & 0 & \frac{h^{2}}{12} + \frac{w^{2}}{12} & 0 & 0\\0 & 0 & - \frac{b}{2} & 0 & \frac{b^2}{4} + \frac{h^{2}}{12} & 0\\0 & \frac{b}{2} & 0 & 0 & 0 & \frac{b^2}{4} + \frac{w^{2}}{12}\end{matrix}\right] \,.
\end{equation}
We then insert this expression for $H_{11}$ into Eq.~\eqref{eq:hk} and compute the product of all nonzero eigenvalues of $h(0)$, $h(\alpha)$ and $h(-\alpha)$ using a computer algebra system, allowing us to compute the product of all nonzero eigenvalues of the singular blocks $\mathrm{pdet} \,h_\mathrm{sin}$.
The resulting expression is quite lengthy, and we do not reproduce it here.

This completes the diagonalization of the ring Hessian, giving us the pseudo-determinant $\mathrm{pdet}\, H_\mathrm{R} = \det h_\mathrm{reg} \, \mathrm{pdet} \,h_\mathrm{sin}$.
We can now simply substitute $\mathrm{pdet}\, H_\mathrm{R}$, as well as
\begin{equation}
    \mathcal{I}_\mathrm{R}^d = \frac{nb^2}{2(1 - \cos\alpha)} \begin{cases}
        1 \quad &\text{if $d=2$} \,, \\
        \mathrm{diag}\left(\frac{1}{2}, \frac{1}{2}, 1\right) \quad &\text{if $d=3$,}
    \end{cases}
\end{equation}
into Eq.~\eqref{eq:omega_LP} (setting the arbitrary length scale $a=1$) to obtain the ring closure penalties in Section~\ref{sec:ring}.

\section{Variational mean field theory}\label{app:MF}
Here we provide the explicit derivation of the mean field theory approximation, Eq.~\eqref{eq:MF}.
Our starting point is the basic variational principle of statistical physics~\cite{Chaikin.1995}:
\begin{equation}\label{eq:mf_definition}
    F \leq F[p] = \langle V \rangle_p + \beta^{-1} \langle \log p \rangle_p \,,
\end{equation}
where $V$ is the potential energy of the system, $F = -\beta^{-1}\log\left(\Omega_s\,e^{-\beta E_s}/\cref\right)$, up to an additive constant, is the true free energy of the system (here the particles of structure $s$), and $F[p]$ is a functional of the trial probability distribution $p$.
We then make the mean field theory ansatz
\begin{equation}
    p(\{\delta\q_i\}) = \prod_i p_i(\delta\q_i) \,,
\end{equation}
where the product runs over all particles in the structure, and where $\delta\q_i = (\delta\bm{x}_i, \delta\rot_i)$ is the deviation of particle $i$'s pose from its equilibrium value.
Minimizing $F[p]$ with respect to the $p_i$ then results in the following set of equations
\begin{align}
    p_i(\delta\q_i) &= \frac{1}{Z_i} \exp\left[-\beta \int \sum_{\langle ij \rangle} V_{ij}(\delta\q_i, \delta\q_j) \, p_j(\delta\q_j) \, d(\delta\q_j)\right]\,,  \\
    \langle \delta\q_i \rangle &=  \int \delta\q_i \, p_i(\delta\q_i) \, d(\delta\q_i) \,, \label{eq:mf_mean} 
\end{align}
where $\sum_{\langle ij \rangle}$ indicates a sum over all neighbors $j$ of particle $i$, and we neglected the orientational volume form since we only consider small deviations from the equilibrium poses.
Expanding the interaction to second order, we have
\begin{equation}
    \sum_{\langle ij \rangle} V_{ij} = -2\varepsilon_i + \frac{1}{2} \left[\delta\q_i^T H_i \delta\q_i + \sum_{\langle ij \rangle} 2\delta\q_i^\mathsf{T} H_{ij} \delta\q_j\right] \,,
\end{equation}
where $\varepsilon_i = \sum_{\langle ij \rangle} \varepsilon_{ij} / 2$ is the sum of binding energies $\varepsilon_{ij}$ involving particle $i$, and we dropped terms that do not depend on $\q_i$.
Inserting this expression into the equations above, results in
\begin{equation}
    p_i(\delta\q_i) = \omega^{-1}_i \, \exp\left[-\frac{\beta}{2}(\delta\q_i - \langle \delta\q_i\rangle)^\mathsf{T} H_i(\delta\q_i - \langle \delta\q_i\rangle)\right] \,, \nonumber
\end{equation}
where 
\begin{equation}
    \omega_i = \left[\frac{2\pi}{\beta}\right]^{\frac{\dtot}{2}} \frac{1}{\sqrt{\det H_i}} \,. \nonumber
\end{equation}
is the bond volume of particle $i$ bound to its frozen environment.
Simplifying the self consistent equation for the thermal averages, we find
\begin{equation}
    H_i \langle \delta\q_i\rangle + \sum_{\langle ij \rangle }H_{ij} \langle \delta\q_j\rangle = 0 \,. 
\end{equation}
This shows that all $\langle \delta\q_i \rangle$ are in the kernel of $H_s$, meaning that the energy minimizing configuration is also the thermally expected one, up to rigid movement of the entire structure.
We set $\langle \delta\q_i\rangle = 0$, and remove the rigid motions via tethering, as discussed below.

The relevant terms in Eq.~\eqref{eq:mf_definition} are therefore
\begin{equation}
    \langle V \rangle_p = E_s + \frac{1}{2}\bigl\langle \delta\q^\mathsf{T} H_s \,\delta\q \bigr\rangle_p = E_s + \sum_i \frac{\dtot}{2\beta} \,, \nonumber
\end{equation}
where $E_s = -\sum_{i} \varepsilon_{i}$ is the total binding energy, and
\begin{equation}
    \langle \log p \rangle_p = \sum_i \left[-\frac{\dtot}{2} - \log\omega_i\right] \,. \nonumber
\end{equation}
The equipartition energy of each particle thus cancels exactly against the corresponding entropic term, and
\begin{equation}
    F[p] = E_s - \beta^{-1}\sum_i \log(\cref\,\omega_i) \,.
\end{equation}

Naively summing the contributions of the individual particles would ignore the overall rotational contributions of the structure.
We therefore apply the same strategy we used in Sec.~\ref{sec:tether} and tether one particle, so that the integral over the corresponding degrees of freedom then yields $\vol |\sod|$.
However, in this case the choice of which particle is tethered affects the result.
We remedy this by simply averaging over all tetherings, which finally results in the entropic partition function in mean field approximation,
\begin{equation}
    \Omega_s^\mathrm{MF} = \frac{|\sod| \, \cref^{n_s}}{\sigma_s} \prod_{i=1}^{n_s} \omega_i^{1 - \frac{1}{n_s}} \,,
\end{equation}
which is the equation shown in the main text.
Note that it is possible to obtain a tighter bound on $\Omega_s$ by choosing the tethering that gives the lowest value of $F$ instead of averaging over all of them, but we do not pursue this point further here.

\end{appendix}


\begin{thebibliography}{69}%
\makeatletter
\providecommand \@ifxundefined [1]{%
 \@ifx{#1\undefined}
}%
\providecommand \@ifnum [1]{%
 \ifnum #1\expandafter \@firstoftwo
 \else \expandafter \@secondoftwo
 \fi
}%
\providecommand \@ifx [1]{%
 \ifx #1\expandafter \@firstoftwo
 \else \expandafter \@secondoftwo
 \fi
}%
\providecommand \natexlab [1]{#1}%
\providecommand \enquote  [1]{``#1''}%
\providecommand \bibnamefont  [1]{#1}%
\providecommand \bibfnamefont [1]{#1}%
\providecommand \citenamefont [1]{#1}%
\providecommand \href@noop [0]{\@secondoftwo}%
\providecommand \href [0]{\begingroup \@sanitize@url \@href}%
\providecommand \@href[1]{\@@startlink{#1}\@@href}%
\providecommand \@@href[1]{\endgroup#1\@@endlink}%
\providecommand \@sanitize@url [0]{\catcode `\\12\catcode `\$12\catcode `\&12\catcode `\#12\catcode `\^12\catcode `\_12\catcode `\%12\relax}%
\providecommand \@@startlink[1]{}%
\providecommand \@@endlink[0]{}%
\providecommand \url  [0]{\begingroup\@sanitize@url \@url }%
\providecommand \@url [1]{\endgroup\@href {#1}{\urlprefix }}%
\providecommand \urlprefix  [0]{URL }%
\providecommand \Eprint [0]{\href }%
\providecommand \doibase [0]{https://doi.org/}%
\providecommand \selectlanguage [0]{\@gobble}%
\providecommand \bibinfo  [0]{\@secondoftwo}%
\providecommand \bibfield  [0]{\@secondoftwo}%
\providecommand \translation [1]{[#1]}%
\providecommand \BibitemOpen [0]{}%
\providecommand \bibitemStop [0]{}%
\providecommand \bibitemNoStop [0]{.\EOS\space}%
\providecommand \EOS [0]{\spacefactor3000\relax}%
\providecommand \BibitemShut  [1]{\csname bibitem#1\endcsname}%
\let\auto@bib@innerbib\@empty
\bibitem [{\citenamefont {Guldberg}\ and\ \citenamefont {Waage}(1879)}]{guldberg1879}%
  \BibitemOpen
  \bibfield  {author} {\bibinfo {author} {\bibfnamefont {C.~M.}\ \bibnamefont {Guldberg}}\ and\ \bibinfo {author} {\bibfnamefont {P.}~\bibnamefont {Waage}},\ }\bibfield  {title} {\bibinfo {title} {Ueber die chemische affinität},\ }\href {https://doi.org/https://doi.org/10.1002/prac.18790190111} {\bibfield  {journal} {\bibinfo  {journal} {Journal für Praktische Chemie}\ }\textbf {\bibinfo {volume} {19}},\ \bibinfo {pages} {69} (\bibinfo {year} {1879})}\BibitemShut {NoStop}%
\bibitem [{\citenamefont {Hill}(1986)}]{hill1986}%
  \BibitemOpen
  \bibfield  {author} {\bibinfo {author} {\bibfnamefont {T.~L.}\ \bibnamefont {Hill}},\ }\href@noop {} {\emph {\bibinfo {title} {An Introduction to Statistical Thermodynamics}}}\ (\bibinfo  {publisher} {Dover Publications},\ \bibinfo {address} {New York},\ \bibinfo {year} {1986})\BibitemShut {NoStop}%
\bibitem [{\citenamefont {Whitesides}\ and\ \citenamefont {Grzybowski}(2002)}]{Whitesides.2002}%
  \BibitemOpen
  \bibfield  {author} {\bibinfo {author} {\bibfnamefont {G.~M.}\ \bibnamefont {Whitesides}}\ and\ \bibinfo {author} {\bibfnamefont {B.}~\bibnamefont {Grzybowski}},\ }\bibfield  {title} {\bibinfo {title} {{Self-Assembly at All Scales}},\ }\href {https://doi.org/10.1126/science.1070821} {\bibfield  {journal} {\bibinfo  {journal} {Science}\ }\textbf {\bibinfo {volume} {295}},\ \bibinfo {pages} {2418} (\bibinfo {year} {2002})}\BibitemShut {NoStop}%
\bibitem [{\citenamefont {Mobley}\ and\ \citenamefont {Gilson}(2016)}]{Mobley.2016}%
  \BibitemOpen
  \bibfield  {author} {\bibinfo {author} {\bibfnamefont {D.~L.}\ \bibnamefont {Mobley}}\ and\ \bibinfo {author} {\bibfnamefont {M.~K.}\ \bibnamefont {Gilson}},\ }\bibfield  {title} {\bibinfo {title} {{Predicting Binding Free Energies}},\ }\href {https://doi.org/10.1146/annurev-biophys-070816-033654} {\bibfield  {journal} {\bibinfo  {journal} {Annual Review of Biophysics}\ }\textbf {\bibinfo {volume} {46}},\ \bibinfo {pages} {531} (\bibinfo {year} {2016})}\BibitemShut {NoStop}%
\bibitem [{\citenamefont {Gilson}\ and\ \citenamefont {Zhou}(2007)}]{Gilson.2007}%
  \BibitemOpen
  \bibfield  {author} {\bibinfo {author} {\bibfnamefont {M.~K.}\ \bibnamefont {Gilson}}\ and\ \bibinfo {author} {\bibfnamefont {H.-X.}\ \bibnamefont {Zhou}},\ }\bibfield  {title} {\bibinfo {title} {{Calculation of Protein-Ligand Binding Affinities}},\ }\href {https://doi.org/10.1146/annurev.biophys.36.040306.132550} {\bibfield  {journal} {\bibinfo  {journal} {Annual Review of Biophysics and Biomolecular Structure}\ }\textbf {\bibinfo {volume} {36}},\ \bibinfo {pages} {21} (\bibinfo {year} {2007})}\BibitemShut {NoStop}%
\bibitem [{\citenamefont {Israelachvili}(2010)}]{israelachvili2010intermolecular}%
  \BibitemOpen
  \bibfield  {author} {\bibinfo {author} {\bibfnamefont {J.}~\bibnamefont {Israelachvili}},\ }\href@noop {} {\emph {\bibinfo {title} {Intermolecular and Surface Forces}}}\ (\bibinfo  {publisher} {Academic Press},\ \bibinfo {year} {2010})\BibitemShut {NoStop}%
\bibitem [{\citenamefont {Hagan}\ and\ \citenamefont {Grason}(2021)}]{Hagan.2021}%
  \BibitemOpen
  \bibfield  {author} {\bibinfo {author} {\bibfnamefont {M.~F.}\ \bibnamefont {Hagan}}\ and\ \bibinfo {author} {\bibfnamefont {G.~M.}\ \bibnamefont {Grason}},\ }\bibfield  {title} {\bibinfo {title} {{Equilibrium mechanisms of self-limiting assembly}},\ }\href {https://doi.org/10.1103/revmodphys.93.025008} {\bibfield  {journal} {\bibinfo  {journal} {Reviews of Modern Physics}\ }\textbf {\bibinfo {volume} {93}},\ \bibinfo {pages} {025008} (\bibinfo {year} {2021})}\BibitemShut {NoStop}%
\bibitem [{\citenamefont {Mark}\ and\ \citenamefont {Gunsteren}(1994)}]{Mark.1994}%
  \BibitemOpen
  \bibfield  {author} {\bibinfo {author} {\bibfnamefont {A.~E.}\ \bibnamefont {Mark}}\ and\ \bibinfo {author} {\bibfnamefont {W.~F.~v.}\ \bibnamefont {Gunsteren}},\ }\bibfield  {title} {\bibinfo {title} {{Decomposition of the Free Energy of a System in Terms of Specific Interactions Implications for Theoretical and Experimental Studies}},\ }\href {https://doi.org/10.1006/jmbi.1994.1430} {\bibfield  {journal} {\bibinfo  {journal} {Journal of Molecular Biology}\ }\textbf {\bibinfo {volume} {240}},\ \bibinfo {pages} {167} (\bibinfo {year} {1994})}\BibitemShut {NoStop}%
\bibitem [{\citenamefont {Zhou}\ and\ \citenamefont {Gilson}(2009)}]{Zhou.2009}%
  \BibitemOpen
  \bibfield  {author} {\bibinfo {author} {\bibfnamefont {H.-X.}\ \bibnamefont {Zhou}}\ and\ \bibinfo {author} {\bibfnamefont {M.~K.}\ \bibnamefont {Gilson}},\ }\bibfield  {title} {\bibinfo {title} {{Theory of Free Energy and Entropy in Noncovalent Binding}},\ }\href {https://doi.org/10.1021/cr800551w} {\bibfield  {journal} {\bibinfo  {journal} {Chemical Reviews}\ }\textbf {\bibinfo {volume} {109}},\ \bibinfo {pages} {4092} (\bibinfo {year} {2009})}\BibitemShut {NoStop}%
\bibitem [{\citenamefont {Keith}\ \emph {et~al.}(2021)\citenamefont {Keith}, \citenamefont {Vassilev-Galindo}, \citenamefont {Cheng}, \citenamefont {Chmiela}, \citenamefont {Gastegger}, \citenamefont {Müller},\ and\ \citenamefont {Tkatchenko}}]{Keith.2021}%
  \BibitemOpen
  \bibfield  {author} {\bibinfo {author} {\bibfnamefont {J.~A.}\ \bibnamefont {Keith}}, \bibinfo {author} {\bibfnamefont {V.}~\bibnamefont {Vassilev-Galindo}}, \bibinfo {author} {\bibfnamefont {B.}~\bibnamefont {Cheng}}, \bibinfo {author} {\bibfnamefont {S.}~\bibnamefont {Chmiela}}, \bibinfo {author} {\bibfnamefont {M.}~\bibnamefont {Gastegger}}, \bibinfo {author} {\bibfnamefont {K.-R.}\ \bibnamefont {Müller}},\ and\ \bibinfo {author} {\bibfnamefont {A.}~\bibnamefont {Tkatchenko}},\ }\bibfield  {title} {\bibinfo {title} {{Combining Machine Learning and Computational Chemistry for Predictive Insights Into Chemical Systems}},\ }\href {https://doi.org/10.1021/acs.chemrev.1c00107} {\bibfield  {journal} {\bibinfo  {journal} {Chemical Reviews}\ }\textbf {\bibinfo {volume} {121}},\ \bibinfo {pages} {9816} (\bibinfo {year} {2021})}\BibitemShut {NoStop}%
\bibitem [{\citenamefont {Vamathevan}\ \emph {et~al.}(2019)\citenamefont {Vamathevan}, \citenamefont {Clark}, \citenamefont {Czodrowski}, \citenamefont {Dunham}, \citenamefont {Ferran}, \citenamefont {Lee}, \citenamefont {Li}, \citenamefont {Madabhushi}, \citenamefont {Shah}, \citenamefont {Spitzer},\ and\ \citenamefont {Zhao}}]{vamathevan.2019}%
  \BibitemOpen
  \bibfield  {author} {\bibinfo {author} {\bibfnamefont {J.}~\bibnamefont {Vamathevan}}, \bibinfo {author} {\bibfnamefont {D.}~\bibnamefont {Clark}}, \bibinfo {author} {\bibfnamefont {P.}~\bibnamefont {Czodrowski}}, \bibinfo {author} {\bibfnamefont {I.}~\bibnamefont {Dunham}}, \bibinfo {author} {\bibfnamefont {E.}~\bibnamefont {Ferran}}, \bibinfo {author} {\bibfnamefont {G.}~\bibnamefont {Lee}}, \bibinfo {author} {\bibfnamefont {B.}~\bibnamefont {Li}}, \bibinfo {author} {\bibfnamefont {A.}~\bibnamefont {Madabhushi}}, \bibinfo {author} {\bibfnamefont {P.}~\bibnamefont {Shah}}, \bibinfo {author} {\bibfnamefont {M.}~\bibnamefont {Spitzer}},\ and\ \bibinfo {author} {\bibfnamefont {S.}~\bibnamefont {Zhao}},\ }\bibfield  {title} {\bibinfo {title} {Applications of machine learning in drug discovery and development},\ }\href@noop {} {\bibfield  {journal} {\bibinfo  {journal} {Nature Reviews Drug Discovery}\ }\textbf {\bibinfo {volume} {18}},\ \bibinfo {pages} {463} (\bibinfo {year} {2019})}\BibitemShut {NoStop}%
\bibitem [{\citenamefont {Butler}\ \emph {et~al.}(2018)\citenamefont {Butler}, \citenamefont {Davies}, \citenamefont {Cartwright}, \citenamefont {Isayev},\ and\ \citenamefont {Walsh}}]{butler.2018}%
  \BibitemOpen
  \bibfield  {author} {\bibinfo {author} {\bibfnamefont {K.~T.}\ \bibnamefont {Butler}}, \bibinfo {author} {\bibfnamefont {D.~W.}\ \bibnamefont {Davies}}, \bibinfo {author} {\bibfnamefont {H.}~\bibnamefont {Cartwright}}, \bibinfo {author} {\bibfnamefont {O.}~\bibnamefont {Isayev}},\ and\ \bibinfo {author} {\bibfnamefont {A.}~\bibnamefont {Walsh}},\ }\bibfield  {title} {\bibinfo {title} {Machine learning for molecular and materials science},\ }\href@noop {} {\bibfield  {journal} {\bibinfo  {journal} {Nature}\ }\textbf {\bibinfo {volume} {559}},\ \bibinfo {pages} {547} (\bibinfo {year} {2018})}\BibitemShut {NoStop}%
\bibitem [{\citenamefont {Frenkel}(2002)}]{Frenkel.2002}%
  \BibitemOpen
  \bibfield  {author} {\bibinfo {author} {\bibfnamefont {D.}~\bibnamefont {Frenkel}},\ }\bibfield  {title} {\bibinfo {title} {{Soft condensed matter}},\ }\href {https://doi.org/10.1016/s0378-4371(02)01032-4} {\bibfield  {journal} {\bibinfo  {journal} {Physica A: Statistical Mechanics and its Applications}\ }\textbf {\bibinfo {volume} {313}},\ \bibinfo {pages} {1} (\bibinfo {year} {2002})}\BibitemShut {NoStop}%
\bibitem [{\citenamefont {Likos}(2001)}]{Likos.2001}%
  \BibitemOpen
  \bibfield  {author} {\bibinfo {author} {\bibfnamefont {C.~N.}\ \bibnamefont {Likos}},\ }\bibfield  {title} {\bibinfo {title} {{Effective interactions in soft condensed matter physics}},\ }\href {https://doi.org/10.1016/s0370-1573(00)00141-1} {\bibfield  {journal} {\bibinfo  {journal} {Physics Reports}\ }\textbf {\bibinfo {volume} {348}},\ \bibinfo {pages} {267} (\bibinfo {year} {2001})}\BibitemShut {NoStop}%
\bibitem [{\citenamefont {Holmes-Cerfon}(2016)}]{Holmes-Cerfon.2016}%
  \BibitemOpen
  \bibfield  {author} {\bibinfo {author} {\bibfnamefont {M.}~\bibnamefont {Holmes-Cerfon}},\ }\bibfield  {title} {\bibinfo {title} {{Sticky-Sphere Clusters}},\ }\href {https://doi.org/10.1146/annurev-conmatphys-031016-025357} {\bibfield  {journal} {\bibinfo  {journal} {Annual Review of Condensed Matter Physics}\ }\textbf {\bibinfo {volume} {8}},\ \bibinfo {pages} {77} (\bibinfo {year} {2016})}\BibitemShut {NoStop}%
\bibitem [{\citenamefont {Manoharan}(2015)}]{manoharan.2015}%
  \BibitemOpen
  \bibfield  {author} {\bibinfo {author} {\bibfnamefont {V.~N.}\ \bibnamefont {Manoharan}},\ }\bibfield  {title} {\bibinfo {title} {Colloidal matter: Packing, geometry, and entropy},\ }\href {https://doi.org/10.1126/science.1253751} {\bibfield  {journal} {\bibinfo  {journal} {Science}\ }\textbf {\bibinfo {volume} {349}},\ \bibinfo {pages} {1253751} (\bibinfo {year} {2015})}\BibitemShut {NoStop}%
\bibitem [{\citenamefont {Hübl}\ \emph {et~al.}(2026)\citenamefont {Hübl}, \citenamefont {Videbæk}, \citenamefont {Hayakawa}, \citenamefont {Rogers},\ and\ \citenamefont {Goodrich}}]{Huebl.2026}%
  \BibitemOpen
  \bibfield  {author} {\bibinfo {author} {\bibfnamefont {M.~C.}\ \bibnamefont {Hübl}}, \bibinfo {author} {\bibfnamefont {T.~E.}\ \bibnamefont {Videbæk}}, \bibinfo {author} {\bibfnamefont {D.}~\bibnamefont {Hayakawa}}, \bibinfo {author} {\bibfnamefont {W.~B.}\ \bibnamefont {Rogers}},\ and\ \bibinfo {author} {\bibfnamefont {C.~P.}\ \bibnamefont {Goodrich}},\ }\bibfield  {title} {\bibinfo {title} {{A polyhedral structure controls programmable self-assembly}},\ }\href {https://doi.org/10.1038/s41567-025-03120-3} {\bibfield  {journal} {\bibinfo  {journal} {Nature Physics}\ }\textbf {\bibinfo {volume} {22}},\ \bibinfo {pages} {294} (\bibinfo {year} {2026})}\BibitemShut {NoStop}%
\bibitem [{\citenamefont {Koehler}\ \emph {et~al.}(2024)\citenamefont {Koehler}, \citenamefont {Ronceray},\ and\ \citenamefont {Lenz}}]{Koehler.2024}%
  \BibitemOpen
  \bibfield  {author} {\bibinfo {author} {\bibfnamefont {L.}~\bibnamefont {Koehler}}, \bibinfo {author} {\bibfnamefont {P.}~\bibnamefont {Ronceray}},\ and\ \bibinfo {author} {\bibfnamefont {M.}~\bibnamefont {Lenz}},\ }\bibfield  {title} {\bibinfo {title} {{How Do Particles with Complex Interactions Self-Assemble?}},\ }\href {https://doi.org/10.1103/physrevx.14.041061} {\bibfield  {journal} {\bibinfo  {journal} {Physical Review X}\ }\textbf {\bibinfo {volume} {14}},\ \bibinfo {pages} {041061} (\bibinfo {year} {2024})},\ \Eprint {https://arxiv.org/abs/2312.06350} {2312.06350} \BibitemShut {NoStop}%
\bibitem [{\citenamefont {Meng}\ \emph {et~al.}(2010)\citenamefont {Meng}, \citenamefont {Arkus}, \citenamefont {Brenner},\ and\ \citenamefont {Manoharan}}]{Meng.2010}%
  \BibitemOpen
  \bibfield  {author} {\bibinfo {author} {\bibfnamefont {G.}~\bibnamefont {Meng}}, \bibinfo {author} {\bibfnamefont {N.}~\bibnamefont {Arkus}}, \bibinfo {author} {\bibfnamefont {M.~P.}\ \bibnamefont {Brenner}},\ and\ \bibinfo {author} {\bibfnamefont {V.~N.}\ \bibnamefont {Manoharan}},\ }\bibfield  {title} {\bibinfo {title} {{The Free-Energy Landscape of Clusters of Attractive Hard Spheres}},\ }\href {https://doi.org/10.1126/science.1181263} {\bibfield  {journal} {\bibinfo  {journal} {Science}\ }\textbf {\bibinfo {volume} {327}},\ \bibinfo {pages} {560} (\bibinfo {year} {2010})}\BibitemShut {NoStop}%
\bibitem [{\citenamefont {Klein}\ \emph {et~al.}(2018)\citenamefont {Klein}, \citenamefont {Perry},\ and\ \citenamefont {Manoharan}}]{Klein.2018}%
  \BibitemOpen
  \bibfield  {author} {\bibinfo {author} {\bibfnamefont {E.~D.}\ \bibnamefont {Klein}}, \bibinfo {author} {\bibfnamefont {R.~W.}\ \bibnamefont {Perry}},\ and\ \bibinfo {author} {\bibfnamefont {V.~N.}\ \bibnamefont {Manoharan}},\ }\bibfield  {title} {\bibinfo {title} {{Physical interpretation of the partition function for colloidal clusters}},\ }\href {https://doi.org/10.1103/physreve.98.032608} {\bibfield  {journal} {\bibinfo  {journal} {Physical Review E}\ }\textbf {\bibinfo {volume} {98}},\ \bibinfo {pages} {032608} (\bibinfo {year} {2018})}\BibitemShut {NoStop}%
\bibitem [{\citenamefont {Holmes-Cerfon}\ \emph {et~al.}(2013)\citenamefont {Holmes-Cerfon}, \citenamefont {Gortler},\ and\ \citenamefont {Brenner}}]{Holmes-Cerfon.2013}%
  \BibitemOpen
  \bibfield  {author} {\bibinfo {author} {\bibfnamefont {M.}~\bibnamefont {Holmes-Cerfon}}, \bibinfo {author} {\bibfnamefont {S.~J.}\ \bibnamefont {Gortler}},\ and\ \bibinfo {author} {\bibfnamefont {M.~P.}\ \bibnamefont {Brenner}},\ }\bibfield  {title} {\bibinfo {title} {{A geometrical approach to computing free-energy landscapes from short-ranged potentials}},\ }\href {https://doi.org/10.1073/pnas.1211720110} {\bibfield  {journal} {\bibinfo  {journal} {Proceedings of the National Academy of Sciences}\ }\textbf {\bibinfo {volume} {110}},\ \bibinfo {pages} {E5} (\bibinfo {year} {2013})}\BibitemShut {NoStop}%
\bibitem [{\citenamefont {Curatolo}\ \emph {et~al.}(2023)\citenamefont {Curatolo}, \citenamefont {Kimchi}, \citenamefont {Goodrich}, \citenamefont {Krueger},\ and\ \citenamefont {Brenner}}]{curatolo.2023}%
  \BibitemOpen
  \bibfield  {author} {\bibinfo {author} {\bibfnamefont {A.~I.}\ \bibnamefont {Curatolo}}, \bibinfo {author} {\bibfnamefont {O.}~\bibnamefont {Kimchi}}, \bibinfo {author} {\bibfnamefont {C.~P.}\ \bibnamefont {Goodrich}}, \bibinfo {author} {\bibfnamefont {R.~K.}\ \bibnamefont {Krueger}},\ and\ \bibinfo {author} {\bibfnamefont {M.~P.}\ \bibnamefont {Brenner}},\ }\bibfield  {title} {\bibinfo {title} {{A computational toolbox for the assembly yield of complex and heterogeneous structures}},\ }\href {https://doi.org/10.1038/s41467-023-43168-4} {\bibfield  {journal} {\bibinfo  {journal} {Nature Communications}\ }\textbf {\bibinfo {volume} {14}},\ \bibinfo {pages} {8328} (\bibinfo {year} {2023})}\BibitemShut {NoStop}%
\bibitem [{\citenamefont {Mayer}\ and\ \citenamefont {Mayer}(1940)}]{mayer.1940}%
  \BibitemOpen
  \bibfield  {author} {\bibinfo {author} {\bibfnamefont {J.~E.}\ \bibnamefont {Mayer}}\ and\ \bibinfo {author} {\bibfnamefont {M.~G.}\ \bibnamefont {Mayer}},\ }\href@noop {} {\emph {\bibinfo {title} {{Statistical Mechanics}}}}\ (\bibinfo  {publisher} {Wiley and Sons},\ \bibinfo {year} {1940})\BibitemShut {NoStop}%
\bibitem [{\citenamefont {Herschbach}\ \emph {et~al.}(1959)\citenamefont {Herschbach}, \citenamefont {Johnston},\ and\ \citenamefont {Rapp}}]{Herschbach.1959}%
  \BibitemOpen
  \bibfield  {author} {\bibinfo {author} {\bibfnamefont {D.~R.}\ \bibnamefont {Herschbach}}, \bibinfo {author} {\bibfnamefont {H.~S.}\ \bibnamefont {Johnston}},\ and\ \bibinfo {author} {\bibfnamefont {D.}~\bibnamefont {Rapp}},\ }\bibfield  {title} {\bibinfo {title} {{Molecular Partition Functions in Terms of Local Properties}},\ }\href {https://doi.org/10.1063/1.1730670} {\bibfield  {journal} {\bibinfo  {journal} {The Journal of Chemical Physics}\ }\textbf {\bibinfo {volume} {31}},\ \bibinfo {pages} {1652} (\bibinfo {year} {1959})}\BibitemShut {NoStop}%
\bibitem [{\citenamefont {Hayakawa}\ \emph {et~al.}(2022)\citenamefont {Hayakawa}, \citenamefont {Videbaek}, \citenamefont {Hall}, \citenamefont {Fang}, \citenamefont {Sigl}, \citenamefont {Feigl}, \citenamefont {Dietz}, \citenamefont {Fraden}, \citenamefont {Hagan}, \citenamefont {Grason},\ and\ \citenamefont {Rogers}}]{Hayakawa.2022pqs}%
  \BibitemOpen
  \bibfield  {author} {\bibinfo {author} {\bibfnamefont {D.}~\bibnamefont {Hayakawa}}, \bibinfo {author} {\bibfnamefont {T.~E.}\ \bibnamefont {Videbaek}}, \bibinfo {author} {\bibfnamefont {D.~M.}\ \bibnamefont {Hall}}, \bibinfo {author} {\bibfnamefont {H.}~\bibnamefont {Fang}}, \bibinfo {author} {\bibfnamefont {C.}~\bibnamefont {Sigl}}, \bibinfo {author} {\bibfnamefont {E.}~\bibnamefont {Feigl}}, \bibinfo {author} {\bibfnamefont {H.}~\bibnamefont {Dietz}}, \bibinfo {author} {\bibfnamefont {S.}~\bibnamefont {Fraden}}, \bibinfo {author} {\bibfnamefont {M.~F.}\ \bibnamefont {Hagan}}, \bibinfo {author} {\bibfnamefont {G.~M.}\ \bibnamefont {Grason}},\ and\ \bibinfo {author} {\bibfnamefont {W.~B.}\ \bibnamefont {Rogers}},\ }\bibfield  {title} {\bibinfo {title} {{Geometrically programmed self-limited assembly of tubules using DNA origami colloids}},\ }\href {https://doi.org/10.1073/pnas.2207902119} {\bibfield  {journal} {\bibinfo  {journal} {Proceedings of the National Academy of Sciences}\ }\textbf {\bibinfo
  {volume} {119}},\ \bibinfo {pages} {e2207902119} (\bibinfo {year} {2022})}\BibitemShut {NoStop}%
\bibitem [{\citenamefont {Sigl}\ \emph {et~al.}(2021)\citenamefont {Sigl}, \citenamefont {Willner}, \citenamefont {Engelen}, \citenamefont {Kretzmann}, \citenamefont {Sachenbacher}, \citenamefont {Liedl}, \citenamefont {Kolbe}, \citenamefont {Wilsch}, \citenamefont {Aghvami}, \citenamefont {Protzer}, \citenamefont {Hagan}, \citenamefont {Fraden},\ and\ \citenamefont {Dietz}}]{Sigl.2021}%
  \BibitemOpen
  \bibfield  {author} {\bibinfo {author} {\bibfnamefont {C.}~\bibnamefont {Sigl}}, \bibinfo {author} {\bibfnamefont {E.~M.}\ \bibnamefont {Willner}}, \bibinfo {author} {\bibfnamefont {W.}~\bibnamefont {Engelen}}, \bibinfo {author} {\bibfnamefont {J.~A.}\ \bibnamefont {Kretzmann}}, \bibinfo {author} {\bibfnamefont {K.}~\bibnamefont {Sachenbacher}}, \bibinfo {author} {\bibfnamefont {A.}~\bibnamefont {Liedl}}, \bibinfo {author} {\bibfnamefont {F.}~\bibnamefont {Kolbe}}, \bibinfo {author} {\bibfnamefont {F.}~\bibnamefont {Wilsch}}, \bibinfo {author} {\bibfnamefont {S.~A.}\ \bibnamefont {Aghvami}}, \bibinfo {author} {\bibfnamefont {U.}~\bibnamefont {Protzer}}, \bibinfo {author} {\bibfnamefont {M.~F.}\ \bibnamefont {Hagan}}, \bibinfo {author} {\bibfnamefont {S.}~\bibnamefont {Fraden}},\ and\ \bibinfo {author} {\bibfnamefont {H.}~\bibnamefont {Dietz}},\ }\bibfield  {title} {\bibinfo {title} {{Programmable icosahedral shell system for virus trapping}},\ }\href {https://doi.org/10.1038/s41563-021-01020-4} {\bibfield
  {journal} {\bibinfo  {journal} {Nature Materials}\ }\textbf {\bibinfo {volume} {20}},\ \bibinfo {pages} {1281} (\bibinfo {year} {2021})}\BibitemShut {NoStop}%
\bibitem [{\citenamefont {Liu}\ \emph {et~al.}(2016)\citenamefont {Liu}, \citenamefont {Tagawa}, \citenamefont {Xin}, \citenamefont {Wang}, \citenamefont {Emamy}, \citenamefont {Li}, \citenamefont {Yager}, \citenamefont {Starr}, \citenamefont {Tkachenko},\ and\ \citenamefont {Gang}}]{liu2016}%
  \BibitemOpen
  \bibfield  {author} {\bibinfo {author} {\bibfnamefont {W.}~\bibnamefont {Liu}}, \bibinfo {author} {\bibfnamefont {M.}~\bibnamefont {Tagawa}}, \bibinfo {author} {\bibfnamefont {H.~L.}\ \bibnamefont {Xin}}, \bibinfo {author} {\bibfnamefont {T.}~\bibnamefont {Wang}}, \bibinfo {author} {\bibfnamefont {H.}~\bibnamefont {Emamy}}, \bibinfo {author} {\bibfnamefont {H.}~\bibnamefont {Li}}, \bibinfo {author} {\bibfnamefont {K.~G.}\ \bibnamefont {Yager}}, \bibinfo {author} {\bibfnamefont {F.~W.}\ \bibnamefont {Starr}}, \bibinfo {author} {\bibfnamefont {A.~V.}\ \bibnamefont {Tkachenko}},\ and\ \bibinfo {author} {\bibfnamefont {O.}~\bibnamefont {Gang}},\ }\bibfield  {title} {\bibinfo {title} {Diamond family of nanoparticle superlattices},\ }\href {https://doi.org/10.1126/science.aad2080} {\bibfield  {journal} {\bibinfo  {journal} {Science}\ }\textbf {\bibinfo {volume} {351}},\ \bibinfo {pages} {582} (\bibinfo {year} {2016})}\BibitemShut {NoStop}%
\bibitem [{\citenamefont {Rothemund}(2006)}]{Rothemund.2006}%
  \BibitemOpen
  \bibfield  {author} {\bibinfo {author} {\bibfnamefont {P.~W.~K.}\ \bibnamefont {Rothemund}},\ }\bibfield  {title} {\bibinfo {title} {{Folding DNA to create nanoscale shapes and patterns}},\ }\href {https://doi.org/10.1038/nature04586} {\bibfield  {journal} {\bibinfo  {journal} {Nature}\ }\textbf {\bibinfo {volume} {440}},\ \bibinfo {pages} {297} (\bibinfo {year} {2006})}\BibitemShut {NoStop}%
\bibitem [{\citenamefont {Liang}\ \emph {et~al.}(2025)\citenamefont {Liang}, \citenamefont {Lim}, \citenamefont {Zhu}, \citenamefont {Mottes}, \citenamefont {Kim}, \citenamefont {Guttieres}, \citenamefont {Smart}, \citenamefont {Pearson}, \citenamefont {Du}, \citenamefont {Brenner}, \citenamefont {McEuen},\ and\ \citenamefont {Cohen}}]{liang2026}%
  \BibitemOpen
  \bibfield  {author} {\bibinfo {author} {\bibfnamefont {Z.}~\bibnamefont {Liang}}, \bibinfo {author} {\bibfnamefont {M.~X.}\ \bibnamefont {Lim}}, \bibinfo {author} {\bibfnamefont {Q.-Z.}\ \bibnamefont {Zhu}}, \bibinfo {author} {\bibfnamefont {F.}~\bibnamefont {Mottes}}, \bibinfo {author} {\bibfnamefont {J.~Z.}\ \bibnamefont {Kim}}, \bibinfo {author} {\bibfnamefont {L.}~\bibnamefont {Guttieres}}, \bibinfo {author} {\bibfnamefont {C.}~\bibnamefont {Smart}}, \bibinfo {author} {\bibfnamefont {T.}~\bibnamefont {Pearson}}, \bibinfo {author} {\bibfnamefont {C.~X.}\ \bibnamefont {Du}}, \bibinfo {author} {\bibfnamefont {M.}~\bibnamefont {Brenner}}, \bibinfo {author} {\bibfnamefont {P.}~\bibnamefont {McEuen}},\ and\ \bibinfo {author} {\bibfnamefont {I.}~\bibnamefont {Cohen}},\ }\bibfield  {title} {\bibinfo {title} {Magnetic decoupling as a proofreading strategy for high-yield, time-efficient microscale self-assembly},\ }\href {https://doi.org/10.1073/pnas.2502361122} {\bibfield  {journal} {\bibinfo  {journal}
  {Proceedings of the National Academy of Sciences}\ }\textbf {\bibinfo {volume} {122}},\ \bibinfo {pages} {e2502361122} (\bibinfo {year} {2025})}\BibitemShut {NoStop}%
\bibitem [{\citenamefont {Sacanna}\ \emph {et~al.}(2010)\citenamefont {Sacanna}, \citenamefont {Irvine}, \citenamefont {Chaikin},\ and\ \citenamefont {Pine}}]{Sacanna.2010}%
  \BibitemOpen
  \bibfield  {author} {\bibinfo {author} {\bibfnamefont {S.}~\bibnamefont {Sacanna}}, \bibinfo {author} {\bibfnamefont {W.~T.~M.}\ \bibnamefont {Irvine}}, \bibinfo {author} {\bibfnamefont {P.~M.}\ \bibnamefont {Chaikin}},\ and\ \bibinfo {author} {\bibfnamefont {D.~J.}\ \bibnamefont {Pine}},\ }\bibfield  {title} {\bibinfo {title} {{Lock and key colloids}},\ }\href {https://doi.org/10.1038/nature08906} {\bibfield  {journal} {\bibinfo  {journal} {Nature}\ }\textbf {\bibinfo {volume} {464}},\ \bibinfo {pages} {575} (\bibinfo {year} {2010})}\BibitemShut {NoStop}%
\bibitem [{\citenamefont {Sacanna}\ \emph {et~al.}(2013)\citenamefont {Sacanna}, \citenamefont {Korpics}, \citenamefont {Rodriguez}, \citenamefont {Colón-Meléndez}, \citenamefont {Kim}, \citenamefont {Pine},\ and\ \citenamefont {Yi}}]{Sacanna.2013}%
  \BibitemOpen
  \bibfield  {author} {\bibinfo {author} {\bibfnamefont {S.}~\bibnamefont {Sacanna}}, \bibinfo {author} {\bibfnamefont {M.}~\bibnamefont {Korpics}}, \bibinfo {author} {\bibfnamefont {K.}~\bibnamefont {Rodriguez}}, \bibinfo {author} {\bibfnamefont {L.}~\bibnamefont {Colón-Meléndez}}, \bibinfo {author} {\bibfnamefont {S.-H.}\ \bibnamefont {Kim}}, \bibinfo {author} {\bibfnamefont {D.~J.}\ \bibnamefont {Pine}},\ and\ \bibinfo {author} {\bibfnamefont {G.-R.}\ \bibnamefont {Yi}},\ }\bibfield  {title} {\bibinfo {title} {{Shaping colloids for self-assembly}},\ }\href {https://doi.org/10.1038/ncomms2694} {\bibfield  {journal} {\bibinfo  {journal} {Nature Communications}\ }\textbf {\bibinfo {volume} {4}},\ \bibinfo {pages} {1688} (\bibinfo {year} {2013})}\BibitemShut {NoStop}%
\bibitem [{\citenamefont {Hill}(1955)}]{Hill.1955}%
  \BibitemOpen
  \bibfield  {author} {\bibinfo {author} {\bibfnamefont {T.~L.}\ \bibnamefont {Hill}},\ }\bibfield  {title} {\bibinfo {title} {{Molecular Clusters in Imperfect Gases}},\ }\href {https://doi.org/10.1063/1.1742067} {\bibfield  {journal} {\bibinfo  {journal} {The Journal of Chemical Physics}\ }\textbf {\bibinfo {volume} {23}},\ \bibinfo {pages} {617} (\bibinfo {year} {1955})}\BibitemShut {NoStop}%
\bibitem [{\citenamefont {Cates}\ and\ \citenamefont {Manoharan}(2015)}]{Cates.2015}%
  \BibitemOpen
  \bibfield  {author} {\bibinfo {author} {\bibfnamefont {M.~E.}\ \bibnamefont {Cates}}\ and\ \bibinfo {author} {\bibfnamefont {V.~N.}\ \bibnamefont {Manoharan}},\ }\bibfield  {title} {\bibinfo {title} {{Celebrating Soft Matter 's 10th anniversary: Testing the foundations of classical entropy: colloid experiments}},\ }\href {https://doi.org/10.1039/c5sm01014d} {\bibfield  {journal} {\bibinfo  {journal} {Soft Matter}\ }\textbf {\bibinfo {volume} {11}},\ \bibinfo {pages} {6538} (\bibinfo {year} {2015})}\BibitemShut {NoStop}%
\bibitem [{\citenamefont {Gray}\ and\ \citenamefont {Gubbins}(1984)}]{gray1984}%
  \BibitemOpen
  \bibfield  {author} {\bibinfo {author} {\bibfnamefont {C.~G.}\ \bibnamefont {Gray}}\ and\ \bibinfo {author} {\bibfnamefont {K.~E.}\ \bibnamefont {Gubbins}},\ }\href@noop {} {\emph {\bibinfo {title} {{Theory of molecular fluids}}}},\ International Series of Monographs on Chemistry\ (\bibinfo  {publisher} {Oxford University Press},\ \bibinfo {year} {1984})\BibitemShut {NoStop}%
\bibitem [{\citenamefont {Bump}(2013)}]{Bump.2013}%
  \BibitemOpen
  \bibfield  {author} {\bibinfo {author} {\bibfnamefont {D.}~\bibnamefont {Bump}},\ }\href {https://doi.org/10.1007/978-1-4614-8024-2} {\emph {\bibinfo {title} {Lie Groups}}},\ \bibinfo {edition} {2nd}\ ed.,\ \bibinfo {series} {Graduate Texts in Mathematics}, Vol.\ \bibinfo {volume} {225}\ (\bibinfo  {publisher} {Springer},\ \bibinfo {address} {New York},\ \bibinfo {year} {2013})\BibitemShut {NoStop}%
\bibitem [{\citenamefont {Hübl}\ and\ \citenamefont {Goodrich}(2025)}]{Huebl.2025}%
  \BibitemOpen
  \bibfield  {author} {\bibinfo {author} {\bibfnamefont {M.~C.}\ \bibnamefont {Hübl}}\ and\ \bibinfo {author} {\bibfnamefont {C.~P.}\ \bibnamefont {Goodrich}},\ }\bibfield  {title} {\bibinfo {title} {{Accessing Semiaddressable Self-Assembly with Efficient Structure Enumeration}},\ }\href {https://doi.org/10.1103/physrevlett.134.058204} {\bibfield  {journal} {\bibinfo  {journal} {Physical Review Letters}\ }\textbf {\bibinfo {volume} {134}},\ \bibinfo {pages} {058204} (\bibinfo {year} {2025})}\BibitemShut {NoStop}%
\bibitem [{\citenamefont {Wertheim}(1984{\natexlab{a}})}]{wertheim1}%
  \BibitemOpen
  \bibfield  {author} {\bibinfo {author} {\bibfnamefont {M.~S.}\ \bibnamefont {Wertheim}},\ }\bibfield  {title} {\bibinfo {title} {Fluids with highly directional attractive forces. i. statistical thermodynamics},\ }\href@noop {} {\bibfield  {journal} {\bibinfo  {journal} {Journal of Statistical Physics}\ }\textbf {\bibinfo {volume} {35}},\ \bibinfo {pages} {19} (\bibinfo {year} {1984}{\natexlab{a}})}\BibitemShut {NoStop}%
\bibitem [{\citenamefont {Wertheim}(1984{\natexlab{b}})}]{wertheim2}%
  \BibitemOpen
  \bibfield  {author} {\bibinfo {author} {\bibfnamefont {M.~S.}\ \bibnamefont {Wertheim}},\ }\bibfield  {title} {\bibinfo {title} {Fluids with highly directional attractive forces. ii. thermodynamic perturbation theory and integral equations},\ }\href@noop {} {\bibfield  {journal} {\bibinfo  {journal} {Journal of Statistical Physics}\ }\textbf {\bibinfo {volume} {35}},\ \bibinfo {pages} {35} (\bibinfo {year} {1984}{\natexlab{b}})}\BibitemShut {NoStop}%
\bibitem [{\citenamefont {Lockett}(1980)}]{lockett}%
  \BibitemOpen
  \bibfield  {author} {\bibinfo {author} {\bibfnamefont {A.~M.}\ \bibnamefont {Lockett}},\ }\bibfield  {title} {\bibinfo {title} {A theory of homogeneous condensation from small nuclei. i. modified mayer theory of physical clusters},\ }\href {https://doi.org/10.1063/1.439820} {\bibfield  {journal} {\bibinfo  {journal} {The Journal of Chemical Physics}\ }\textbf {\bibinfo {volume} {72}},\ \bibinfo {pages} {4822} (\bibinfo {year} {1980})}\BibitemShut {NoStop}%
\bibitem [{\citenamefont {Kardar}(2007)}]{Kardar.2007}%
  \BibitemOpen
  \bibfield  {author} {\bibinfo {author} {\bibfnamefont {M.}~\bibnamefont {Kardar}},\ }\href@noop {} {\emph {\bibinfo {title} {{Statistical Physics of Particles}}}}\ (\bibinfo  {publisher} {Cambridge University Press},\ \bibinfo {year} {2007})\BibitemShut {NoStop}%
\bibitem [{\citenamefont {Graham}\ \emph {et~al.}(1996)\citenamefont {Graham}, \citenamefont {Gr{\"o}tschel},\ and\ \citenamefont {Lov{\'a}sz}}]{handbook_comb}%
  \BibitemOpen
  \bibinfo {editor} {\bibfnamefont {R.~L.}\ \bibnamefont {Graham}}, \bibinfo {editor} {\bibfnamefont {M.}~\bibnamefont {Gr{\"o}tschel}},\ and\ \bibinfo {editor} {\bibfnamefont {L.}~\bibnamefont {Lov{\'a}sz}},\ eds.,\ \href@noop {} {\emph {\bibinfo {title} {Handbook of combinatorics (vol. 2)}}}\ (\bibinfo  {publisher} {MIT Press},\ \bibinfo {address} {Cambridge, MA, USA},\ \bibinfo {year} {1996})\BibitemShut {NoStop}%
\bibitem [{\citenamefont {Hayakawa}\ \emph {et~al.}(2024)\citenamefont {Hayakawa}, \citenamefont {Videbæk}, \citenamefont {Grason},\ and\ \citenamefont {Rogers}}]{Hayakawa.2024}%
  \BibitemOpen
  \bibfield  {author} {\bibinfo {author} {\bibfnamefont {D.}~\bibnamefont {Hayakawa}}, \bibinfo {author} {\bibfnamefont {T.~E.}\ \bibnamefont {Videbæk}}, \bibinfo {author} {\bibfnamefont {G.~M.}\ \bibnamefont {Grason}},\ and\ \bibinfo {author} {\bibfnamefont {W.~B.}\ \bibnamefont {Rogers}},\ }\bibfield  {title} {\bibinfo {title} {{Symmetry-Guided Inverse Design of Self-Assembling Multiscale DNA Origami Tilings}},\ }\href {https://doi.org/10.1021/acsnano.4c04515} {\bibfield  {journal} {\bibinfo  {journal} {ACS Nano}\ }\textbf {\bibinfo {volume} {18}},\ \bibinfo {pages} {19169} (\bibinfo {year} {2024})}\BibitemShut {NoStop}%
\bibitem [{\citenamefont {van Kampen}(1992)}]{Kampen1992}%
  \BibitemOpen
  \bibfield  {author} {\bibinfo {author} {\bibfnamefont {N.}~\bibnamefont {van Kampen}},\ }\href@noop {} {\emph {\bibinfo {title} {{S}tochastic {P}rocesses in {P}hysics and {C}hemistry}}}\ (\bibinfo  {publisher} {Elsevier Science Publishers, Amsterdam},\ \bibinfo {year} {1992})\BibitemShut {NoStop}%
\bibitem [{\citenamefont {Kallus}\ and\ \citenamefont {Holmes-Cerfon}(2017)}]{Kallus.2017}%
  \BibitemOpen
  \bibfield  {author} {\bibinfo {author} {\bibfnamefont {Y.}~\bibnamefont {Kallus}}\ and\ \bibinfo {author} {\bibfnamefont {M.}~\bibnamefont {Holmes-Cerfon}},\ }\bibfield  {title} {\bibinfo {title} {{Free energy of singular sticky-sphere clusters}},\ }\href {https://doi.org/10.1103/physreve.95.022130} {\bibfield  {journal} {\bibinfo  {journal} {Physical Review E}\ }\textbf {\bibinfo {volume} {95}},\ \bibinfo {pages} {022130} (\bibinfo {year} {2017})}\BibitemShut {NoStop}%
\bibitem [{\citenamefont {Arkus}\ \emph {et~al.}(2009)\citenamefont {Arkus}, \citenamefont {Manoharan},\ and\ \citenamefont {Brenner}}]{arkus.2009}%
  \BibitemOpen
  \bibfield  {author} {\bibinfo {author} {\bibfnamefont {N.}~\bibnamefont {Arkus}}, \bibinfo {author} {\bibfnamefont {V.~N.}\ \bibnamefont {Manoharan}},\ and\ \bibinfo {author} {\bibfnamefont {M.~P.}\ \bibnamefont {Brenner}},\ }\bibfield  {title} {\bibinfo {title} {{Minimal Energy Clusters of Hard Spheres with Short Range Attractions}},\ }\href {https://doi.org/10.1103/physrevlett.103.118303} {\bibfield  {journal} {\bibinfo  {journal} {Physical Review Letters}\ }\textbf {\bibinfo {volume} {103}},\ \bibinfo {pages} {118303} (\bibinfo {year} {2009})}\BibitemShut {NoStop}%
\bibitem [{\citenamefont {Murugan}\ \emph {et~al.}(2015)\citenamefont {Murugan}, \citenamefont {Zou},\ and\ \citenamefont {Brenner}}]{Murugan.2015}%
  \BibitemOpen
  \bibfield  {author} {\bibinfo {author} {\bibfnamefont {A.}~\bibnamefont {Murugan}}, \bibinfo {author} {\bibfnamefont {J.}~\bibnamefont {Zou}},\ and\ \bibinfo {author} {\bibfnamefont {M.~P.}\ \bibnamefont {Brenner}},\ }\bibfield  {title} {\bibinfo {title} {{Undesired usage and the robust self-assembly of heterogeneous structures}},\ }\href {https://doi.org/10.1038/ncomms7203} {\bibfield  {journal} {\bibinfo  {journal} {Nature Communications}\ }\textbf {\bibinfo {volume} {6}},\ \bibinfo {pages} {6203} (\bibinfo {year} {2015})}\BibitemShut {NoStop}%
\bibitem [{\citenamefont {Hübl}\ and\ \citenamefont {Goodrich}(2026{\natexlab{a}})}]{Huebl.2026prr}%
  \BibitemOpen
  \bibfield  {author} {\bibinfo {author} {\bibfnamefont {M.~C.}\ \bibnamefont {Hübl}}\ and\ \bibinfo {author} {\bibfnamefont {C.~P.}\ \bibnamefont {Goodrich}},\ }\bibfield  {title} {\bibinfo {title} {{Entropic size control of self-assembled filaments}},\ }\href {https://doi.org/10.1103/68rs-3qgn} {\bibfield  {journal} {\bibinfo  {journal} {Physical Review Research}\ }\textbf {\bibinfo {volume} {8}},\ \bibinfo {pages} {L012054} (\bibinfo {year} {2026}{\natexlab{a}})}\BibitemShut {NoStop}%
\bibitem [{\citenamefont {Flyvbjerg}\ and\ \citenamefont {Petersen}(1989)}]{Flyvbjerg.1989}%
  \BibitemOpen
  \bibfield  {author} {\bibinfo {author} {\bibfnamefont {H.}~\bibnamefont {Flyvbjerg}}\ and\ \bibinfo {author} {\bibfnamefont {H.~G.}\ \bibnamefont {Petersen}},\ }\bibfield  {title} {\bibinfo {title} {{Error estimates on averages of correlated data}},\ }\href {https://doi.org/10.1063/1.457480} {\bibfield  {journal} {\bibinfo  {journal} {The Journal of Chemical Physics}\ }\textbf {\bibinfo {volume} {91}},\ \bibinfo {pages} {461} (\bibinfo {year} {1989})}\BibitemShut {NoStop}%
\bibitem [{\citenamefont {Kern}\ and\ \citenamefont {Frenkel}(2003)}]{Kern.2003}%
  \BibitemOpen
  \bibfield  {author} {\bibinfo {author} {\bibfnamefont {N.}~\bibnamefont {Kern}}\ and\ \bibinfo {author} {\bibfnamefont {D.}~\bibnamefont {Frenkel}},\ }\bibfield  {title} {\bibinfo {title} {{Fluid–fluid coexistence in colloidal systems with short-ranged strongly directional attraction}},\ }\href {https://doi.org/10.1063/1.1569473} {\bibfield  {journal} {\bibinfo  {journal} {The Journal of Chemical Physics}\ }\textbf {\bibinfo {volume} {118}},\ \bibinfo {pages} {9882} (\bibinfo {year} {2003})}\BibitemShut {NoStop}%
\bibitem [{\citenamefont {Anderson}\ \emph {et~al.}(2020)\citenamefont {Anderson}, \citenamefont {Glaser},\ and\ \citenamefont {Glotzer}}]{ANDERSON2020109363}%
  \BibitemOpen
  \bibfield  {author} {\bibinfo {author} {\bibfnamefont {J.~A.}\ \bibnamefont {Anderson}}, \bibinfo {author} {\bibfnamefont {J.}~\bibnamefont {Glaser}},\ and\ \bibinfo {author} {\bibfnamefont {S.~C.}\ \bibnamefont {Glotzer}},\ }\bibfield  {title} {\bibinfo {title} {Hoomd-blue: A python package for high-performance molecular dynamics and hard particle monte carlo simulations},\ }\href {https://doi.org/https://doi.org/10.1016/j.commatsci.2019.109363} {\bibfield  {journal} {\bibinfo  {journal} {Computational Materials Science}\ }\textbf {\bibinfo {volume} {173}},\ \bibinfo {pages} {109363} (\bibinfo {year} {2020})}\BibitemShut {NoStop}%
\bibitem [{\citenamefont {Ramasubramani}\ \emph {et~al.}(2020)\citenamefont {Ramasubramani}, \citenamefont {Dice}, \citenamefont {Harper}, \citenamefont {Spellings}, \citenamefont {Anderson},\ and\ \citenamefont {Glotzer}}]{freud2020}%
  \BibitemOpen
  \bibfield  {author} {\bibinfo {author} {\bibfnamefont {V.}~\bibnamefont {Ramasubramani}}, \bibinfo {author} {\bibfnamefont {B.~D.}\ \bibnamefont {Dice}}, \bibinfo {author} {\bibfnamefont {E.~S.}\ \bibnamefont {Harper}}, \bibinfo {author} {\bibfnamefont {M.~P.}\ \bibnamefont {Spellings}}, \bibinfo {author} {\bibfnamefont {J.~A.}\ \bibnamefont {Anderson}},\ and\ \bibinfo {author} {\bibfnamefont {S.~C.}\ \bibnamefont {Glotzer}},\ }\bibfield  {title} {\bibinfo {title} {freud: A software suite for high throughput analysis of particle simulation data},\ }\href {https://doi.org/https://doi.org/10.1016/j.cpc.2020.107275} {\bibfield  {journal} {\bibinfo  {journal} {Computer Physics Communications}\ }\textbf {\bibinfo {volume} {254}},\ \bibinfo {pages} {107275} (\bibinfo {year} {2020})}\BibitemShut {NoStop}%
\bibitem [{Note1()}]{Note1}%
  \BibitemOpen
  \bibinfo {note} {In the grand canonical case, the second order approximation leads to a quadratic equation for the number densities, which does not have a solution for all values of $\phi $ and $\varepsilon $. In the canonical case, the quadratic term is contained in the exponential, making the self-consistent equation solvable over a larger range of parameter values.}\BibitemShut {Stop}%
\bibitem [{\citenamefont {Ouldridge}\ \emph {et~al.}(2010)\citenamefont {Ouldridge}, \citenamefont {Louis},\ and\ \citenamefont {Doye}}]{Ouldridge.2010}%
  \BibitemOpen
  \bibfield  {author} {\bibinfo {author} {\bibfnamefont {T.~E.}\ \bibnamefont {Ouldridge}}, \bibinfo {author} {\bibfnamefont {A.~A.}\ \bibnamefont {Louis}},\ and\ \bibinfo {author} {\bibfnamefont {J.~P.~K.}\ \bibnamefont {Doye}},\ }\bibfield  {title} {\bibinfo {title} {{Extracting bulk properties of self-assembling systems from small simulations}},\ }\href {https://doi.org/10.1088/0953-8984/22/10/104102} {\bibfield  {journal} {\bibinfo  {journal} {Journal of Physics: Condensed Matter}\ }\textbf {\bibinfo {volume} {22}},\ \bibinfo {pages} {104102} (\bibinfo {year} {2010})}\BibitemShut {NoStop}%
\bibitem [{\citenamefont {Wang}\ and\ \citenamefont {Grason}(2025)}]{wang2025}%
  \BibitemOpen
  \bibfield  {author} {\bibinfo {author} {\bibfnamefont {M.}~\bibnamefont {Wang}}\ and\ \bibinfo {author} {\bibfnamefont {G.~M.}\ \bibnamefont {Grason}},\ }\bibfield  {title} {\bibinfo {title} {Self-limiting states of polar misfits: frustrated assembly of warped-jigsaw particles},\ }\href {https://doi.org/10.1039/d5sm00136f} {\bibfield  {journal} {\bibinfo  {journal} {Soft Matter}\ }\textbf {\bibinfo {volume} {21}},\ \bibinfo {pages} {5423} (\bibinfo {year} {2025})}\BibitemShut {NoStop}%
\bibitem [{\citenamefont {Sehnal}\ \emph {et~al.}(2021)\citenamefont {Sehnal}, \citenamefont {Bittrich}, \citenamefont {Deshpande}, \citenamefont {Svobodová}, \citenamefont {Berka}, \citenamefont {Bazgier}, \citenamefont {Velankar}, \citenamefont {Burley}, \citenamefont {Koča},\ and\ \citenamefont {Rose}}]{molstar}%
  \BibitemOpen
  \bibfield  {author} {\bibinfo {author} {\bibfnamefont {D.}~\bibnamefont {Sehnal}}, \bibinfo {author} {\bibfnamefont {S.}~\bibnamefont {Bittrich}}, \bibinfo {author} {\bibfnamefont {M.}~\bibnamefont {Deshpande}}, \bibinfo {author} {\bibfnamefont {R.}~\bibnamefont {Svobodová}}, \bibinfo {author} {\bibfnamefont {K.}~\bibnamefont {Berka}}, \bibinfo {author} {\bibfnamefont {V.}~\bibnamefont {Bazgier}}, \bibinfo {author} {\bibfnamefont {S.}~\bibnamefont {Velankar}}, \bibinfo {author} {\bibfnamefont {S.~K.}\ \bibnamefont {Burley}}, \bibinfo {author} {\bibfnamefont {J.}~\bibnamefont {Koča}},\ and\ \bibinfo {author} {\bibfnamefont {A.~S.}\ \bibnamefont {Rose}},\ }\bibfield  {title} {\bibinfo {title} {Mol* viewer: modern web app for 3d visualization and analysis of large biomolecular structures},\ }\href {https://doi.org/10.1093/nar/gkab314} {\bibfield  {journal} {\bibinfo  {journal} {Nucleic Acids Research}\ }\textbf {\bibinfo {volume} {49}},\ \bibinfo {pages} {W431} (\bibinfo {year} {2021})}\BibitemShut {NoStop}%
\bibitem [{\citenamefont {Baker}\ \emph {et~al.}(1988)\citenamefont {Baker}, \citenamefont {Blundell}, \citenamefont {Cutfield}, \citenamefont {Dodson}, \citenamefont {Dodson}, \citenamefont {Hodgkin}, \citenamefont {Hubbard}, \citenamefont {Isaacs}, \citenamefont {Reynolds}, \citenamefont {Sakabe}, \citenamefont {Sakabe},\ and\ \citenamefont {Vijayan}}]{insulin}%
  \BibitemOpen
  \bibfield  {author} {\bibinfo {author} {\bibfnamefont {E.~N.}\ \bibnamefont {Baker}}, \bibinfo {author} {\bibfnamefont {T.~L.}\ \bibnamefont {Blundell}}, \bibinfo {author} {\bibfnamefont {J.~F.}\ \bibnamefont {Cutfield}}, \bibinfo {author} {\bibfnamefont {E.~J.}\ \bibnamefont {Dodson}}, \bibinfo {author} {\bibfnamefont {G.~G.}\ \bibnamefont {Dodson}}, \bibinfo {author} {\bibfnamefont {D.~M.~C.}\ \bibnamefont {Hodgkin}}, \bibinfo {author} {\bibfnamefont {R.~E.}\ \bibnamefont {Hubbard}}, \bibinfo {author} {\bibfnamefont {N.~W.}\ \bibnamefont {Isaacs}}, \bibinfo {author} {\bibfnamefont {C.~D.}\ \bibnamefont {Reynolds}}, \bibinfo {author} {\bibfnamefont {K.}~\bibnamefont {Sakabe}}, \bibinfo {author} {\bibfnamefont {N.}~\bibnamefont {Sakabe}},\ and\ \bibinfo {author} {\bibfnamefont {N.~M.}\ \bibnamefont {Vijayan}},\ }\bibfield  {title} {\bibinfo {title} {{The structure of 2Zn pig insulin crystals at 1.5 Å resolution}},\ }\href {https://doi.org/10.1098/rstb.1988.0058} {\bibfield  {journal} {\bibinfo  {journal}
  {Philosophical Transactions of the Royal Society of London. B, Biological Sciences}\ }\textbf {\bibinfo {volume} {319}},\ \bibinfo {pages} {369} (\bibinfo {year} {1988})}\BibitemShut {NoStop}%
\bibitem [{\citenamefont {Buckle}\ \emph {et~al.}(1994)\citenamefont {Buckle}, \citenamefont {Schreiber},\ and\ \citenamefont {Fersht}}]{barnase}%
  \BibitemOpen
  \bibfield  {author} {\bibinfo {author} {\bibfnamefont {A.~M.}\ \bibnamefont {Buckle}}, \bibinfo {author} {\bibfnamefont {G.}~\bibnamefont {Schreiber}},\ and\ \bibinfo {author} {\bibfnamefont {A.~R.}\ \bibnamefont {Fersht}},\ }\bibfield  {title} {\bibinfo {title} {{Protein-protein recognition: Crystal structural analysis of a barnase-barstar complex at 2.0 \AA{} resolution}},\ }\href {https://doi.org/10.1021/bi00196a004} {\bibfield  {journal} {\bibinfo  {journal} {Biochemistry}\ }\textbf {\bibinfo {volume} {33}},\ \bibinfo {pages} {8878} (\bibinfo {year} {1994})}\BibitemShut {NoStop}%
\bibitem [{\citenamefont {Tainer}\ \emph {et~al.}(1982)\citenamefont {Tainer}, \citenamefont {Getzoff}, \citenamefont {Beem}, \citenamefont {Richardson},\ and\ \citenamefont {Richardson}}]{dismutase}%
  \BibitemOpen
  \bibfield  {author} {\bibinfo {author} {\bibfnamefont {J.~A.}\ \bibnamefont {Tainer}}, \bibinfo {author} {\bibfnamefont {E.~D.}\ \bibnamefont {Getzoff}}, \bibinfo {author} {\bibfnamefont {K.~M.}\ \bibnamefont {Beem}}, \bibinfo {author} {\bibfnamefont {J.~S.}\ \bibnamefont {Richardson}},\ and\ \bibinfo {author} {\bibfnamefont {D.~C.}\ \bibnamefont {Richardson}},\ }\bibfield  {title} {\bibinfo {title} {{Determination and analysis of the 2 Å structure of copper, zinc superoxide dismutase}},\ }\href {https://doi.org/10.1016/0022-2836(82)90174-7} {\bibfield  {journal} {\bibinfo  {journal} {Journal of Molecular Biology}\ }\textbf {\bibinfo {volume} {160}},\ \bibinfo {pages} {181} (\bibinfo {year} {1982})}\BibitemShut {NoStop}%
\bibitem [{\citenamefont {O'Shea}\ \emph {et~al.}(1991)\citenamefont {O'Shea}, \citenamefont {Klemm}, \citenamefont {Kim},\ and\ \citenamefont {Alber}}]{zipper}%
  \BibitemOpen
  \bibfield  {author} {\bibinfo {author} {\bibfnamefont {E.~K.}\ \bibnamefont {O'Shea}}, \bibinfo {author} {\bibfnamefont {J.~D.}\ \bibnamefont {Klemm}}, \bibinfo {author} {\bibfnamefont {P.~S.}\ \bibnamefont {Kim}},\ and\ \bibinfo {author} {\bibfnamefont {T.}~\bibnamefont {Alber}},\ }\bibfield  {title} {\bibinfo {title} {X-ray structure of the gcn4 leucine zipper, a two-stranded, parallel coiled coil},\ }\href {https://doi.org/10.1126/science.1948029} {\bibfield  {journal} {\bibinfo  {journal} {Science}\ }\textbf {\bibinfo {volume} {254}},\ \bibinfo {pages} {539} (\bibinfo {year} {1991})}\BibitemShut {NoStop}%
\bibitem [{\citenamefont {Boresch}\ and\ \citenamefont {Karplus}(1996)}]{Boresch.1996}%
  \BibitemOpen
  \bibfield  {author} {\bibinfo {author} {\bibfnamefont {S.}~\bibnamefont {Boresch}}\ and\ \bibinfo {author} {\bibfnamefont {M.}~\bibnamefont {Karplus}},\ }\bibfield  {title} {\bibinfo {title} {{The Jacobian factor in free energy simulations}},\ }\href {https://doi.org/10.1063/1.472358} {\bibfield  {journal} {\bibinfo  {journal} {The Journal of Chemical Physics}\ }\textbf {\bibinfo {volume} {105}},\ \bibinfo {pages} {5145} (\bibinfo {year} {1996})}\BibitemShut {NoStop}%
\bibitem [{\citenamefont {Chaikin}\ and\ \citenamefont {Lubensky}(1995)}]{Chaikin.1995}%
  \BibitemOpen
  \bibfield  {author} {\bibinfo {author} {\bibfnamefont {P.~M.}\ \bibnamefont {Chaikin}}\ and\ \bibinfo {author} {\bibfnamefont {T.~C.}\ \bibnamefont {Lubensky}},\ }\href {https://doi.org/10.1063/1.2808258} {\emph {\bibinfo {title} {{Principles of Condensed Matter Physics}}}}\ (\bibinfo  {publisher} {Cambridge University Press},\ \bibinfo {year} {1995})\BibitemShut {NoStop}%
\bibitem [{\citenamefont {Hübl}\ and\ \citenamefont {Goodrich}(2026{\natexlab{b}})}]{Huebl.2026kin}%
  \BibitemOpen
  \bibfield  {author} {\bibinfo {author} {\bibfnamefont {M.~C.}\ \bibnamefont {Hübl}}\ and\ \bibinfo {author} {\bibfnamefont {C.~P.}\ \bibnamefont {Goodrich}},\ }\bibfield  {title} {\bibinfo {title} {{Simultaneous optimization of assembly time and yield in programmable self-assembly}},\ }\href {https://doi.org/10.1063/5.0304731} {\bibfield  {journal} {\bibinfo  {journal} {The Journal of Chemical Physics}\ }\textbf {\bibinfo {volume} {164}},\ \bibinfo {pages} {084904} (\bibinfo {year} {2026}{\natexlab{b}})}\BibitemShut {NoStop}%
\bibitem [{\citenamefont {Jhaveri}\ \emph {et~al.}(2024)\citenamefont {Jhaveri}, \citenamefont {Loggia}, \citenamefont {Qian},\ and\ \citenamefont {Johnson}}]{Jhaveri.2024}%
  \BibitemOpen
  \bibfield  {author} {\bibinfo {author} {\bibfnamefont {A.}~\bibnamefont {Jhaveri}}, \bibinfo {author} {\bibfnamefont {S.}~\bibnamefont {Loggia}}, \bibinfo {author} {\bibfnamefont {Y.}~\bibnamefont {Qian}},\ and\ \bibinfo {author} {\bibfnamefont {M.~E.}\ \bibnamefont {Johnson}},\ }\bibfield  {title} {\bibinfo {title} {{Discovering optimal kinetic pathways for self-assembly using automatic differentiation}},\ }\href {https://doi.org/10.1073/pnas.2403384121} {\bibfield  {journal} {\bibinfo  {journal} {Proceedings of the National Academy of Sciences}\ }\textbf {\bibinfo {volume} {121}},\ \bibinfo {pages} {e2403384121} (\bibinfo {year} {2024})}\BibitemShut {NoStop}%
\bibitem [{\citenamefont {McAsey}\ \emph {et~al.}(2026)\citenamefont {McAsey}, \citenamefont {Tadwalkar}, \citenamefont {Fele-Paranj},\ and\ \citenamefont {Holmes-Cerfon}}]{McAsey.2026}%
  \BibitemOpen
  \bibfield  {author} {\bibinfo {author} {\bibfnamefont {T.}~\bibnamefont {McAsey}}, \bibinfo {author} {\bibfnamefont {S.}~\bibnamefont {Tadwalkar}}, \bibinfo {author} {\bibfnamefont {A.}~\bibnamefont {Fele-Paranj}},\ and\ \bibinfo {author} {\bibfnamefont {M.}~\bibnamefont {Holmes-Cerfon}},\ }\bibfield  {title} {\bibinfo {title} {{Optimal interactions for addressable self-assembly}},\ }\bibfield  {journal} {\bibinfo  {journal} {arXiv}\ }\href {https://doi.org/10.48550/arXiv.2606.31838} {10.48550/arXiv.2606.31838} (\bibinfo {year} {2026}),\ \Eprint {https://arxiv.org/abs/2606.31838} {2606.31838} \BibitemShut {NoStop}%
\bibitem [{\citenamefont {Yedidia}\ \emph {et~al.}(2000)\citenamefont {Yedidia}, \citenamefont {Freeman},\ and\ \citenamefont {Weiss}}]{Yedidia}%
  \BibitemOpen
  \bibfield  {author} {\bibinfo {author} {\bibfnamefont {J.~S.}\ \bibnamefont {Yedidia}}, \bibinfo {author} {\bibfnamefont {W.~T.}\ \bibnamefont {Freeman}},\ and\ \bibinfo {author} {\bibfnamefont {Y.}~\bibnamefont {Weiss}},\ }\bibfield  {title} {\bibinfo {title} {{Generalized belief propagation}},\ }in\ \href@noop {} {\emph {\bibinfo {booktitle} {Proceedings of the 14th International Conference on Neural Information Processing Systems}}},\ \bibinfo {series and number} {NIPS'00}\ (\bibinfo  {publisher} {MIT Press},\ \bibinfo {address} {Cambridge, MA, USA},\ \bibinfo {year} {2000})\ p.\ \bibinfo {pages} {668–674}\BibitemShut {NoStop}%
\bibitem [{\citenamefont {Arkus}\ \emph {et~al.}(2011)\citenamefont {Arkus}, \citenamefont {Manoharan},\ and\ \citenamefont {Brenner}}]{Arkus.2011}%
  \BibitemOpen
  \bibfield  {author} {\bibinfo {author} {\bibfnamefont {N.}~\bibnamefont {Arkus}}, \bibinfo {author} {\bibfnamefont {V.~N.}\ \bibnamefont {Manoharan}},\ and\ \bibinfo {author} {\bibfnamefont {M.~P.}\ \bibnamefont {Brenner}},\ }\bibfield  {title} {\bibinfo {title} {{Deriving Finite Sphere Packings}},\ }\href {https://doi.org/10.1137/100784424} {\bibfield  {journal} {\bibinfo  {journal} {SIAM Journal on Discrete Mathematics}\ }\textbf {\bibinfo {volume} {25}},\ \bibinfo {pages} {1860} (\bibinfo {year} {2011})},\ \Eprint {https://arxiv.org/abs/1011.5412} {1011.5412} \BibitemShut {NoStop}%
\bibitem [{\citenamefont {Widom}(1963)}]{Widom.1963}%
  \BibitemOpen
  \bibfield  {author} {\bibinfo {author} {\bibfnamefont {B.}~\bibnamefont {Widom}},\ }\bibfield  {title} {\bibinfo {title} {{Some Topics in the Theory of Fluids}},\ }\href {https://doi.org/10.1063/1.1734110} {\bibfield  {journal} {\bibinfo  {journal} {The Journal of Chemical Physics}\ }\textbf {\bibinfo {volume} {39}},\ \bibinfo {pages} {2808} (\bibinfo {year} {1963})}\BibitemShut {NoStop}%
\bibitem [{\citenamefont {Lee}(2017)}]{Lee.2017b3}%
  \BibitemOpen
  \bibfield  {author} {\bibinfo {author} {\bibfnamefont {T.}~\bibnamefont {Lee}},\ }\bibfield  {title} {\bibinfo {title} {{Bayesian Attitude Estimation With the Matrix Fisher Distribution on SO(3)}},\ }\href {https://doi.org/10.1109/tac.2018.2797162} {\bibfield  {journal} {\bibinfo  {journal} {IEEE Transactions on Automatic Control}\ }\textbf {\bibinfo {volume} {63}},\ \bibinfo {pages} {3377} (\bibinfo {year} {2017})},\ \Eprint {https://arxiv.org/abs/1710.03746} {1710.03746} \BibitemShut {NoStop}%
\bibitem [{Note2()}]{Note2}%
  \BibitemOpen
  \bibinfo {note} {This equality can be obtained by factoring the polynomial $z^n - 1$ into its roots $z_m = e^{\protect \mathrm {i} 2\pi m / n}$ and then setting $z=1$, using L'Hopital's rule to evaluate $\lim _{z\to 1} (z^n - 1) / (z - 1) = n$}\BibitemShut {NoStop}%
\end{thebibliography}
\end{document}